\documentclass[11pt]{article}
\usepackage[margin=1in,letterpaper]{geometry}
\usepackage{lmodern,amsmath,amssymb,amsthm,mathtools,microtype}
\usepackage[numbers,sort&compress]{natbib}
\usepackage{authblk}
\usepackage[]{hyperref}
\hypersetup{
  colorlinks = true,
  urlcolor = magenta,
  linkcolor = blue,
  citecolor = blue
}
\usepackage[all]{hypcap}

\usepackage{textcomp,graphicx}
\IfFileExists{complexity.sty}{\usepackage{complexity}\ifdefined\RBQP\else\newclass{\RBQP}{RBQP}\fi}{%
  \newcommand{\poly}{\mathrm{poly}}
  \newcommand{\RBQP}{\mathsf{RBQP}}
  
  \newcommand{\NP}{\mathsf{NP}}
  
}

\providecommand{\FBQP}{\mathsf{FBQP}}
\newcommand{\FNPFBQP}{\mathsf{FNP}\cap\mathsf{FBQP}}

\usepackage{xcolor}
\usepackage{tikz}
\usepackage[page]{appendix}
\usetikzlibrary{arrows.meta,calc}

\hypersetup{pdftitle={Computational complexity of sample-based quantum diagonalization}}
\newcommand{\ket}[1]{\lvert #1\rangle}
\newcommand{\bra}[1]{\langle #1\rvert}
\newcommand{\braket}[2]{\langle #1\vert #2\rangle}
\newcommand{\proj}[1]{\ket{#1}\!\bra{#1}}

\newcommand{\Pk}{P_k}

\newcommand{\eps}{\varepsilon}
\newcommand{\epsK}{\eps_K}
\newcommand{\epsout}{\eps_{\mathrm{out}}}
\newtheorem{theorem}{Theorem}
\newtheorem{lemma}[theorem]{Lemma}
\newtheorem{corollary}[theorem]{Corollary}
\theoremstyle{definition}
\newtheorem{definition}[theorem]{Definition}
\newtheorem{remark}[theorem]{Remark}
\theoremstyle{plain}
\newtheorem{fact}[theorem]{Fact}
\DeclareMathOperator{\ran}{ran}
\DeclareMathOperator{\supp}{supp}

\newcommand{\adcom}[1]{{\color{cyan}[AD: #1]}}

\newcommand{\jrcom}[1]{{\color{olive}[JR: #1]}}

\newcommand{\rmcom}[1]{{\color{orange}[RM: #1]}}

\newcommand{\lzcom}[1]{\textup{\textsf{\color{red} [\textbf{LZ}: #1]}}}

\newcommand{\wmk}[1]{{\color{magenta}[WMK: #1]}}

\newcommand\note[1]{\textcolor{magenta}{#1}}

\newif\ifshowcomments
\showcommentsfalse
\ifshowcomments\else
  \renewcommand{\adcom}[1]{}
  \renewcommand{\jrcom}[1]{}
  \renewcommand{\rmcom}[1]{}
  \renewcommand{\lzcom}[1]{}
  \renewcommand{\wmk}[1]{}\renewcommand{\note}[1]{}
\fi
\usepackage{environ, tabularx, booktabs, multirow}

\makeatletter

\newcolumntype{\expand}{}
\long\@namedef{NC@rewrite@\string\expand}{\expandafter\NC@find}

\NewEnviron{problem}[2][]{%
  \def\problem@arg{#1}%
  \def\problem@framed{framed}%
  \def\problem@lined{lined}%
  \def\problem@doublelined{doublelined}%
  \ifx\problem@arg\@empty%
    \def\problem@hline{}%
  \else%
    \ifx\problem@arg\problem@doublelined%
      \def\problem@hline{\hline\hline}%
    \else%
      \def\problem@hline{\hline}%
    \fi%
  \fi%
  \ifx\problem@arg\problem@framed%
    \def\problem@tablelayout{|>{\bfseries}lX|c}%
    \def\problem@title{\multicolumn{2}{|l|}{%
        \raisebox{-\fboxsep}{\textsc{#2}}%
      }}%
  \else
    \def\problem@tablelayout{>{\bfseries}lXc}%
    \def\problem@title{\multicolumn{2}{l}{%
        \raisebox{-\fboxsep}{\textsc{#2}}%
      }}%
  \fi%
\par
\noindent%
  \begin{tabularx}{\columnwidth}{\expand\problem@tablelayout}%
    \problem@hline%
    \problem@title\\[\fboxsep]%
    \BODY 
  \end{tabularx}%
  \par
}
\makeatother
\numberwithin{equation}{section} 

\usepackage[capitalise,compress]{cleveref}
\crefname{section}{Section}{Section} 
\crefname{subsection}{Section}{Section}
\crefname{thm}{Theorem}{Theorems}
\Crefname{thm}{Theorem}{Theorems}
\crefname{corll}{Corollary}{Corollaries}

\title{Computational complexity of sample-based quantum diagonalization}

\author[1,2]{Joel Rajakumar}
\author[1,3]{Su-un Lee}
\author[1,4]{Riccardo Molteni}
\author[2]{Leo Zhou}
\author[1]{Javier Robledo-Moreno}
\author[1]{Kunal Sharma}
\author[1]{Will Kirby}
\author[1]{Abhinav Deshpande}
\affil[1]{\small\it IBM Research}
\affil[2]{\small\it Electrical \& Computer Engineering Department, University of California, Los Angeles, CA, USA}
\affil[3]{\small\it Pritzker School of Molecular Engineering, The University of Chicago, Chicago, IL, USA}
\affil[4]{\small\it Applied Quantum Algorithms $\langle$aQ$a^L$$\rangle$, Leiden University, The Netherlands}

\begin{document}
\maketitle

\begin{abstract}

Sample-based quantum diagonalization (SQD) methods estimate ground-state energies by classically diagonalizing a Hamiltonian in a subspace spanned by configurations sampled from a quantum computer.
One such algorithm, sample-based Krylov quantum diagonalization (SKQD), admits a convergence guarantee under conditions similar to those for quantum phase estimation, with the additional requirement that the ground state be approximately sparse in a known product basis.
This sparsity condition raises the question of whether such methods can
outperform classical algorithms for approximating ground states.
Here we construct a family of local Hamiltonians for which estimating the ground-state energy to a specified inverse-polynomial accuracy is at least as hard as integer factoring, and show that SKQD achieves that accuracy in polynomial time.
More generally, we show that finding a polynomially sized set of configurations on which classical diagonalization certifies low energy is solvable by SKQD and complete for $\FNPFBQP$, the class of search problems solvable on a quantum computer and verifiable on a classical one.
Thus SKQD achieves the full computational power of sample-based methods and can realize any instance of classically verifiable quantum advantage.
These hard instances illustrate problem features that can lead to SKQD  outperforming classical solvers.
We characterize corresponding parameter regimes in which our improved convergence bounds guarantee inverse-polynomial accuracy for SKQD but only constant accuracy for a classical analogue of SKQD, the truncated power method.
\end{abstract}

\section{Introduction}
Estimating ground-state energies of quantum many-body systems is a central problem in chemistry and materials science, and has long motivated the development of quantum algorithms~\cite{kitaev1995quantummeasurementsabelianstabilizer,abrams1999,mcardle2020quantum,bauer2020quantum}.
One such algorithm is sample-based quantum diagonalization~\cite{kanno2023qsci,robledomoreno2025sqd,yu2025quantum}, which samples computational basis states or \emph{configurations} by measuring states prepared on a quantum computer.
The Hamiltonian is then diagonalized classically in the subspace spanned by the sampled configurations, and the lowest eigenvalue of the projected Hamiltonian provides a variational upper bound on the ground-state energy. This bound remains valid even in the presence of noise in the quantum computation.
Sample-based methods have been used to study molecules, quantum impurity models, and spin systems on superconducting quantum processors~\cite{robledomoreno2025sqd,yu2025quantum,jaderberg2026learning}.

In sample-based Krylov quantum diagonalization (SKQD)~\cite{yu2025quantum}, the measured states are real-time Krylov states~\cite{parrish2019quantumfilterdiagonalizationquantum,stair2019multireferencequantumkrylovalgorithm,klymko2022realtime,epperly2022,yoshioka2025krylov}, obtained by evolving an efficiently preparable guiding state under the Hamiltonian for a sequence of equally spaced times. Unlike standard quantum phase estimation \cite{kitaev1995quantummeasurementsabelianstabilizer,abrams1999}, this requires no controlled time evolution.
The configurations sampled from all of these Krylov states together span the variational subspace. In general, sampling from Krylov states is as powerful as arbitrary quantum computation, since time evolution under a local Hamiltonian can encode any quantum circuit \cite{kitaev2002book}.
SKQD, however, uses the samples for a highly constrained purpose: to variationally estimate the ground-state energy of the \emph{same} Hamiltonian that generated them. 
It is therefore unclear \emph{a priori} how much of the computational power of Hamiltonian simulation SKQD can actually exploit. 

SKQD admits a rigorous convergence guarantee for ground-state energy estimation problems subject to an approximate sparsity condition~\cite{yu2025quantum}.
Consider for example a local Hamiltonian with a unique ground state.
Suppose that the spectral gap and the overlap of the guiding state with the ground state are both at least inverse polynomial in the system size.
SKQD is then guaranteed to achieve inverse-polynomial accuracy in polynomial time if the ground state is \emph{approximately sparse} in the computational basis.
Here, approximate sparsity means that the total probability outside a set of polynomially many configurations is sufficiently small relative to the target energy~error.

Finding general conditions under which such approximate sparsity can be expected remains an open question, but in practice sample-based methods have been primarily applied to study molecular electronic structure models where the sparsity condition is motivated heuristically or via perturbation theory.
Indeed, classical selected configuration interaction (SCI) methods~\cite{huron1973cipsi,holmes2016hci} exploit the same sparsity structure, and have been successfully applied to numerous problems in computational chemistry~\cite{tubman2016asci,sharma2017shci,smith2017casscf,yao2020g2}.
However, that fact immediately suggests the question of whether quantum sampling can offer an advantage over SCI methods, which was the subject of recent debate~\cite{reinholdt2025critical,belagali2026efficientclassicalsimulationlargescale}. 

A recent experiment on an IBM Heron processor resolved this question against SCI specifically~\cite{kirby2026observation}: SKQD found the ground state of a 49-qubit Hamiltonian on which standard SCI methods fail, although other non-SCI classical solvers succeed (preventing this from being a general instance of quantum advantage).
It is worth noting that the Hamiltonian instances in that work were synthetic, so resolving the question for useful problems remains open.
The same work~\cite{kirby2026observation} also noted the applicability of the truncated power method (TPM)~\cite{yuan2013truncated} for ground-state energy estimation, and observed that the prior analysis of TPM in Ref.~\cite{yuan2013truncated} yields provable convergence under similar conditions to those of SKQD.
TPM is a classical diagonalization method that performs power iteration while retaining only a fixed number of the largest-magnitude amplitudes at each step.
Subsequent work~\cite{chandra2026groundstateenergyestimation} brought the conditions for convergence of TPM even closer to those of SKQD, showing that given a classically specified sparse guiding state with sufficient overlap, TPM efficiently estimates the ground-state energy whenever the ground state has polynomially bounded $\ell_1$ norm, which is a type of approximate sparsity for a normalized state with exponential dimension.
Although these approximate-sparsity conditions sufficient for TPM and SKQD are not identical, their similarity motivates the guiding question of this work:

\begin{quote}
\raggedright
\emph{Can SKQD provide quantum advantage for ground-state energy estimation?}
\end{quote}

We show that the answer to the above question is ``yes'', assuming that no randomized polynomial-time classical algorithm solves integer factoring.
Specifically, we construct a family of 6-local Hamiltonians for which SKQD provably achieves a certain inverse-polynomial accuracy in polynomial time, which suffices to solve a decision version of factoring\footnote{Given integers $N\ge2$ and $K$, decide whether the smallest prime factor of $N$ is at most $K$.}
 (Theorem~\ref{thm:embedding}). Further, each Hamiltonian has a unique ground state which is inverse polynomially close to a single computational
basis state (a more stringent condition than approximate sparsity) and has inverse polynomial overlap with the explicit guiding state $\ket{+} \otimes \ket{0}^{\otimes n-1}$.
Crucially, this result is not specific to factoring. Via classical polynomial-time reductions, SKQD can realize any instance of quantum advantage whose solution can be classically verified by an $\NP$ witness.

\subsection{Complexity characterization of SKQD}

Our main result on the complexity of SKQD is a general reduction that includes factoring as a special case.
Recall the \emph{guided local Hamiltonian}  (GLH) problem~\cite{gharibian2023dequantizingquantumsingularvalue}:
given a local Hamiltonian on $n$ qubits and an efficiently preparable guiding state with at least inverse-polynomial\footnote{Throughout this work, unless otherwise specified, we assume ``polynomial'' and other related terms to mean as a function of the system size $n$.} overlap with the ground space, the task is to decide whether the ground-state energy lies below a threshold $a$ (the \textsc{yes} case) or above a second threshold $b$ (the \textsc{no} case), with $b>a$ and the thresholds separated by an inverse-polynomial \emph{promise gap} $\varepsilon := b-a \geq 1/\poly(n)$.
Quantum phase estimation performed on the guiding state solves this problem efficiently, and the problem is $\mathsf{BQP}$-complete~\cite{aharonov2007adiabaticquantumcomputationequivalent,gharibian2023dequantizingquantumsingularvalue}, even for 2-local Hamiltonians~\cite{cade2023glh}.

To characterize the computational power of SKQD, we consider the GLH problem with the additional restrictions that the Hamiltonian has an inverse-polynomial spectral gap and a ground-space projector that is sufficiently close in operator norm to the projector onto the span of computational basis states.
For a unique ground state, the latter condition simply requires proximity to a single computational basis state. We show that SKQD solves this restricted problem in polynomial time, regardless of the ground-space dimension (Theorem~\ref{thm:skqd-efficient}).

On a \textsc{yes} instance of the GLH problem, the sampled configurations form an $\mathsf{NP}$ witness with high probability: a classical verifier diagonalizes the Hamiltonian in their span and checks whether the lowest eigenvalue is closer to $a$ than $b$.
The restricted GLH problem therefore lies in $\mathsf{RBQP}$, the class of problems in $\mathsf{NP}$ for which a polynomial-time quantum algorithm can find a valid witness with bounded error on every \textsc{yes} instance (Definition~\ref{def:rbqp}).\footnote{See also the entry for $\mathsf{RBQP}$ in the \emph{Complexity Zoo}, \url{https://complexityzoo.net/Complexity_Zoo:R\#rbqp}.}
Conversely, we show that every problem in $\mathsf{RBQP}$ reduces in classical polynomial time to a guided local Hamiltonian instance that satisfies the above promises and has a product guiding state with sparsity two (Theorem~\ref{thm:embedding}). 
The restricted GLH problem is therefore $\mathsf{RBQP}$-complete, and SKQD plays the same role for it that phase estimation plays for the general GLH problem that is $\mathsf{BQP}$-complete.
Since it is believed that there are quantumly solvable problems that are not classically verifiable, e.g. outside of $\mathsf{RBQP}$, this shows that SKQD is likely strictly less powerful than quantum phase estimation.
In exchange, SKQD's \textsc{yes} answers are classically verifiable, such as the instances corresponding to factoring. 

\begin{figure}[ht]
\centering
\begin{tikzpicture}[x=1cm,y=1cm,font=\footnotesize,line cap=round,line join=round]

  \definecolor{cQMA}{HTML}{6B6B6B}
  \definecolor{cBQP}{HTML}{0072B2}
  \definecolor{cRBQP}{HTML}{009E73}
  \definecolor{cCL}{HTML}{D55E00}     
  \definecolor{cNP}{HTML}{CC79A7}
  \definecolor{cNS}{HTML}{E69F00}     
  \definecolor{cND}{HTML}{7F4FB3}     

  \providecommand{\classical}{\mathsf{RP}}
  \providecommand{\poly}{\mathrm{poly}}

  \def\ovalat#1#2#3#4{(#1,#2) ellipse [x radius=#3,y radius=#4]}
  \def\cx{12.75}                                 
  \def\yQ{3.55}\def\aQ{3.55}\def\bQ{3.55}        
  \def\yB{3.25}\def\aB{2.60}\def\bB{3.00}        
  \def\yN{2.65}\def\aN{2.95}\def\bN{2.35}        
  \def\yR{2.65}\def\aR{2.25}\def\bR{2.10}        
  \pgfmathsetmacro{\xC}{\cx}                     
  \def\yC{1.36}\def\aC{1.20}\def\bC{0.46}
  \def\lx{\cx-0.60}\def\ly{2.10}\def\lang{115}\def\lNS{1.14}
  \def\hit#1#2#3#4{%
     \pgfmathsetmacro{\hu}{(\lx-\cx)/#3}\pgfmathsetmacro{\hv}{(\ly-#2)/#4}%
     \pgfmathsetmacro{\hdu}{cos(\lang)/#3}\pgfmathsetmacro{\hdv}{sin(\lang)/#4}%
     \pgfmathsetmacro{\hA}{\hdu*\hdu+\hdv*\hdv}%
     \pgfmathsetmacro{\hB}{\hu*\hdu+\hv*\hdv}%
     \pgfmathsetmacro{\hC}{\hu*\hu+\hv*\hv-1}%
     \pgfmathsetmacro{#1}{(-\hB+sqrt(\hB*\hB-\hA*\hC))/\hA}}
  \hit{\lR}{\yR}{\aR}{\bR}
  \hit{\lB}{\yB}{\aB}{\bB}
  \hit{\lQ}{\yQ}{\aQ}{\bQ}
  \coordinate (pND) at (\lx,\ly);
  \coordinate (pNS) at ($(pND)+(\lang:\lNS)$);
  \coordinate (pR)  at ($(pND)+(\lang:\lR)$);
  \coordinate (pB)  at ($(pND)+(\lang:\lB)$);
  \coordinate (pQ)  at ($(pND)+(\lang:\lQ)$);
  \def\rH{5.88}
  \def\rG{5.04}\def\rA{4.20}\def\rB{3.36}\def\rT{2.52}\def\rF{1.68}
  \def\tTop{6.30}\def\tMid{5.46}\def\tBot{1.26}\def\tR{9.02}   
  \def\kND{4.05}\def\kNS{5.15}\def\kR{6.25}\def\kB{7.35}\def\kQ{8.45}
  \def\kw{.55}                                           
  \filldraw[fill=cQMA!9,draw=cQMA,line width=.8pt] \ovalat{\cx}{\yQ}{\aQ}{\bQ};
  \fill[cBQP!10] \ovalat{\cx}{\yB}{\aB}{\bB};
  \fill[cNP,fill opacity=.16] \ovalat{\cx}{\yN}{\aN}{\bN};
  \draw[cBQP,line width=.8pt] \ovalat{\cx}{\yB}{\aB}{\bB};
  \draw[cNP,line width=.8pt]  \ovalat{\cx}{\yN}{\aN}{\bN};
  \fill[cRBQP!13] \ovalat{\cx}{\yR}{\aR}{\bR};
  \fill[cCL!16] \ovalat{\xC}{\yC}{\aC}{\bC};
  \draw[cRBQP,line width=.8pt] \ovalat{\cx}{\yR}{\aR}{\bR};
  \draw[cCL,line width=.8pt] \ovalat{\xC}{\yC}{\aC}{\bC};

  \def\halo#1#2#3{%
     \foreach \a in {0,30,...,330}
        \node[#1,text=white] at ($#2+(\a:.85pt)$) {#3};
     \node[#1] at #2 {#3};}

  \node[text=cQMA!55!black,font=\small]  at (\cx,6.72) {$\mathsf{QMA}$};
  \node[text=cBQP!75!black,font=\small]  at (\cx,5.95) {$\mathsf{BQP}$};
  \halo{text=cNP!60!black,font=\small}{(\cx+\aN,\yN)}{$\mathsf{NP}$}
  \node[text=cRBQP!65!black,font=\small] at (\cx,4.27) {$\mathsf{RBQP}$};
  \node[text=cCL!70!black,font=\small]   at (\xC,\yC) {$\classical$};

  \tikzset{exfont/.style={font=\fontsize{5.5}{6.4}\selectfont\itshape},
           ex/.style={exfont,inner sep=1pt,align=left,anchor=west}}
  \node[ex,text=cNS!72!black] at ($(pNS)+(.14,0)$) {Sparse Quantum Chem.};
  \node[ex,text=cND!80!black] at ($(pND)+(.14,0)$) {Factoring};

  \foreach \k/\col in {\kND/cND,\kNS/cNS,\kR/cRBQP,\kB/cBQP,\kQ/cQMA}
     \fill[\col!9] (\k-\kw,\tBot) rectangle (\k+\kw,\tTop);
  \draw[black!60,line width=.7pt] (0,\tTop) -- (\tR,\tTop);
  \draw[black!45,line width=.4pt] (0,\tMid) -- (\tR,\tMid);
  \foreach \y in {4.62,3.78,2.94,2.10}
     \draw[black!12,line width=.4pt] (0,\y) -- (\tR,\y);
  \draw[black!60,line width=.7pt] (0,\tBot) -- (\tR,\tBot);

  \node[anchor=west,inner sep=0pt,text=black!70,align=left] at (0,\rH) {Promises on local\\[-1pt]Hamiltonian problem};
  \tikzset{pdot/.style={circle,inner sep=0pt,minimum size=6pt,fill=#1,draw=white,line width=.8pt}}
  \foreach \k/\col in {\kND/cND,\kNS/cNS,\kR/cRBQP,\kB/cBQP,\kQ/cQMA}
     \node[pdot=\col,minimum size=7pt] at (\k,\rH) {};

  \def\row#1#2#3{%
     \node at (.24,#1) {#2};
     \node[anchor=west,inner sep=0pt,align=left] at (.56,#1) {#3};}
  \row{\rG}{(0)}{Guiding state\\[-1pt] overlap with $\Pi_H$}
  \row{\rA}{(1)}{Sparsity of\\[-1pt] guiding state}
  \row{\rB}{(2)}{Spectral gap}
  \row{\rT}{(3)}{$\mathsf{rank}(\Pi_H)$}
  \row{\rF}{(4)}{Approximate\\[-1pt] sparsity of $\Pi_H$}

  \def\bonusmix{45}
  \def\yes#1#2#3{\draw[#1!85!black,line width=1.1pt] (#2-.075,#3+.005) -- (#2-.02,#3-.06) -- (#2+.085,#3+.085);}
  \def\no#1#2{\draw[black!32,line width=.8pt] (#1-.07,#2) -- (#1+.07,#2);}
  \def\val#1#2#3#4{\node[text=#1!80!black,draw=#1!85!black,line width=.5pt,rounded corners=3.2pt,
        inner sep=1.5pt,minimum width=.42cm,minimum height=.38cm,font=\scriptsize] at (#2,#3) {#4};}
  \def\bonus#1#2#3{\draw[#1!\bonusmix,line width=1.1pt] (#2-.075,#3+.005) -- (#2-.02,#3-.06) -- (#2+.085,#3+.085);}
  \def\bval#1#2#3#4{\node[text=#1!80!black,inner sep=0pt,font=\scriptsize] at (#2,#3) {#4};}
  \def\any#1#2{\no{#1}{#2}}
  \def\ipoly{$1/\mathrm{poly}$}\def\ppoly{$\mathrm{poly}$}
  \foreach \y/\s in {\rG/\geq,\rA/\leq,\rB/\geq,\rT/\leq,\rF/\leq}
     \node[anchor=east,inner sep=0pt] at (\kND-\kw-.10,\y) {$\s$};
  \foreach \k/\col in {\kND/cND,\kNS/cNS,\kR/cRBQP,\kB/cBQP} {\val{\col}{\k}{\rG}{\ipoly}}
  \no{\kQ}{\rG}
  \bval{cND}{\kND}{\rA}{$2$} \bval{cNS}{\kNS}{\rA}{\ppoly} \bval{cRBQP}{\kR}{\rA}{$2$} \bval{cBQP}{\kB}{\rA}{\ppoly}
  \no{\kQ}{\rA}
  \foreach \k/\col in {\kND/cND,\kNS/cNS,\kR/cRBQP} {\val{\col}{\k}{\rB}{\ipoly}}
  \bval{cBQP}{\kB}{\rB}{\ipoly} \any{\kQ}{\rB}
  \bval{cND}{\kND}{\rT}{$1$} \val{cNS}{\kNS}{\rT}{\ppoly} \any{\kR}{\rT} \bval{cBQP}{\kB}{\rT}{$1$} \any{\kQ}{\rT}
  \val{cND}{\kND}{\rF}{$1$} \val{cNS}{\kNS}{\rF}{\ppoly} \val{cRBQP}{\kR}{\rF}{$1$} \any{\kB}{\rF} \any{\kQ}{\rF}

  \def\legY{0.12}\colorlet{cLeg}{black!65}
  \tikzset{leg/.style={anchor=west,inner sep=0pt,text=black!70,font=\scriptsize}}
  \val{cLeg}{0.24}{\legY+.44}{}  \node[leg] at (0.56,\legY+.44) {denotes promises used in  SKQD/QPE convergence guarantees};
  \no{0.24}{\legY}  \node[leg] at (0.56,\legY) {denotes no promise};

  \node[pdot=cQMA]  at (pQ) {};
  \node[pdot=cBQP]  at (pB) {};
  \node[pdot=cRBQP] at (pR) {};
  \node[pdot=cNS]   at (pNS) {};
  \node[pdot=cND]   at (pND) {};
\end{tikzpicture}
\caption{\emph{Left:} Each column describes a family of local Hamiltonian problems specified by the indicated promises, where $\Pi_H$ denotes the projector onto the ground space.
Boxed entries indicate the promises used to establish polynomial-time convergence of SKQD (purple, yellow, and green) or quantum phase
estimation (blue).
A dash indicates that no corresponding promise is imposed.
The purple column denotes a local Hamiltonian problem that embeds the factoring problem, and this is the easiest of the problems we consider.
The yellow family allows polynomially bounded ground-space degeneracy and approximate sparsity, a regime of potential relevance to quantum chemistry.
The green, blue, and gray families are $\mathsf{RBQP}$-complete, $\mathsf{BQP}$-complete, and $\mathsf{QMA}$-complete, respectively.
\emph{Right:} Each colored dot represents the decision problem
specified by the corresponding column on the left.
A dot on the boundary of a complexity class indicates completeness for that class, while a dot in its interior indicates membership.
The diagram is schematic and does not intend to assert any unproved separations between complexity classes.}
  \label{fig:bounds}
\end{figure}
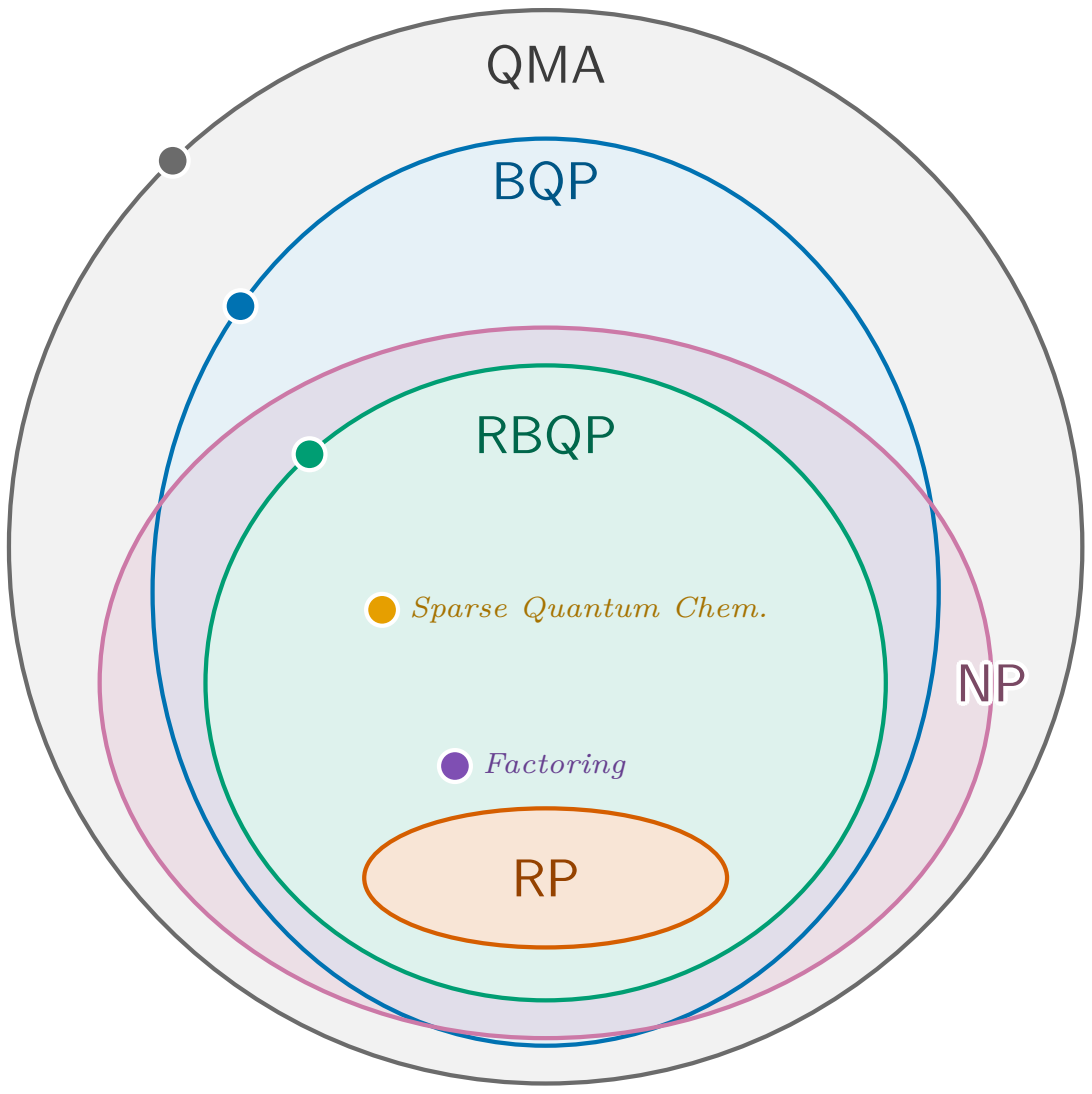

It is also of interest to study the set of witnesses produced by the SKQD algorithm, and more generally, any sample-based quantum diagonalization procedure that outputs classical $\NP$ witnesses for low ground-state energy.
This is formalized through \emph{search} problems, where the desired output of an algorithm is not a binary decision, but a polynomial-length witness string satisfying a mathematical relation on the input.
One can ask what search problems can be solved by running SKQD.
For the guided local Hamiltonian, a witness can be any set of polynomially many configurations whose span certifies a low energy.
We show that the problem of finding such a witness is complete for $\FNPFBQP$, the class of 
search problems whose witnesses are efficiently checkable classically and easy to find quantumly.
The upper bound, i.e. containment in $\FNPFBQP$, applies to any efficient sample-based quantum diagonalization procedure that produces such a certificate with bounded error. The matching hardness result shows that there is no loss in computational power by restricting the quantum step of the sample-based procedure to time evolution under the very Hamiltonian being diagonalized (Krylov sampling).
Figure~\ref{fig:bounds} summarizes the known complexity-theoretic results of the local Hamiltonian problem with various promises.

Our reduction applies the Feynman--Kitaev circuit-to-Hamiltonian construction~\cite{kitaev2002book,gharibian2023dequantizingquantumsingularvalue} to quantum circuits that produce witnesses accepted by a classical verifier. In its standard form, this construction yields a ground state known as a `history state', which is a uniform superposition of the computational states at successive steps of the circuit, each labeled by the corresponding clock value. The all-zero state at the initial clock step has inverse-polynomial overlap with this history state and thus serves as a guiding state~\cite{aharonov2007adiabaticquantumcomputationequivalent,gharibian2023dequantizingquantumsingularvalue}. Our key modification is to remove the usual initial-time penalty that fixes the input state to the all-zero state and instead introduce
a final-time penalty obtained from a second
circuit-to-Hamiltonian mapping applied to the classical verifier's circuit~\cite{tseitin}.
On \textsc{yes} instances, the resulting ground space is spanned by history states each ending in a single computational basis configuration encoding an accepted witness.
Biasing these history states toward the final clock step then ensures the desired approximate sparsity condition~\cite{bausch2018analysis}.
Crucially, despite these modifications, it can be shown that the all-zero initial state retains inverse-polynomial overlap with the ground space.
Together with an inverse-polynomial spectral gap, these properties guarantee efficient convergence of SKQD.
Finally, we show that every set of configurations whose span certifies low energy must contain a final-time configuration encoding an accepted witness.

\subsection{Comparing quantum and classical convergence guarantees}
While the above complexity-theoretic characterization shows that SKQD has a quantum advantage for the hardest problems in \RBQP, it remains open whether it has a large quantum speedup for typical instances. Towards this, we also pin down certain features of a local Hamiltonian problem that allow SKQD's convergence guarantees to be matched by classical methods.
In particular, we analyze the truncated power method (TPM) mentioned earlier.

We sharpen the convergence bounds for both TPM and SKQD in Section~\ref{sec:main_tpm_skqd}, placing them on as close to an even footing as we can.
By treating dominant configurations and the remaining probability weight separately, our TPM bounds cover some ground states with exponentially large $\ell_1$ norm in the computational basis, improving upon the prior work that showed convergence under a polynomial bound on the $\ell_1$ norm~\cite{chandra2026groundstateenergyestimation}.
For SKQD, the original convergence proof~\cite{yu2025quantum} required a lower bound on individual dominant probabilities, which we eliminate.

Assuming factoring is classically hard, TPM's guarantees must fail for some SKQD-solvable problems.
We illustrate this comparison explicitly in Section~\ref{sec:comparisons}.
The two guarantees differ in how much ground-state probability they allow outside the dominant configuration(s), which we refer to as the tail probability $\tau^2$. 
Our SKQD bound tolerates a tail probability set by the target energy error $\epsout$ alone; in particular, the tolerance does not depend on the guiding state overlap $\delta$ (this enters the analysis elsewhere).
Our TPM bounds instead require $\tau^2$ to be small compared with $\delta^2\epsout$, or, in the gap-dependent analysis, compared with a quantity that also scales with  $\delta^2$.
On \textsc{yes} instances of the factoring construction, the guiding state overlaps with the history state only at clock time zero, so biasing the history toward its final configuration suppresses the tail probability and the squared overlap together, i.e. $\tau^2/\delta^2$ does not decay with system size.
Using the above distinction and assuming factoring is classically hard, we show that for every polynomial TPM cutoff there are infinitely many factoring instances on which neither TPM bound in Section~\ref{sec:main_tpm_skqd} certifies convergence, whereas SKQD achieves the required accuracy (Theorem~\ref{thm:factoring-tpm-obstruction}).

Beyond the formal hardness result, the observations above highlight a concrete parameter regime in which SKQD's convergence bounds certify higher accuracy than TPM's bounds.
Consider the problem class where the spectral gap tends to zero.
As noted above, the accuracy that SKQD's bounds guarantee is set by the tail probability $\tau^2$, with the set of configurations to consider part of the tail formally determined by an optimization---see Section~\ref{sec:main_tpm_skqd}.
For example, if $\tau^2$ tends to zero faster than the gap, that would be sufficient for SKQD to resolve the energy with error smaller than the gap.
On the other hand, suppose that at every polynomial TPM cutoff, $\tau^2$ remains comparable to or larger than $\delta^2$, so that $\tau^2/\delta^2=\Omega(1)$. 
The vanishing gap then rules out the gap-dependent TPM guarantee (Theorem~\ref{thm:tpm}), while the gap-independent Theorem~\ref{thm:tpm-gapfree} yields an error bound that is limited to a constant since it depends on the same ratio $\tau^2/\delta^2$.
So for example, if $\tau^2$ and $\delta^2$ both vanish at the same inverse-polynomial rate for some problem class, SKQD can reach inverse-polynomial accuracy, while TPM's bounds are limited to constant accuracy.
We hope that this regime can inform the ongoing search for practical and useful advantage cases for SKQD.

Finally, our reduction allows us to construct two further families of local Hamiltonians exhibiting quantum advantage for SKQD,
by instead relaxing assumptions used in existing
classical convergence guarantees.
In the first case, the guiding state has inverse-polynomial
overlap with an approximately sparse ground space, yet its
normalized projection onto the ground space need not itself
be approximately sparse (e.g. this can occur when the ground space is exponentially degenerate).
In the second case, the guiding state has zero overlap
with the ground space, yet SKQD still efficiently estimates
the ground-state energy.

\paragraph{Organization.}
In Section~\ref{sec:complexity}, we state the complexity-theoretic results and outline the reduction, which we prove in Appendix~\ref{app:theorem}.
In Section~\ref{sec:main_tpm_skqd}, we provide the convergence bounds for SKQD and TPM.
In Section~\ref{sec:comparisons}, we compare these bounds on the factoring instances.
We additionally examine their dependence on the spectral gap, the initial overlap, and the target accuracy.

\section{Main complexity-theoretic results} \label{sec:complexity}
We start by reviewing the local Hamiltonian problem.
Let $H$ be an $n$-qubit Hamiltonian with eigenvalues $E_0\le\cdots\le E_{2^{n}-1}$, and let $\Pi_H$ be the orthogonal projector onto the ground space of eigenstates whose eigenvalues equal $E_0$.
Then we define:
\begin{problem}{LocalHamiltonian, $\mathsf{LH}(k,a,b)$}
Input & A description of a $k$-local Hamiltonian $H = \sum_i h_i$ on $n$ qubits with $h_i \succeq 0$ and $\|H\| \leq 1$, two numbers $a$ and $b$ with $b>a$ and $b-a \geq 1/\poly(n)$\\
Output & \textsc{yes} if the ground-state energy $E_0 \leq a$, \\
& \textsc{no} if $E_0 \geq b$, promised that one of them is the case.
\end{problem}

This problem is equivalent (up to deterministic classical polynomial-time reductions) to the task of estimating the ground-state energy to inverse-polynomial additive precision, with the promise gap $b-a$ determining the required precision.

\begin{fact}
Fix $0<\gamma<1$ with $\gamma\ge 1/\poly(n)$.
Suppose a uniform polynomial-time algorithm decides $\mathsf{LH}(k,a,b)$ for arbitrary threshold locations with $b-a=\gamma$.
Then we can estimate $E_0$ to additive error $\gamma$ using $O(\log(1/\gamma))$ queries.
\end{fact}
\noindent
This fact is a simple consequence of binary search.

In this Section, we will focus on decision problems and the associated search problems, so that we can classify SKQD-solvable tasks within existing complexity classes.
In Sections~\ref{sec:main_tpm_skqd} and \ref{sec:comparisons}, we will study the algorithms for the energy estimation problem more directly.

The local Hamiltonian problem is known to be $\mathsf{QMA}$-complete, i.e., it is unlikely to be efficiently solved by quantum computers.
Most fault-tolerant algorithms for quantum chemistry are based on phase estimation targeting a low-energy state, and this motivates asking about the complexity of the local Hamiltonian problem given such a state as input.
In fact, it is sufficient to consider a provided `guiding state' that is merely promised to have significant overlap with the ground space: phase estimation returns the ground-state energy with probability equal to the squared overlap, so an overlap of $1/\poly(n)$ suffices for a polynomial-time quantum algorithm, as recognized since the earliest phase-estimation algorithms for eigenvalue problems~\cite{kitaev1995quantummeasurementsabelianstabilizer,abrams1999} (note, a random state has overlap $1/\exp(n)$).

\begin{itemize}
    \item[(0)] A provided guiding state $\ket{u}$  overlaps the ground space (and an efficient quantum circuit to prepare it is available):
    \begin{align}
        \|\Pi_H\ket{u}\| \geq \delta \geq 1/\poly(n).
    \end{align}
\end{itemize}

Gharibian and Le~Gall~\cite{gharibian2023dequantizingquantumsingularvalue} formalized the local Hamiltonian
problem under promise~(0) as the \emph{guided local Hamiltonian problem} and
proved it to be $\mathsf{BQP}$-hard\footnote{These decision classes are sometimes stated with a ``Promise" prefix, e.g. $\mathsf{PromiseBQP}$, in prior work since they require a promise gap, but we omit this for clarity.} at inverse-polynomial precision; since phase
estimation places it in $\mathsf{BQP}$, it is $\mathsf{BQP}$-complete, i.e. unlikely to be solved by classical computers.
In fact, the problem remains \(\mathsf{BQP}\)-complete even under three additional promises that, at first sight, might appear to reduce its computational complexity \cite{aharonov2007adiabaticquantumcomputationequivalent,gharibian2023dequantizingquantumsingularvalue}.
For a Hamiltonian $H$, we write $\Delta_{H}=E_{\mathsf{rank}(\Pi_H)}-E_0$ for the spectral gap above the ground space.
Note that this is equal to \(E_1-E_0\) when the ground state is unique.
We call a quantum state \emph{$s$-sparse} if it is a superposition of at most $s$ computational basis states\footnote{In this work, we sometimes also use the terms ``bitstrings'' or ``configurations'' in place of computational basis states.}, weighted arbitrarily.
The three additional promises under which the problem remains BQP-complete are:
\begin{itemize}
    \item[(1)] The provided guiding state $\ket{u}$ is $\poly(n)$-sparse and an efficient classical description is available.
    \item[(2)] Both \textsc{yes} and \textsc{no} instances have a spectral gap $\Delta_H \geq 1/\poly(n)$ above the ground space.
    \item[(3)] The ground state of $H$ is unique: $\mathsf{rank}(\Pi_H) = 1$.
\end{itemize}

The quantum algorithm that solves the general guided local Hamiltonian problem is quantum phase estimation. We are interested in the subclass of such problems that can be solved by SKQD, which is a  potentially weaker algorithmic primitive. 

We observe first that all sample-based diagonalization methods return a set $S$ of sampled bitstrings and the lowest energy in their span,
\begin{align}
 E_S=\lambda_{\min}(H[S])
 =\min_{\|v\|=1,\,\supp(v)\subseteq S}\bra vH\ket v,
\end{align}
where $H[S]$ is the principal submatrix indexed by $S$.
When the algorithm achieves the required accuracy in polynomial time, on \textsc{yes} instances it finds a polynomial-size set with $E_S\le(a+b)/2$. 
This solves a classically verifiable search problem along the way to the decision problem. 
The associated search problem is simply to find a polynomial-size set $S$ whose span has sufficiently low minimum energy.
This is classically verifiable because the verifier can construct
$H[S]$ from the local terms of $H$ and compare its smallest
eigenvalue with the threshold in polynomial time\footnote{Formally, we define a valid support to be any
set $S$ accepted by the following deterministic classical
polynomial-time verifier. The verifier computes $E_S$ to
additive error $(b-a)/8$ and accepts if the estimate is
at most $a+(b-a)/4$. This accepts every $S$ with
$E_S\le a+(b-a)/8$ and only sets with $E_S<(a+b)/2$.}.
Thus, if a sample-based method decides a family of local Hamiltonian problems in polynomial time, it also solves a search problem in $\mathsf{FNP \cap FBQP}$. Consequently, the corresponding decision problem, with \textsc{yes} instances corresponding to low ground-state energies, belongs to the complexity class $\mathsf{RBQP} \subseteq \mathsf{NP} \cap \mathsf{BQP}$, where $\RBQP$ is defined as the class of decision problems in $\mathsf{NP}$ whose witnesses can be produced by a polynomial-time quantum algorithm. 

In the following subsections, we will show that SKQD in fact saturates its upper bound, i.e. we can embed ($\mathsf{FNP} \cap \mathsf{FBQP}$)-hard search problems and $\mathsf{RBQP}$-hard decision problems into local Hamiltonians and guiding states for which we can guarantee SKQD convergence.
In other words, SKQD captures the class of quantum-findable ground states that are also classically verifiable.

\subsection{Embedding classically hard problems in local Hamiltonians with SKQD convergence guarantees}

We introduce the parameter $\tau_s$  to capture how far the ground space is from a subspace spanned by $s$-sparse basis states:
\begin{align}
    \label{eq:projector-sparsity}\tau_s(\Pi_H)\coloneqq  \inf_{\substack{V \text{ a set of orthonormal $s$-sparse states}\\
    |V| \leq \mathsf{rank}(\Pi_H)}} \|\Pi_H -\sum_{v \in V} \ket{v}\bra{v}\|_{\mathrm{op}}.
\end{align}
Our convergence bounds in Section~\ref{sec:main_tpm_skqd} show that $\tau_s(\Pi_H)$ is a key parameter in determining the energy error achievable by SKQD in polynomial time.
Here, we consider the following ``strong'' promise:
\begin{itemize}
\item[(4)] The ground space is close (relative to the desired precision) to a subspace spanned by computational basis states:
        \begin{align}
            \tau_1(\Pi_H) \leq \sqrt{b-a}/16.
        \end{align}
\end{itemize}
Promise (4) still permits an arbitrarily degenerate ground space.
For applications to quantum chemistry, we also consider ground states dominated by polynomially many configurations.
This motivates an alternative pair of promises that relaxes the sparsity requirement and bounds the degeneracy.

\begin{itemize}
    \item[(3')] The ground space is polynomially degenerate: $\mathsf{rank}(\Pi_H) \le \poly(n).$
    \item[(4')] The ground space is close (relative to the desired precision) to a subspace spanned by $\poly(n)$-sparse states: $\tau_{\poly(n)}(\Pi_H) \leq \sqrt{b-a}/16.$
\end{itemize}

We can now state the SKQD guarantees for both tasks.
\begin{theorem}[SKQD solves guided local Hamiltonian given approximate sparsity and spectral gap]\label{thm:skqd-efficient}
    Given any $\mathsf{LH}(k,a,b)$ problem that satisfies either
    \begin{itemize}
        \item[(A)] promises (0), (2) and (4), or
        \item[(B)] promises (0), (2), (3'), and (4'),
    \end{itemize}
    SKQD decides the $\mathsf{LH}$ decision problem in polynomial time with probability at least $2/3$. It also solves the search problem: on every \textup{\textsc{yes}} instance, SKQD also returns a valid set $S$ of $\poly(n)$ bitstrings with $E_S\le(a+b)/2$ with probability at least $2/3$.
\end{theorem}
The above theorem collects two different results in our paper: Theorem~\ref{thm:skqd-efficient}(A) is proven in Appendix \ref{app:theorem}, while Theorem~\ref{thm:skqd-efficient}(B) is proven in Appendix~\ref{sec:runtime-costs}.

We next show that, even with a sparse guiding state, the instances covered by \cref{thm:skqd-efficient}(A) retain the full complexity of both tasks.

\begin{theorem}[Decision and search hardness within the SKQD-solvable regime] \label{thm:embedding}
Any $\mathsf{RBQP}$ language $L$ admits a classical polynomial-time reduction to a family of $\mathsf{LH}(6,a,b)$ decision problems with $b-a \geq 1/\poly(n)$ that satisfy promises (0), (1), (2), and (4). 
Furthermore, every search problem $\mathcal{P}$ in $\FNPFBQP$ reduces to finding such a valid support $S$ with $E_S \leq (a+b)/2$ under the same promises. 
In particular, if $L$ or $\mathcal{P}$ corresponds to integer factoring, the reduction also satisfies promise (3).
\end{theorem}

\begin{corollary}[Dequantization of SKQD implies $\mathsf{RBQP}\subseteq\mathsf{BPP}$]\label{cor:factoring-hardness}
The existence of a uniform randomized polynomial-time classical algorithm that estimates the ground energy for every $\mathsf{LH}$ problem instance produced in Theorem~\ref{thm:embedding} to additive error $\epsout = (b-a)/4$ with success probability at least $2/3$ would imply $\mathsf{RBQP}\subseteq\mathsf{BPP}$, and in particular, integer factoring would have a randomized polynomial-time classical algorithm.
\end{corollary}
\noindent
In other words, assuming factoring has no randomized polynomial-time classical algorithm, no uniform polynomial-time classical method can reproduce SKQD's energy-estimation guarantee on all SKQD-solvable instances.  

Note that the $\mathsf{LH}$  decision and search problems in Theorem~\ref{thm:embedding} are also contained in $\mathsf{RBQP}$ and $\mathsf{FNP} \cap \mathsf{FBQP}$, respectively, due to their SKQD-solvability from \cref{thm:skqd-efficient}. Hence, they constitute, to our knowledge, the first natural complete problems for these two complexity classes.
\begin{corollary}[Complete problems for $\mathsf{RBQP}$ and $\mathsf{FNP} \cap \mathsf{FBQP}$]
    $\mathsf{LH}(k,a,b)$  with promises (0), (1), (2), and (4) is $\mathsf{RBQP}$-complete for $k \geq 6$. Furthermore, the corresponding search problem of finding a valid support $S$ with $E_S \leq (a+b)/2$ is $(\mathsf{FNP \cap FBQP})$-complete.
\end{corollary}

Thus, SKQD plays the same role for $\mathsf{RBQP}$ and $\mathsf{FNP} \cap \mathsf{FBQP}$ as quantum phase estimation plays for $\mathsf{BQP}$: each algorithm efficiently solves a local Hamiltonian problem complete for the corresponding complexity class\footnote{Note, SKQD can also solve $\mathsf{coRBQP}$-complete problems by reversing the interpretation of the decision output, and it remains open whether $\mathsf{RBQP} \neq \mathsf{coRBQP}$. }. Figure~\ref{fig:bounds} summarizes the complexity of the decision problems under the different promises.

\subsection{Features of local Hamiltonians for which SKQD provides quantum advantage}

Only promises (0), (2) and (4) were used for SKQD convergence bounds in part (A) of Theorem~\ref{thm:skqd-efficient}. Moreover, the Hamiltonian embedding also satisfies (1) and (3) when applied to the factoring problem, i.e. the conditional classical hardness persists with a sparse product guide and a unique ground state. Thus, the main insight of our work is that the mechanism by which SKQD provides quantum advantage is not due to the absence of any of the promises (0)--(4). Rather, as we will identify more precisely in later sections, the quantum advantage of SKQD comes from its ability to handle arbitrarily low inverse polynomial guiding state overlap in promise (0) without tightening the sparsity tolerance in promise (4), so that $\delta$
may be much smaller than $\tau_1(\Pi_H)$. We expand on this briefly below.

As a first observation, note that a trivial classical method can handle the situation when the guiding state overlap is sufficiently larger than the distance to a ground space spanned by computational basis vectors.
\begin{remark}[When the guiding state already contains a good configuration]
\label{rem:classical-endpoint}
Suppose promises (0), (1) and (4) hold and $\delta > \tau_1(\Pi_H)$.
At least one configuration in the guiding state has energy at most $E_0+(b-a)/256$. On \textsc{yes} instances, that configuration alone is a valid support.
Evaluating the energies $\bra zH\ket z$ of all configurations in the guiding state therefore solves both tasks classically.
To see this, recall from \cref{eq:projector-sparsity} that there is a set $B$ of computational basis states whose projector $P_B=\sum_{z\in B}\proj z$ satisfies $\|\Pi_H-P_B\|_{\mathrm{op}}=\tau_1(\Pi_H)$.
Then
\begin{align}
 \|P_B\ket u\|\ge\|\Pi_H\ket u\|-\|(\Pi_H-P_B)\ket u\|
 \ge\delta-\tau_1(\Pi_H)>0 ,
\end{align}
so some configuration $z$ of the guiding state lies in $B$, and every $z\in B$ satisfies $\bra zH\ket z-E_0\le\tau_1(\Pi_H)^2\le(b-a)/256$.
\end{remark}
Our hard instances evade this classical algorithm because
the guiding-state overlap $\delta$ can be polynomially
smaller than $\tau_1(\Pi_H)$.
In Section~\ref{sec:comparisons}, we show how this same
feature obstructs the convergence guarantees of more
sophisticated classical methods such as TPM.

In addition to our main observation about guiding state overlap in the presence of promises (0)--(4), we also note a few qualitatively different avenues by which SKQD can provide quantum advantage by removing a promise. 

First, search problems with exponentially many valid witnesses arise in the random-oracle\footnote{which may be instantiated with cryptographic primitives such as SHA2} separation of Yamakawa and Zhandry~\cite{yamakawa2022} and may arise in decoded quantum interferometry~\cite{jordan2024dqi}.
When embedding such problems via our reduction, the ground
space has exponential rank on \textsc{yes} instances,
violating both promises (3) and (3').
Nevertheless, the ground space remains close to a subspace
spanned by computational basis states, satisfying promise (4).
Crucially, although the guiding state has inverse-polynomial overlap with the ground space, in this scenario its normalized projection onto the ground space can have exponentially large support and need not be approximately sparse. 
While the convergence guarantees for classical methods such
as TPM require sufficient overlap with an individual
approximately sparse ground state, the overlap requirement
for SKQD in Theorem~\ref{thm:skqd-efficient}(A) depends
only on the total ground-space overlap $\|\Pi_H\ket u\|$.

Another similar setting is the absence of promise (0), the overlap of a guiding state. In Appendix~\ref{sec:misc-overlap}, we show that the same encoding of $\mathsf{RBQP}$ problems can be modified so that the guiding state has zero overlap with the ground space, and yet SKQD efficiently estimates the energy.
However, unlike the previous cases where we relax certain convergence criteria, in this setting SKQD convergence is guaranteed only for the particular class of Hamiltonians we choose and cannot be turned into a general convergence condition that does not require promise (0). Indeed, it is known that if the other promises (2)--(4) are satisfied but not the promise of a guiding state (0) or (1), the problem can be \QCMA-hard under randomized reductions \cite{valiant1986npeasydetectingunique,aharonov2022pursuituniquenessextendingvaliantvazirani,deshpande2022importancespectralgapestimating}.

\subsection{Sketch of the embedding technique} \label{sec:proof-sketch}
In this section, we give the construction behind Theorem~\ref{thm:embedding}.
Fix a relation $R\in\FNPFBQP$ and let $L$ be the problem of deciding whether a witness exists.
For concreteness the reader may keep factoring in mind, where the quantum algorithm returns a witness (the factors) that a classical circuit can check.
The construction uses only the classical circuit that verifies $R$ and a quantum circuit that finds witnesses, which exists because of the promise that $R \in \FBQP$.

Let $n$ be the input bit length for some problem in $\mathsf{RBQP}$.
Let the classical Boolean verification circuit with fan-in at most two that checks the $\NP$ witness (i.e., implementing the relation $R$) be denoted $V$.
A standard encoding of classical circuits (the Tseitin encoding~\cite{tseitin}) converts $V$ into a Hamiltonian $H_{\rm verify}$ on
$\poly(n)$ qubits, comprising the witness bits and auxiliary bits that record the step-by-step computation of $V$, with the following properties:
\begin{itemize}
    \item $H_{\rm verify}$ is a sum of $\poly(n)$ projectors, each diagonal in
    the computational basis and acting on at most three qubits;
    \item for a computational basis state $\ket w$, $H_{\rm verify}\ket w=0$ if
    and only if $w$ consists of a valid witness together with the accepting
    computation of $V$ on it, in which case we call $w$ \emph{accepting};
    \item every other computational basis state has integer-valued energy at least $1$.
\end{itemize}
Viewed as a local Hamiltonian decision problem $\mathsf{LH}(3,a,b)$, $H_{\rm verify}$ (after normalization) already satisfies several of our promises. Its eigenstates are computational basis states, and on \textsc{yes} instances,  $H_{\rm verify} \ket{w}=0$ ($a = 0$). On \textsc{no} instances, no accepting state exists, so the ground energy of $H_{\rm verify}$ is at least $1/\poly(n)$ after normalization ($b = 1/\poly(n)$).
Each additional violated constraint in $H_{\rm verify}$ introduces an energy penalty of $1$ so the spectral gap of $H_{\rm verify}$ is at least $1/\poly(n)$ after normalization
(promise (2)). If the $\mathsf{NP}$ problem has only one accepting witness, e.g. the sorted list of factors, then $\ket{w}$ is unique (promise (3)). And the ground space is spanned by computational basis states
so $\tau_1(\Pi_{H_{\rm verify}})=0$ (promise (4)). What is missing from this construction so far is a way to specify a sparse guiding state with sufficient ground-space overlap without already knowing a witness (promises (0) and (1)).

We follow the strategy of Aharonov \textit{et al.}~and Gharibian and Le Gall \cite{gharibian2023dequantizingquantumsingularvalue,aharonov2007adiabaticquantumcomputationequivalent}, who observed that when the Feynman-Kitaev circuit-to-Hamiltonian mapping is performed on quantum computations that start from the all-zero state, then the all-zero state has inverse polynomial overlap with the ground state (i.e., it is a guiding state satisfying promises (0) and (1)).
In the following, we will describe the embedding with the decision version of the problem in mind.
We consider the quantum computation that prepares a superposition of (possibly exponentially many) witnesses in the \textsc{yes} case, starting from the all-zero state. In particular, consider the quantum circuit that constructs this state and then reversibly evaluates the verifier $V$ gate by gate. The resulting circuit $U$, decomposed into $T$ one- and two-qubit
gates acting on $m=\poly(n)$ qubits, satisfies
\begin{align}
 U\ket{0^{m}}=\sum_w \alpha_w\ket w,
 \qquad \sum_w|\alpha_w|^2=1,
 \qquad \sum_{w:H_{\text{verify}}\ket w=0}|\alpha_w|^2\ge2/3
 \quad\text{on \textsc{yes} instances},
\end{align}
where each $\ket w$ is a computational basis string; on \textsc{no} instances, no string is accepting.
Applying the Feynman--Kitaev (FK) circuit-to-Hamiltonian mapping to $U$ introduces an additional register of size $T$ we call the `clock' register which stores $\ket t=\ket{1^t0^{T-t}}$.
We will generally put the work register first and the clock register second in notation.
The standard construction involves
\begin{align}
    H_{\text{in}} &= \left(\sum_{j\in\text{work}}\proj1_j\right)\otimes\proj0_1\\
    H_{\text{clock}} &= \sum_{t =1}^{T-1} \ket{01}\bra{01}_{t,t+1}\\
    H_{\text{prop}} &=  \frac12\sum_{t=1}^T\Big[
 I\otimes(\proj{100}+\proj{110})_{t-1,t,t+1}\\
 &\quad-U_t\otimes(\ket{110}\bra{100})_{t-1,t,t+1}
 -U_t^\dagger\otimes(\ket{100}\bra{110})_{t-1,t,t+1}\Big].
\end{align}
At the clock boundaries, the fixed values are $1$ at position $0$ and $0$ at position $T+1$; these are omitted from the local operators.
Combining these terms gives the standard Feynman–Kitaev Hamiltonian, whose unique ground state is a history state that overlaps with the all-zero initial state.
\begin{equation}
 \Pi_{(H_{\text{in}}+ H_{\text{clock}} +  H_{\text{prop}})}=\left(\frac{\sum_{t=0}^T  U_{t}\ldots U_1 \ket{0^{m}} \otimes |t\rangle}{\sqrt{T+1}}\right)\left(\text{h.c.}\right),
 \label{eq:history}
\end{equation}
where h.c. denotes the Hermitian conjugate, and empty gate products are the identity.

A key observation is that if we remove $H_{\text{in}}$, then the ground space is completely degenerate over all valid history states for the unitary $U$.
If we then add the $H_{\text{verify}}$ term acting only on the final clock step, the ground space becomes degenerate over all history states that correspond to a valid witness at this final clock step:
\begin{equation}
    \Pi_{(H_{\text{clock}} +  H_{\text{prop}} + H_{\text{verify}}\otimes \ket{1}\bra{1}_T)} = \sum_{w:H_{\text{verify}}\ket w=0}
    \left(\frac{\sum_{t=0}^{T} U_{t+1}^\dagger\cdots U_T^\dagger\ket w\otimes\ket t}{\sqrt{T+1}}\right)
    \left(\text{h.c.}\right)
    \quad\text{(\textsc{yes} instances)}.
\end{equation}
As an illustration, suppose an idealized factoring circuit satisfies $U\ket{0^m}=\ket w$ for the unique accepting string $w$.
In this special case, imposing $H_{\rm in}$ at the initial clock step or $H_{\rm verify}$ at the final clock step yields the same unique history state.
The construction in Appendix~\ref{app:theorem} only requires bounded-error factoring, as provided by Shor's algorithm~\cite{shor1997}.
The difference emerges when considering problems where the embedded quantum circuit produces a superposition of witnesses (e.g. Yamakawa-Zhandry \cite{yamakawa2022}). The standard Feynman-Kitaev encoding results in a unique history state starting from the all-zero state and ending in a (possibly exponentially) large superposition.
Our modification replaces this with a (possibly exponentially) degenerate ground space over history states, each with a different initial state that, instead of being specified directly, is constrained to yield a computation that terminates in a final computational basis state that is an accepting witness.

Our modification retains the guiding state overlap with the all-zero state (as we show in Appendix~\ref{app:theorem}), but the ground space is not very sparse because each history state for a witness $w$ consists of the entire history of the quantum computation (e.g. each step of Shor's algorithm).
However, there are known techniques to bias the history state towards the final state \cite{bausch2018analysis}.
That is, we will construct $H_{\text{prop}}'$ such that,
\begin{equation}
\label{eq:biased_history}
\begin{aligned}
    \Pi_{(H_{\text{clock}}+H_{\text{prop}}'
    +H_{\text{verify}}\otimes\ket{1}\bra{1}_T)}
    ={}& \sum_{w:H_{\text{verify}}\ket w=0}
    \Bigg(\sqrt{1-(\beta/2)^2}\ket w\otimes\ket T
    \\
    &+\frac{\beta}{2\sqrt T}\sum_{t=0}^{T-1}
    U_{t+1}^\dagger\cdots U_T^\dagger
    \ket w\otimes\ket t\Bigg)(\text{h.c.})
    \quad\text{(\textsc{yes} instances)},
\end{aligned}
\end{equation}
where $0<\beta\le1$ is a \emph{bias parameter}.
Roughly, the ground state encoded by $H_{\text{prop}}'$ has probability mass $\beta^2/4$ encoding the history of the original circuit and the remaining fraction $1-\beta^2/4$ encoding the final output of the computation. 
\Cref{eq:biased_history} satisfies the sparsity promise with parameter $\tau_1(\Pi_H) \leq \beta/2$.
We show this explicitly in Appendix~\ref{app:theorem}, but for intuition, note that the projector is $(\beta/2)$-close to the projector onto valid witnesses at the final time step, i.e. $\sum_{w:H_{\text{verify}}\ket w=0}\ket{w}\ket{T}\bra{w}\bra{T}$.

The final issue is that on \textsc{no} instances there are no accepting histories, so the sparsity argument for \textsc{yes} instances does not apply.
Following Refs.~\cite{ambainis2014physicalproblemsthatslightly,gharibian2023dequantizingquantumsingularvalue}, we add a \emph{selector qubit} $s$ whose two values label independent blocks of the Hamiltonian.
For $s=0$ we keep the history construction above, after normalization.
For $s=1$ we give the all-zero work and clock registers energy $b$ and charge an additional $b$ for each bit set to one.
Choosing $b$ strictly between zero and the minimum energy of the first block on \textsc{no} inputs ensures that the second block contains the ground state exactly when there is no witness.
The resulting Hamiltonian is
\begin{align}
    H &= \proj0_s \otimes \frac{H_{\text{clock}} +  H_{\text{prop}}' + H_{\text{verify}}\otimes \ket{1}\bra{1}_T}{\text{normalization}}
 +\proj1_s\otimes b \Bigl(I+\sum_{i \in \text{clock,work}} \proj1_i\Bigr).
\end{align}
The formal proof of Theorem~\ref{thm:embedding} in Appendix~\ref{app:theorem} computes the normalization, gives $H_{\text{prop}}'$ explicitly, and computes $a,b,\delta$.
Importantly, we can show that the precision required to differentiate between \textsc{yes} and \textsc{no} instances ($b-a$) is set by the size of the quantum circuit for witness preparation and the classical circuit for verification, i.e. does not depend on the tunable bias parameter $\beta$.
The choice of $\beta$ determines the bounds on $\delta$ and $\tau_1(\Pi_H)$.
Thus, we can set $\beta$ to be any inverse polynomial small enough that SKQD can resolve \textsc{yes} and \textsc{no}, i.e. to satisfy promise (4) that $(16\tau_1(\Pi_H))^2 \leq b-a $.

\section{Improved convergence bounds for SKQD and TPM}\label{sec:main_tpm_skqd}
In this section, we give convergence guarantees for SKQD and TPM.
For SKQD, we give sampling and energy bounds in terms of a Krylov witness or the ground state selected by the guiding state.
For TPM, we give a unique-ground-state convergence bound and an energy-estimation bound that also allows degeneracy.

We give convergence conditions for estimating the ground energy of a Hamiltonian $H$ on $n$ qubits, starting from a reference state $\phi_0$.
Write $E_0$ for the ground energy and $\epsout>0$ for the target additive error.

\subsection{TPM convergence}
\label{sec:tpm_convergence}

The previous best result on TPM convergence comes from Chandra \emph{et al.}~\cite{chandra2026groundstateenergyestimation}, who proved that TPM yields an energy error that scales with the $\ell_1$ norm of the ground state, a measure of approximate sparsity.
We extend this result to permit a dense tail with bounded total probability, even when its $\ell_1$ norm would be exponentially large.
All proofs are in Appendix~\ref{sec:tpm}.

Let $H$ be an $n$-qubit Hamiltonian with eigenvalues $E_0\le\cdots\le E_{2^{n}-1}$ and $\psi$ be a normalized ground state.
When $E_0$ is degenerate, any ground state will do, so it can be selected according to the properties that will follow.
Choose a shift $c\ge E_{2^{n}-1}$ with $c>E_0$, and write $A\coloneqq cI-H$ and $\Lambda\coloneqq c-E_0>0$.
The eigenvalues of $A$ are $c-E_j$, so its leading eigenvectors are precisely the ground states of $H$.
Let $\phi_0$ be the normalized initial state, with overlap amplitude $\delta\coloneqq |\braket{\psi}{\phi_0}|>0$, so the overlap probability is $\delta^2$.

Let $k\le 2^{n}$ be a positive integer that will specify the number of configurations that TPM will preserve from iteration to iteration.
Let the truncation map $\Pk$ retain the $k$ largest-magnitude components of its input vector in the computational basis and zero the others, breaking ties arbitrarily.
TPM iterates by performing
\begin{equation}\label{eq:tpm-iteration}
  \phi_{t+1}=\frac{\Pk(A\phi_t)}{\|\Pk(A\phi_t)\|}.
\end{equation}
We also define $B_s$ to be the set of $s$ computational basis states selected by $P_s(\psi)$, including any selected states with zero amplitude.
As in Refs.~\cite{kirby2026observation,chandra2026groundstateenergyestimation}, we will analyze the convergence of TPM by studying the tangent of the angle of the iterate to the ground state, which we can define as follows for a generic vector $v$ with $\braket{\psi}{v}\neq0$:
\begin{equation}\label{eq:tangent-definition}
  T_\psi(v)\coloneqq \frac{\|(I-\ket{\psi}\bra{\psi})v\|}{|\braket{\psi}{v}|}.
\end{equation}
This quantity is invariant under nonzero rescaling of $v$.

For any normalized state $v$, write $\tau_s(v)$ as shorthand for $\tau_s(\ket v\bra v)$, using the projector definition in \cref{eq:projector-sparsity}.
For $1\le s\le2^n$, this gives the identity
\begin{equation}\label{eq:tail}
  \tau_s(v)=\tau_s(\ket v\bra v)=\|v-P_s(v)\|=\|P_s^\perp(v)\|,
\end{equation}
where $P_s^\perp$ is the orthogonal complement of $P_s$.
Thus $\tau_s(v)^2$ is the probability outside the $s$ largest-magnitude components of $v$.

Before we state our results, define
\begin{equation}\label{eq:rho}
  \rho_k\coloneqq \min_{1\le s\le 2^{n}}\left\{\tau_s(\psi)+\frac{\|P_s(\psi)\|_1}{\sqrt{k}}\right\}.
\end{equation}
This quantity measures the ground state's concentration in configuration space relative to the TPM cutoff $k$, by expressing a tradeoff between the $s$ ``dominant'' configurations handled by the $\ell_1$ norm of $P_s(\psi)$, and the $\ell_2$-norm of the remaining tail, captured by $\tau_s(\psi)$.
To see this, note that $\|P_s(\psi)\|_1^2$ is an effective number of configurations in $B_s$, weighted by the probability of $B_s$.
Thus the second term in \cref{eq:rho} measures the square-root of the ratio of that effective number of configurations to the TPM cutoff.
\Cref{eq:rho} subsumes the global-$\ell_1$ bound of Ref.~\cite{chandra2026groundstateenergyestimation}, since the right-hand side is $\|\psi\|_1/\sqrt{k}$ when $s=2^{n}$.

\begin{theorem}[TPM ground-state convergence]\label{thm:tpm}
Suppose the ground state of $H$ is unique, with spectral gap $\Delta\coloneqq E_1-E_0>0$, and write $\gamma\coloneqq \Delta/\Lambda\in(0,1]$ for the relative spectral gap.
Let $\phi_0$ be a normalized initial state with $\delta\coloneqq|\braket{\psi}{\phi_0}|>0$.
If $\rho_k$ satisfies
\begin{equation}\label{eq:safe-tpm}
  \rho_k^2\le\frac{\gamma^2\delta^2}{16},
\end{equation}
then every TPM iterate $\phi_t$ has nonzero ground-state overlap and, for every integer $t\ge0$,
\begin{equation}\label{eq:tpm-tangent}
  T_\psi(\phi_t)\le
    \frac{e^{-t\gamma/2}}{\delta}+\frac{2\rho_k}{\gamma}.
\end{equation}
As a result, if
\begin{equation}\label{eq:tpm-time}
  t\ge\frac2\gamma\log\frac{\gamma}{\rho_k\delta},
\end{equation}
then the energy expectation of the iterate satisfies:
\begin{equation}\label{eq:tpm-energy}
  0\le\bra{\phi_t}H\ket{\phi_t}-E_0
    \le\frac{9\Lambda\rho_k^2}{\gamma^2}.
\end{equation}
Diagonalizing on any configuration subspace containing $\phi_t$ preserves that energy guarantee.
\end{theorem}
The algorithmic control we have over the final energy error bound is the TPM cutoff $k$, which essentially defines the memory budget of the algorithm, and which enters via $\rho_k$ as defined in \cref{eq:rho}.
By increasing $k$, we can make $\rho_k$ smaller at a rate depending on the nature of the approximate sparsity of $\psi$ as discussed above.

The proof roughly follows the tangent-contraction method of~\cite{kirby2026observation,chandra2026groundstateenergyestimation}: the power step gives $T_\psi(A\phi_t)\le(1-\gamma)T_\psi(\phi_t)$, while truncation can reduce the ground-state overlap.
Our extension bounds this loss by splitting $\psi=P_s(\psi)+(\psi-P_s(\psi))$, with the two parts controlled by $\|P_s(\psi)\|_1/\sqrt{k}$ and $\tau_s(\psi)$, respectively; optimizing over $s$ gives the parameter $\rho_k$.
Under \cref{eq:safe-tpm}, a sharper contraction bound for the recurrence analyzed in~\cite[Lemma~4.4]{chandra2026groundstateenergyestimation} gives geometric decay of the tangent's excess above $2\rho_k/\gamma$, yielding \cref{eq:tpm-tangent}.
The energy error is at most $\Lambda T_\psi(\phi_t)^2$, giving \cref{eq:tpm-energy} at the stated iteration count.

Energy estimation also admits a guarantee without a spectral-gap or uniqueness assumption.
For this result, define
\begin{equation}\label{eq:nu-tail}
  \nu_k\coloneqq \min_{1\le s\le 2^{n}}\left\{
    \frac{2\tau_s(\psi)^2}{\delta}+\frac{\|P_s(\psi)\|_1}{\sqrt{k}}\right\}.
\end{equation}
The quantity $\nu_k$ functions similarly in Theorem~\ref{thm:tpm-gapfree} to $\rho_k$ in Theorem~\ref{thm:tpm}, merely with a modified first term inside the minimization, so its interpretation is similar.
Once again, the choice $s=2^{n}$ gives $\|\psi\|_1/\sqrt{k}$, recovering the global-$\ell_1$ sufficient condition of Ref.~\cite{chandra2026groundstateenergyestimation}.

\begin{theorem}[Gap-independent TPM energy estimation]\label{thm:tpm-gapfree}
For target energy error $0<\epsout<\Lambda$, if our cutoff $k$ and number of iterations $t$ satisfy
\begin{equation}\label{eq:gapfree-conditions}
  \nu_k\le\frac{\epsout\delta}{4\Lambda},
  \qquad
  t\ge1+\frac{2\Lambda}{\epsout}\log\frac2{\delta},
\end{equation}
then TPM is well-defined through iteration $t$, and the expected energy of its final iterate satisfies
\begin{equation}\label{eq:gapfree-energy}
  0\le\bra{\phi_t}H\ket{\phi_t}-E_0\le\epsout.
\end{equation}
A known upper bound on $\Lambda$ may replace $\Lambda$ in these sufficient conditions.
\end{theorem}

For the proof, as in~\cite[Theorem~2.1]{chandra2026groundstateenergyestimation}, energy error above the target $\epsout$ guarantees progress in ground-state overlap under the power step; the task is to keep truncation from erasing that progress.
Our extension bounds the truncation loss using the probability outside $s$ dominant configurations and the $\ell_1$ norm within them, then optimizes over $s$ to obtain $\nu_k$ instead of relying on the full $\|\psi\|_1$.
Substituting this refined loss bound into the same convergence argument as in \cite{chandra2026groundstateenergyestimation} gives \cref{eq:gapfree-conditions}.

Both theorems concern the final iterate's energy; diagonalizing in any configuration subspace containing that iterate can only improve the estimate.
Their proofs, as well as comparisons with the guarantees of Yuan and Zhang~\cite{yuan2013truncated,kirby2026observation} and Chandra, Wang, and Zhang~\cite{chandra2026groundstateenergyestimation}, are in Appendix~\ref{sec:tpm}.

Theorems~\ref{thm:tpm} and~\ref{thm:tpm-gapfree} assume exact arithmetic, whereas practical implementations compute matrix--vector products and normalization to finite precision.
Even small numerical errors can change which configurations survive truncation when their amplitude magnitudes are nearly tied.
The following lemma bounds the effect of these errors on convergence, allowing us to choose sufficient numerical precision for the runtime guarantees in Appendix~\ref{sec:runtime-costs}.

\begin{lemma}[TPM with inexact matrix multiplication]\label{lem:tpm-inexact}
Assume our matrix-vector multiplications have vector-norm error tolerance $\epsilon_{\mathrm{mv}}>0$.
Define
\begin{align}
  \widehat\rho_k &=\rho_k+2\sqrt{\frac{\epsilon_{\mathrm{mv}}}{\Lambda\delta}}, \label{eq:tpm-inexact-rho} \\
  \widehat\nu_k &=\nu_k+\frac{8\epsilon_{\mathrm{mv}}}{\Lambda\delta}. \label{eq:tpm-inexact-nu}
\end{align}
Then Theorem~\ref{thm:tpm} holds in this setting with $\widehat\rho_k$ in place of $\rho_k$ throughout.
Theorem~\ref{thm:tpm-gapfree} in this setting requires an additional condition $t\epsilon_{\mathrm{mv}}\le\Lambda\delta^2/16$, as well as $\widehat\nu_k$ in place of $\nu_k$ in \cref{eq:gapfree-conditions}, and the resulting error bound is
\begin{equation}\label{eq:tpm-inexact-energy}
  0\le\bra{\phi_t}H\ket{\phi_t}-E_0
    \le\epsout+4t\epsilon_{\mathrm{mv}}.
\end{equation}
\end{lemma}

This is obtained by modifying the preceding exact-arithmetic proofs to write each computed product as $A\phi_j+e_j$, with $\|e_j\|\le\epsilon_{\mathrm{mv}}$, and bounding the perturbation to its ground-state overlap and norm before applying the same truncation bounds.
Enlarging $\rho_k,\nu_k$ to $\widehat\rho_k,\widehat\nu_k$ then recovers the overlap recurrences used in those proofs, including when the perturbation changes which configurations are retained.
For the gap-independent argument, energy monotonicity is replaced by a possible increase of at most $4\epsilon_{\mathrm{mv}}$ per step after the first truncation; summing these increases gives the additional $4t\epsilon_{\mathrm{mv}}$ in \cref{eq:tpm-inexact-energy}.

\subsection{SKQD sampling and energy}
\label{sec:skqd_convergence}

We now turn to analyzing the convergence of SKQD, improving upon prior estimates in Ref.~\cite{yu2025quantum}.
All proofs are in Appendix~\ref{sec:skqd}.
In this Section we assume exact arithmetic; finite precision will be accounted for in the runtime results in Appendix~\ref{sec:runtime-costs} since it factors into the classical cost of the postprocessing.

We begin with a brief description of SKQD to establish the notation.
The algorithm samples the real-time Krylov states
\begin{equation}\label{eq:krylov-states}
  \phi_\ell=e^{-i\ell H\Delta t}\phi_0,\qquad \ell=0,\ldots,d-1,
\end{equation}
for a positive integer $d$ and a real time step $\Delta t$.

Take $M\ge1$ independent computational-basis samples from each Krylov state, and let $S$ be the set of distinct configurations observed across all $Md$ measurements.
For any configuration set $B$, let $P_B$ be the orthogonal projector onto its computational-basis span.
SKQD returns the lowest energy in the sampled subspace:
\begin{equation}\label{eq:skqd-output-energy}
  E_{\mathrm{SKQD}}
    =\min_{\substack{\|v\|=1\\P_Sv=v}}\bra vH\ket v.
\end{equation}
This is the quantity $E_S$ defined in Section~\ref{sec:complexity}.
The classical witness is the list $S$.
The Krylov-space state $\zeta$ used below is an auxiliary state for the convergence analysis and need never be prepared or returned.

Fix a normalized witness state $\zeta$ in the Krylov space, whose energy error is
\begin{equation}\label{eq:witness_energy}
    \epsK=\bra\zeta(H-E_0I)\ket\zeta.
\end{equation}
Fix a representation of $\zeta$ in the Krylov space with coordinate vector $\vec{c}$, i.e.,
\begin{equation}\label{eq:witness_state}
  \zeta=\sum_{\ell=0}^{d-1}c_\ell\phi_\ell,
  \qquad\mathcal C=\sum_{\ell=0}^{d-1}|c_\ell|^2>0.
\end{equation}
Using the tail norm in \cref{eq:tail}, define for any normalized state $u$ and $C>0$
\begin{equation}
\label{eq:R}
    R_{M,\eta,C}(u)\coloneqq\min_{1\le s\le2^n}
    \left\{
        \tau_s(u)^2+\frac{sC}{M}\log\frac{s}{\eta}
    \right\}.
\end{equation}

\begin{theorem}[SKQD sampling and energy guarantees]\label{thm:skqd-sampling}
Let $W \geq E_{2^n-1} - E_0>0$ upper bound the spectral width of $H$.
Fix a target failure probability $\eta\in(0,1)$.
Then if $R_{M,\eta,\mathcal C}(\zeta)<1$,
\begin{equation}\label{eq:skqd-energy-simple}
  0\le E_{\mathrm{SKQD}}-E_0
      \le\left(\sqrt{\epsK}+\sqrt{W R_{M,\eta,\mathcal C}(\zeta)}\right)^2
\end{equation}
with probability at least $1-\eta$ over the $Md$ random measurement outcomes.
\end{theorem}

To lend some intuition to the result and its proof, $R_{M,\eta,\mathcal C}(\zeta)$ bounds the probability weight of $\zeta$ outside the SKQD sampled subspace, with probability at least $1-\eta$.
For a given choice of $s$, defining a number of configurations to consider as ``important to sample'' in the witness $\zeta$, the first term bounds the probability outside these $s$, and the second term bounds the probability weight missed by sampling within those $s$ important configurations.
For the latter, the key observation is that a configuration with weight $p$ in $\zeta$ has probability at most $e^{-Mp/\mathcal C}$ of never being observed, using the representation \cref{eq:witness_state} of $\zeta$ in terms of the Krylov states.
The term then follows from Cauchy--Schwarz and a union bound.
For the energy bound \cref{eq:skqd-energy-simple}, the normalized projection of $\zeta$ into the sampled subspace has a component orthogonal to $\zeta$ of norm at most $\sqrt{R_{M,\eta,\mathcal C}(\zeta)}$.
Applying $(H-E_0I)^{1/2}$ to the parallel and orthogonal components and using the triangle inequality bounds its square-root energy error by $\sqrt{\epsK}+\sqrt{WR_{M,\eta,\mathcal C}(\zeta)}$; the variational principle then gives \cref{eq:skqd-energy-simple}.
The optimization over $s$, together with allowing some lower-probability configurations within the top $s$ to remain unobserved depending on $M$ and $\eta$, is essentially what extends Theorem~\ref{thm:skqd-sampling} beyond the original proof of convergence of SKQD~\cite[Lemmas~3--4]{yu2025quantum}, which requires every configuration in a specified set to be observed.

Note that the witness state $\zeta$ is only used in the analysis; it is not required for implementation.
The proof is in Appendix~\ref{sec:skqd}; Appendix~\ref{sec:projected-energy} gives a sharper optional energy inequality.
The theorem does not directly require a spectral gap or a sparse ground state.
The energy bound is useful when the Krylov witness has low energy and a small tail, but the witness need not approximate the ground state.

A spectral gap and nonzero initial ground-space overlap let us prove existence of a witness that does approximate a ground state, and use it to express the energy bound in ground-state parameters.
Recall that $\Pi_H$ is the projector onto the ground space, and let $\delta$ be the initial overlap amplitude of $\phi_0$ with the ground space:
\begin{equation}
  \delta\coloneqq \| \Pi_H \phi_0\|>0.
\end{equation}
Then define $\psi$ to be whichever ground state is aligned with the projection of $\phi_0$:
\begin{equation}\label{eq:runtime-guided-ground-state}
  \psi\coloneqq \frac{ \Pi_H \phi_0}{\delta}.
\end{equation}
Note that the results for TPM were defined for $\psi$ as an arbitrary ground state, which includes the above definition as one possibility.
If the ground space is nondegenerate, then this $\psi$ as well as the one used for TPM are the unique ground state, up to phase.
Here $\delta$ denotes the actual overlap; in Section~\ref{sec:complexity}, the parameter in promise (0) is only a lower bound on it.
A known positive lower bound suffices for all algorithmic parameter choices below, but the normalization in \cref{eq:runtime-guided-ground-state} uses the actual overlap.

Let $0<\Delta\le W$ be a lower bound on the gap above the ground space.
Use time step $\Delta t=\pi/W$ and a positive odd number $d$ of Krylov states.
Define
\begin{equation}\label{eq:skqd-ground-filter-bound}
    \overline{\eps}_K\coloneqq\frac{24W}{\delta^2}\left(1+\frac{\pi\Delta}{W}\right)^{-(d-1)}
\end{equation}
and
\begin{equation}\label{eq:skqd-ground-coefficient-bound}
  \overline{\mathcal C}\coloneqq\frac1{\delta^2}\min\left\{1,\frac{\Delta}{W}+4\left(1+\frac{\pi\Delta}{W}\right)^{-(d-1)}\right\}.
\end{equation}

\begin{corollary}[SKQD convergence from approximate ground-state sparsity]\label{cor:skqd-ground-convergence}
For any $\eta\in(0,1)$, the SKQD energy after $M$ samples per state satisfies
\begin{equation}\label{eq:skqd-ground-energy}
    0\le E_{\mathrm{SKQD}}-E_0
    \le\left(\sqrt{\overline{\eps}_K}+\sqrt{WR_{M,\eta,\overline{\mathcal C}}(\psi)}\right)^2
\end{equation}
with probability at least $1-\eta$.
For any normalized lowest-energy state $v$ in the sampled subspace, its probability weight outside the ground space satisfies
\begin{equation}\label{eq:skqd-ground-infidelity}
  \|(I- \Pi_H )v\|^2
    \le\frac{E_{\mathrm{SKQD}}-E_0}{\Delta}.
\end{equation}
\end{corollary}

The proof constructs the witness $\zeta$ using the Chebyshev filter of Epperly, Lin, and Nakatsukasa~\cite[Lemma~3.3 and Proposition~3.4]{epperly2022}, also used in the original SKQD proof~\cite{yu2025quantum}, which specifies a linear combination of Krylov states that suppresses excited energies relative to the ground-state component.
This yields a witness whose energy error is bounded by $\overline{\eps}_K$, with squared coefficient norm bounded by $\overline{\mathcal C}$.
We then apply Theorem~\ref{thm:skqd-sampling} to this witness using $\tau_s(\zeta)\le\tau_s(\psi)+\|\zeta-\psi\|$, so that the sampling guarantee that yields \cref{eq:skqd-energy-simple} can be re-expressed in terms of the ground-state tail (note that in \cref{eq:skqd-ground-energy}, $R_{M,\eta,\overline{\mathcal C}}(\psi)$ is a function of $\psi$, not $\zeta$ as in \cref{eq:skqd-energy-simple}).
The additional error from replacing $\zeta$'s tail by the ground-state tail can in fact be rolled into $\overline{\eps}_K$ without further error.
Finally, every excited eigenvalue is at least $\Delta$ above $E_0$, giving the ground-space bound \cref{eq:skqd-ground-infidelity}.

\section{Comparing TPM and SKQD}
\label{sec:comparisons}
\label{sec:runtime}

In this section, we directly compare the convergence properties of the truncated power method and sample-based Krylov quantum diagonalization.
The convergence bounds of Section~\ref{sec:main_tpm_skqd} yield efficient runtimes for both algorithms under similar but distinct conditions.
The fact that the restricted guided local Hamiltonian problem is complete for a problem class containing factoring illustrates that at least in some regime, its performance must sharply differ from that of TPM, subject to the assumption that classical algorithms cannot efficiently solve factoring.
We characterize this parameter regime, and note an additional point of difference between the algorithms, namely their dependence on the spectral gap.
We use the Hamiltonian normalization $0\preceq H\preceq I$ of Section~\ref{sec:complexity}.

\subsection{Separation between TPM and SKQD for hard factoring instances}
\label{ssec:cond_qua_adv}

We now analyze the performance of TPM and SKQD on the instances constructed in our proof of $\RBQP$-hardness.
Assuming TPM cannot efficiently solve hard factoring instances, we already knew that its convergence bounds must fail (by Corollary~\ref{cor:factoring-hardness}): this subsection illustrates the mechanism by which they fail, and explains why those of SKQD do not.

Use the shift $A=2I-H$, and let $W=2$; then $\Lambda=2-E_0\le W$.
Let $\delta^2=|\braket{\psi}{\phi_0}|^2$ be the squared initial ground-state overlap.
The main results on TPM, Theorem~\ref{thm:tpm} (ground-state convergence) and Theorem~\ref{thm:tpm-gapfree} (gap-independent energy estimation), respectively, give the sufficient conditions
\begin{equation}\label{eq:tpm-relative-conditions}
  \frac{\rho_k^2}{\delta^2}\le\frac1{16}\left(\frac{\Delta}{W}\right)^2,
  \qquad
  \frac{\nu_k}{\delta}\le\frac{\epsout}{4W}.
\end{equation}
The definitions of $\rho_k$ and $\nu_k$, \cref{eq:rho} and \cref{eq:nu-tail}, are
\begin{align}
  \frac{\rho_k}{\delta}
    &=\min_{1\le s\le2^n}\left\{
      \sqrt{\frac{\tau_s(\psi)^2}{\delta^2}}
      +\frac{\|P_s(\psi)\|_1}{\delta\sqrt{k}}
      \right\},
      \label{eq:tpm-relative-rho}\\
  \frac{\nu_k}{\delta}
    &=\min_{1\le s\le2^n}\left\{
      \frac{2\tau_s(\psi)^2}{\delta^2}
      +\frac{\|P_s(\psi)\|_1}{\delta\sqrt{k}}
      \right\}.
      \label{eq:tpm-relative-nu}
\end{align}
Thus, the sufficient condition for Theorem~\ref{thm:tpm} is that the minimum in \cref{eq:tpm-relative-rho} is at most $\Delta/(4W)$, whereas the condition for Theorem~\ref{thm:tpm-gapfree} is that the minimum in \cref{eq:tpm-relative-nu} is at most $\epsout/(4W)$.
The factoring result that follows (Theorem~\ref{thm:factoring-tpm-obstruction}) bounds both minima from below, and uses these bounds to prove that neither guarantee is satisfied at polynomial cutoffs $k$ on hard instances.

On a \textsc{yes} input of the factoring specialization in Theorem~\ref{thm:embedding}, the ground state $\psi$ is the biased history of a unique accepting configuration $w$ in the selector-zero sector.
Write $U=U_T\cdots U_1$ as $T$ efficiently specified elementary local gates, and use the bias parameter $\beta$ of Section~\ref{sec:proof-sketch}.
The common initial state is
\begin{equation}\label{eq:factoring-reference}
  \ket{\phi_0}=\ket+\otimes\ket{00\ldots0},
\end{equation}
where the first register is the selector and the zeros include the work and clock registers.

\begin{theorem}[TPM obstruction from diffuse history amplitudes]\label{thm:factoring-tpm-obstruction}
Assume integer factoring has no randomized polynomial-time classical algorithm.
Consider the factoring family above, with $U$ returning its unique accepting configuration with probability at least $2/3$ on \textup{\textsc{yes}} inputs.
For every TPM cutoff $k$ that is polynomial in the factoring input length, there are infinitely many \textup{\textsc{yes}} inputs such that there exists a set $D$ of computational basis states whose clock values are less than the final time $T$ and whose probability satisfies
\begin{equation}\label{eq:factoring-diffuse-support}
  \delta^2<p\coloneqq \sum_{j\in D}|\braket{j}{\psi}|^2\le\frac{5\delta^2}{4},
  \qquad
  |\braket{j}{\psi}|^2\le\frac{\delta^2}{4k}\quad\forall j\in D.
\end{equation}
For these instances, $\rho_k$ and $\nu_k$ satisfy
\begin{equation}\label{eq:factoring-tpm-profiles}
  \frac{\rho_k^2}{\delta^2}>1,
  \qquad \frac{\nu_k}{\delta}>2.
\end{equation}
Both conditions in \cref{eq:tpm-relative-conditions} therefore fail at these cutoffs, for any $0<\epsout<W$.
Since $\Delta/\Lambda\le1$ and $\epsout<\Lambda$ in Theorem~\ref{thm:tpm-gapfree}, the stronger profile bounds also violate the original hypotheses of both theorems.
Neither theorem therefore certifies convergence at these cutoffs.
\end{theorem}

To give an idea of the proof, we first sketch how the properties of $D$ imply \cref{eq:factoring-tpm-profiles}.
In the minimization \cref{eq:tpm-relative-nu}, placing an index $j\in D$ in the support of $P_s(\psi)$ rather than the tail cannot reduce its contribution: $|\braket{j}{\psi}|/(\delta\sqrt{k})\ge2|\braket{j}{\psi}|^2/\delta^2$ by \cref{eq:factoring-diffuse-support}.
Hence we obtain the smallest value for $\nu_k$ by treating every element of $D$ as part of the tail $\tau_s$, so summing the first term in \cref{eq:tpm-relative-nu} over $D$ gives $\nu_k/\delta\ge2p/\delta^2>2$, by \cref{eq:factoring-diffuse-support}, which is the second inequality in \cref{eq:factoring-tpm-profiles}.
The first inequality in \cref{eq:factoring-tpm-profiles} follows directly from this, using \cref{eq:rho,eq:nu-tail}.

To establish the existence of $D$ satisfying \cref{eq:factoring-diffuse-support}, the proof considers a possible classical simulation of $U$ that retains the polynomially many largest-magnitude amplitudes after each gate.
Without enough diffuse probability on a \textsc{yes} instance, i.e. if no set $D$ satisfies \cref{eq:factoring-diffuse-support}, this sparse classical simulation reaches the accepting configuration $w$ with an amplitude we can lower bound.
That lower bound follows by expressing the truncation error as a sum of overlaps between discarded vectors and the circuit states forming $\psi$: when no $D$ exists, the total simulation error is smaller than the magnitude of the exact accepting amplitude, so the simulated amplitude remains nonzero.
If only finitely many \textsc{yes} inputs admitted $D$ satisfying \cref{eq:factoring-diffuse-support}, we could hardcode those instances and use the above classical simulation for all others, thus solving factoring in polynomial time and contradicting the hardness assumption.
The full proof is in Appendix~\ref{sec:comparison-proofs}.

The bounds for TPM fail to certify convergence for hard instances essentially because although the diffuse probability $p$ can vanish, the ratio $p/\delta^2$ stays between $1$ and $5/4$ by \cref{eq:factoring-diffuse-support}.
We discuss this obstruction as a generalizable hardness regime for TPM in Section~\ref{sec:tpm-hardness-regime}.
Under the same circumstances, SKQD can neglect $p$ because the tail condition in Corollary~\ref{cor:skqd-sparse-runtime} is $\tau_s(\psi)^2\le\epsout/4$, independent of $\delta^2$, so all of the configurations that contribute to $p$ can be relegated to the tail (whose probability is $\tau_s(\psi)^2$).
In the construction of Section~\ref{sec:proof-sketch}, the ground energy is $0$ on \textsc{yes} inputs and $b$ on \textsc{no} inputs, where $b>0$ is inverse-polynomial.
Thus accuracy $\epsout=b/4$ suffices to distinguish the two cases.
The construction in Appendix~\ref{app:theorem} chooses an inverse-polynomial bias $\beta>0$ with $(16\beta)^2\le b$; its biased history state puts probability $1-\beta^2/4$ on the final configuration of a \textsc{yes} input, giving
\begin{equation}\label{eq:comparison-fk-sparsity}
  \tau_1(\psi)^2=\frac{\beta^2}{4}
    \le\frac{b}{1024}=\frac{\epsout}{256}
    <\frac{\epsout}{4}.
\end{equation}

Only the clock-zero component of the history state contributes to $\delta^2$, because the initial state in \cref{eq:factoring-reference} has clock zero.
On \textsc{yes} inputs, the biased history in Section~\ref{sec:proof-sketch} distributes probability $\beta^2/4$ equally among clock values $0,\ldots,T-1$.
Reversing $U$ from its final configuration $w$ gives $U^\dagger\ket w$ at clock zero.
Together with the selector-zero probability $1/2$ of the initial state, this gives
\begin{equation}\label{eq:factoring-biased-overlap}
  \delta^2=\frac12\,\frac{\beta^2}{4T}
    \left|\bra wU\ket{0\ldots0}\right|^2
    \in\left[\frac{\beta^2}{12T},\frac{\beta^2}{8T}\right].
\end{equation}
The final interval follows because the factor $|\bra wU\ket{0\ldots0}|^2$ is the probability that $U$ returns the accepting configuration $w$, which is at least $2/3$ on \textsc{yes} inputs.
On \textsc{no} inputs, the selector-zero part of the Hamiltonian in Section~\ref{sec:proof-sketch} has minimum energy greater than $b$, while the selector-one part has its unique minimum $b$ at $\ket1\otimes\ket{0\ldots0}$.
This basis state is therefore the ground state, giving $\tau_1(\psi)=0$ and $\delta^2=1/2$.

The construction also has spectral gap $\Delta\ge b$ in both cases.
Since $b$ and $\beta$ are inverse-polynomial and $T$ is polynomial in the factoring input length, $\delta^{-2}$, $\Delta^{-1}$, and $\epsout^{-1}=4/b$ are polynomially bounded.
The matrix-access, preparation, and evolution costs in \cref{eq:skqd-sparse-runtime} are also polynomial at these parameter values: the Hamiltonian consists of polynomially many bounded local terms with efficiently computable coefficients, and the initial state is a product state.
Corollary~\ref{cor:skqd-sparse-runtime} with $s=1$ therefore gives polynomial total runtime.

\subsection{When tail probability and initial overlap decrease together}
\label{sec:tpm-hardness-regime}

The factoring example illustrates a general distinction between absolute tail probability and tail probability relative to the initial overlap, which provides a regime where the SKQD guarantee applies while the stated TPM guarantees may not.
Suppose a family of Hamiltonians with unique ground states has a polynomially sized set of $s$ significant configurations, and both $\tau_s(\psi)^2$ and $\delta^2$ tend to zero while $\tau_s(\psi)^2/\delta^2$ stays bounded below by a positive constant.
At this fixed support budget $s$, the sufficient TPM tail conditions in Table~\ref{tab:concentration} below fail as $\Delta\to0$ and $\epsout\to0$, while SKQD can still satisfy $\tau_s(\psi)^2\le\epsout/4$.
This observation does not rule out a better choice of $s$ in the TPM profiles; in Theorem~\ref{thm:factoring-tpm-obstruction} we give a stronger obstruction for the factoring family.
With polynomial bounds on $1/\Delta,1/\delta^2,1/\epsout$ and polynomial costs for column evaluation, guiding-state preparation, and Hamiltonian simulation at the required times and precisions, Corollary~\ref{cor:skqd-sparse-runtime} gives polynomial total runtime for SKQD.

For a direct comparison in ground-state parameters, Table~\ref{tab:concentration} lists the tail tolerances of the total-runtime guarantees.
Here $s$ counts significant configurations and $\tau_s(\psi)^2$ is their omitted ground-state probability; the same definition applies to both methods.

\begin{table}[ht]
  \centering
  \begin{tabular}{@{}ll@{}}
    \toprule
    Convergence guarantee & Sufficient tail condition \\
    \midrule
    TPM for a gapped ground state, \cref{eq:tpm-runtime-tail}
      & $\tau_s(\psi)^2 \le \sigma\Delta^2\min\{\delta^2,\epsout\}$ \\
    \addlinespace
    TPM for error $\epsout$, \cref{eq:tpm-runtime-gapfree-tail}
      & $\tau_s(\psi)^2 \le \sigma\delta^2\epsout$ \\
    \addlinespace
    SKQD for error $\epsout$, Corollary~\ref{cor:skqd-sparse-runtime}
      & $\tau_s(\psi)^2 \le \epsout/4$ \\
    \bottomrule
  \end{tabular}
  \caption{Sufficient tail conditions for the total-runtime guarantees in
    Appendix~\ref{sec:runtime-costs}.
    Here $\sigma \ge 1/256$ is the absolute constant in
    Theorem~\ref{thm:tpm-runtime}.
    A listed condition can fail without the algorithm failing.}
  \label{tab:concentration}
\end{table}

The different tolerances can require very different values of $s$ for the same ground state.
For each method in Table~\ref{tab:concentration}, the right-hand side of the tail inequality defines a tail probability tolerance.
At fixed accuracy, SKQD's tail probability tolerance does not shrink with the initial overlap, so the value of $s$ required to satisfy it is independent of the initial overlap.
On the other hand, TPM's gap-independent tolerance is proportional to $\delta^2$, and its gap-dependent tolerance is also proportional to $\delta^2$ when $\delta^2\le\epsout$, so in both cases $s$ may need to grow in order to ensure a sufficiently suppressed tail probability.
Approximate sparsity satisfying the SKQD tolerance therefore need not imply approximate sparsity satisfying the TPM tolerance.

\subsection{Gap, overlap, and accuracy dependence of total runtime}

Using the convergence bounds in Sections~\ref{sec:tpm_convergence} and \ref{sec:skqd_convergence}, one can derive total runtime bounds, accounting for both quantum and classical components for SKQD, and finite precision arithmetic for both TPM and SKQD.
We do so in Appendix~\ref{sec:runtime-costs}.
Here, we summarize the total costs in terms of spectral gap $\Delta$, initial state overlap $\delta$, and target error $\epsout$, in each case holding the remaining parameters fixed.
We assume the hypotheses of Theorem~\ref{thm:tpm-runtime} (the gapped case) and Corollary~\ref{cor:skqd-sparse-runtime} hold, that the costs of column evaluation and guiding-state preparation depend at most logarithmically on $1/\Delta$, $1/\delta^2$, and $1/\epsout$, and that the cost of Hamiltonian simulation grows at most linearly with evolution time, up to logarithmic factors in time and inverse simulation error.
In order to obtain meaningful scalings with respect to $\Delta$, we additionally assume that for those scalings, the target is a fixed infidelity with a unique ground state, since otherwise fixed $\epsout$ and a vanishing gap would yield no asymptotic dependence on $\Delta$ for either algorithm.
For the scalings with $\delta$ and $\epsout$, we assume that the target is energy estimation only.
The results are summarized in Table~\ref{tab:scaling-comparison}.

\begin{table}[ht]
  \centering
  \begin{tabular}{@{}lcc@{}}
    \toprule
    Scaling parameter & TPM & SKQD \\
    \midrule
    Spectral gap $\Delta$
      & $\widetilde{O}(\Delta^{-3})$
      & $\widetilde{O}(\Delta^{-2})$ \\
    \addlinespace
    Overlap $\delta^2$ (when $\delta^2 \le \epsout$)
      & $\widetilde{O}(\delta^{-2})$
      & $\widetilde{O}(\delta^{-2})$ \\
    Target error $\epsout$ (when $\epsout \le \delta^2$)
      & $\widetilde{O}(\epsout^{-1})$
      & $\widetilde{O}(\epsout^{-1})$ \\
    \bottomrule
  \end{tabular}
  \caption{Parameter dependence of the sufficient total-runtime bounds
    for a unique ground state under the assumptions of this subsection.
    The spectral-gap scalings assume fixed target infidelity.
    The other rows concern energy estimation.}
  \label{tab:scaling-comparison}
\end{table}

These scalings are derived rigorously in Appendix~\ref{sec:scaling-comparison-justification}, but we give a sketch of the justification here.
Up to logarithmic factors and a fixed initialization cost, TPM's runtime bound is the product of its iteration count, $O(\Delta^{-1})$, and its cutoff, $O(s\Delta^{-2}\max\{\delta^{-2},\epsout^{-1}\})$, giving the overlap and accuracy entries; for the gap entry, \cref{eq:tpm-tangent} gives fixed target infidelity with cutoff $O(s\Delta^{-2})$ and the same iteration scaling.
For SKQD, $\widetilde O(\Delta^{-1}+s/(\delta^2\epsout))$ circuit executions each use evolution time at most $\widetilde O(\Delta^{-1})$, giving inverse-quadratic gap dependence when $\epsout$ is proportional to $\Delta$ (for fixed target infidelity), and inverse-linear dependence on the squared overlap at fixed energy accuracy.
At fixed energy accuracy, sparse classical postprocessing scales linearly in the number of samples; at fixed target infidelity, the power-iteration argument below gives cost $\widetilde O(|S|/\Delta)=\widetilde O(\Delta^{-2})$, so it does not worsen either dependence.
For the accuracy dependence, successful sampling gives a lowest sampled energy at most $E_0+\epsout/2$, while all higher sampled eigenvalues are at least $E_0+\Delta$ by the min--max principle.
When $\epsout\le\Delta/2$, this separation is at least $\Delta/2$, so power iteration estimates the lowest sampled energy in $\widetilde O(|S|/\Delta)$ operations, where $|S|$ is the number of distinct sampled configurations.
Since $|S|$ is at most the number of samples, both quantum and classical costs are $\widetilde O(\epsout^{-1})$ at fixed gap and overlap.

The main takeaway from Table~\ref{tab:scaling-comparison} is that these single-parameter scalings are identical except for spectral gap, where SKQD offers an inverse-square versus inverse-cube advantage over TPM in total runtime.
This suggests that we may target a small gap as another potential regime for speedup on practical problem instances, assuming the runtime bounds are reflective of performance in practice.

\section{Acknowledgments}
J.R. and L.Z. are supported by Department of Navy Award No.~N000142612399 issued by the Office of Naval Research.
S.L. acknowledges support from the AFOSR MURI (FA9550-21-1-0209) and NSF (OSI-2326767, OSI-2426975, EEC-2550064, OSI-2553578, OSI-2553619).
S.L. is partially supported by the Kwanjeong Educational Foundation. R.M. acknowledges the support of the Dutch Research Council (NWO) through the NWO/NWA project Divide and Quantum (Project No. 1389.20.241).
J.R., S.L., and R.M. completed part of this work during their internships at IBM Research.

\paragraph{Use of AI tools.} 
Generative AI tools were used substantially in this work: in developing the proofs and in drafting/editing the text. The authors directed the work, verified the results, improved exposition, and take full responsibility for the content of this paper.

\begin{appendices}

\section{Hardness Embedding and Proofs}
\label{app:theorem}
We first show how to encode a search problem in a Hamiltonian so that any valid support $S$ yields a witness (\cref{thm:embedding}).
We then show why SKQD can find such a support even when the ground space is highly degenerate (\cref{thm:skqd-efficient}(A)).

For a quantum algorithm $U$ and a classical input $x$, we write $U(x)$ for the random bit string obtained by measuring the output register in the computational basis. We write $\Pr[V(x,U(x))=1]$ for the probability that the measured string $w$ satisfies $V(x,w)=1$.
In a search problem, we are interested in uniform algorithms that output \emph{witnesses} $y$ such that a certain relation $V(x,y)=1$ is satisfied; or output $\bot$ if no such witness exists.

\begin{definition}[$\FNPFBQP$ and $\RBQP$]\label{def:fnp-fbqp}\label{def:rbqp}
A search problem is in $\FNPFBQP$ if there exist a polynomial $p$, a deterministic classical polynomial-time verifier $V$, and a uniform polynomial-time quantum algorithm $U$ such that for every input $x \in \{0,1\}^n$, if $x$ has a witness, then $\Pr\bigl[V(x, U(x)) = 1\bigr] \geq 2/3$, where $U(x) \in \{0,1\}^{p(n)}$.
The class $\RBQP$ consists of the associated decision problems: given $x$, decide whether a witness exists.
\end{definition}
We use the same notation for the corresponding promise classes, with correctness required only on promised inputs.
All reductions are deterministic classical polynomial-time promise-preserving reductions, with efficient classical witness recovery for search problems.

\begin{proof}[Proof of Theorem~\ref{thm:embedding}]
An input $x$ is a \textsc{yes} instance if it has a witness and a \textsc{no} instance otherwise.
As in Section~\ref{sec:proof-sketch}, we now use $U=U_T\cdots U_1$ for the full circuit on $m$ work qubits.
It runs the quantum algorithm, i.e. the witness finder, of Definition~\ref{def:fnp-fbqp} and then reversibly computes the wires of $V$ with $x$ hardwired.
We take $T\ge2$ and each gate $U_t$ to act on at most two qubits.
The string $w$ records all $m$ final work bits, including the proposed witness $y$ and the verifier wires.
The diagonal Hamiltonian $H_{\rm verify}$ counts the number of violated checks in $V$, so $w$ is accepting exactly when $H_{\rm verify}\ket w=0$.
Unless stated otherwise, the verifier ignores the remaining workspace of the witness finder.

Recall that the legal clock states are $\ket t=\ket{1^t0^{T-t}}$ for $0\le t\le T$.
We want the history to concentrate at $t=T$ while retaining some overlap with the initial state at $t=0$.
The bias parameter $0<\beta\le1$ in \cref{eq:biased_history} fixes the clock amplitudes
\begin{align}
 h_t&=\frac{\beta}{2\sqrt T}\quad(0\le t<T),
 & h_T&=\sqrt{1-\beta^2/4}.
\end{align}
Thus the earlier times $t < T$ have a total probability of $\beta^2/4$.
Since their amplitudes are equal, only the last propagation step needs to change.
The last two clock bits change from $10$ to $11$ at this step. We take
\begin{align}
 A_T&=h_T I\otimes\ket{10}_{T-1,T}-h_{T-1}U_T\otimes\ket{11}_{T-1,T},\\
 H_{\rm prop}'&=
 \frac12\sum_{t=1}^{T-1}
 \Big[
 I\otimes(\proj{100}+\proj{110})_{t-1,t,t+1}\\
 &\hspace{13mm}
 -\bigl(U_t\otimes\ket{110}\bra{100}_{t-1,t,t+1}
        +\mathrm{h.c.}\bigr)
 \Big]+\frac{A_T A_T^\dagger}{h_{T-1}^2+h_T^2}.
\end{align}
At $t=1$, clock position $0$ is the fixed boundary value $1$,
so the patterns $100,110$ mean $00,10$ on qubits $1,2$.
Each summand is a projector. For the last one this follows from $A_T^\dagger A_T=(h_{T-1}^2+h_T^2)I$.

Since we omit the input penalty $H_{\rm in}$, we can label each history by its final string $w$ and run the gates backwards.
At time $t$ the work state is $\ket{w_t}=U_{t+1}^\dagger\cdots U_T^\dagger\ket w$, with $\ket{w_T}=\ket w$.
Since $U_t\ket{w_{t-1}}=\ket{w_t}$, propagation connects only neighbors along the path
$\{\ket{w_t}\otimes\ket t\}_{t=0}^T$.
By unitarity these paths are mutually orthogonal and together span the legal-clock space.
We can therefore bound the propagation gap one path at a time.

Fix $w$ and abbreviate $\ket{w_t}\otimes\ket t$ to $\ket t$.
On this path, compare the desired history $\ket h$ with an arbitrary vector $\ket v$ by writing
\begin{align}
 \ket h &=\sum_{t=0}^T h_t\ket t, \qquad \ket v=\sum_{t=0}^T h_t f_t\ket t, \\
 f_t &=\frac{\braket{t}{v}}{h_t}.
\end{align}
Thus $f_t$ is the amplitude at time $t$ relative to the biased history.
If all $f_t$ are equal, $\ket v$ is a multiple of $\ket h$.
Propagation penalizes changes in this ratio. In particular, the two terms in $A_T^\dagger$ give the common factor $h_{T-1}h_T$ multiplying $f_{T-1}-f_T$. Hence
\begin{align}
 \bra v H_{\rm prop}'\ket v
 &=\frac{\beta^2}{8T}\sum_{t=1}^{T-1}|f_t-f_{t-1}|^2
   +\frac{h_{T-1}^2h_T^2}{h_{T-1}^2+h_T^2}|f_T-f_{T-1}|^2\\
 &\ge\frac{\beta^2}{8T}\sum_{t=1}^{T}|f_t-f_{t-1}|^2,
\end{align}
where $h_T\ge h_{T-1}$. In particular, $\ket h$ is the unique ground state on this path.

To bound the gap, take $\ket v$ orthogonal to $\ket h$.
Subtracting $f_T\ket h$ cancels the amplitude at the final time and, by orthogonality, can only increase the squared norm.
Hence
\begin{align}
 \|v\|^2
 &\le \|v-f_T h\|^2
 =\frac{\beta^2}{4T}\sum_{t=0}^{T-1}|f_t-f_T|^2\\
 &\le\frac{\beta^2(T+1)}8\sum_{t=1}^{T}|f_t-f_{t-1}|^2.
\end{align}
For the last step, write $f_T-f_t$ as a sum of $T-t$ successive differences and apply Cauchy--Schwarz. The factors $T-t$ sum to $T(T+1)/2$.
We can then compute a lower bound on $\bra vH_{\rm prop}'\ket v/\|v\|^2$:
\begin{align}
\bra vH_{\rm prop}'\ket v/\|v\|^2 \geq \frac{1}{T(T+1)},
\end{align}
which means the spectral gap is also at least $\frac{1}{T(T+1)}$.
Thus each path has spectral gap at least $\lambda=1/[T(T+1)]$, independently of the bias.

On a legal clock, the last clock qubit is $1$ only at $t=T$.
The term $H_{\rm verify}\otimes\proj1_T$ therefore leaves an accepting path unchanged and adds a penalty of at least $\proj T$ on a rejected path.
Reducing the weight at a rejected endpoint costs propagation energy.
By the gap bound, the sum of the propagation and verification terms on a rejected path is at least
\begin{align}
  \lambda(I-\proj h)+\proj T
  &\succeq \lambda(I-\proj h+\proj T).
\end{align}
Restricting $I-\proj h+\proj T$ to
$\operatorname{span}\{\ket h,\ket T\}$ gives eigenvalues
$1\pm\sqrt{1-|\braket{T}{h}|^2}=1\pm\beta/2$,
while it acts as the identity on the orthogonal complement.
Thus every rejected path has minimum energy at least
\begin{align}
  \frac{1-\beta/2}{T(T+1)}
  &\geq\frac{1}{2T(T+1)}.
\end{align}
The legal-clock space is invariant. Its orthogonal complement has energy at least one under $H_{\rm clock}$ because every illegal clock contains the pattern $01$.

We consider the norm of the biased clock Hamiltonian described so far.
There are at most $m+1$ verification terms, $T-1$ clock terms, and $T$ propagation terms, all of norm one.
This gives at most $m+2T$ projectors. Hence
\begin{align}
 \left\|H_{\rm clock}+H_{\rm prop}'
       +H_{\rm verify}\otimes\proj1_T\right\|&\leq m+2T.
\end{align}
After dividing by $m+2T$, accepting histories have energy zero and every rejected path has energy at least $1/[2(m+2T)T(T+1)]$.
This separates the two cases, but on \textsc{no} inputs we still need a ground state that is easy to describe.

We add a \emph{selector qubit} $s$ to label two independent blocks.
The $s=0$ block contains the computation. In the $s=1$ block we ensure the all-zero string has energy $b$, and also ensure that each work or clock bit set to 1 has an additional energy $b$.
Choosing $b$ halfway between zero and the lower bound for rejected paths gives
\begin{align}
 a&=0,\qquad
 b=\frac{1}{4(m+2T)T(T+1)},\\
 H&=
 \proj0_s\otimes
 \frac{H_{\rm clock}+H_{\rm prop}'
       +H_{\rm verify}\otimes\proj1_T}{m+2T}
 +\proj1_s\otimes b\Bigl(I+\sum_{i \in \text{clock,work}} \proj1_i\Bigr).
\end{align}
The largest terms touch two work qubits, three clock qubits, and the selector.
Thus $H$ is at most $6$-local, and $\|H\|\leq1$ since $b(1+m+T)\le1$.
On \textsc{yes} instances, accepting histories give $E_0=0$.
On \textsc{no} instances, the $s=0$ block has energy at least $2b$, so $E_0=b$ and
$\Pi_H=\proj1_s\otimes \proj{0^m}_{\rm work}\otimes\proj0_{\rm clock}$. The preceding bounds also give $\Delta_H\geq b$ in both cases.

Putting the selector in an equal superposition gives a two-string guiding state for both cases,
\begin{align}
 \ket u&=\ket+_s\otimes\ket{0^m}\otimes\ket0.
\end{align}
On \textsc{yes} instances only the time-zero term of each accepting history contributes to the overlap.
The selector contributes a factor $1/2$ to the squared overlap, the biased clock contributes $h_0^2=\beta^2/(4T)$, and the remaining sum is the success probability of the witness finder. Thus
\begin{align}
 \|\Pi_H\ket u\|_2^2
 &=\frac{\beta^2}{8T}
   \sum_{w:\,H_{\rm verify}\ket w=0}
   |\bra w U\ket{0^m}|^2
 \geq\frac{\beta^2}{12T}.
\end{align}
On \textsc{no} instances the squared overlap is $1/2$.
Thus $\delta=\beta/\sqrt{12T}$ is a lower bound on the overlap amplitude in both cases.

Decreasing $\beta$ reduces the overlap at time zero but concentrates each history more tightly on its final configuration.
On \textsc{yes} inputs let $P_B$ project onto the accepting endpoints
$B=\{(0,w,1^T):H_{\rm verify}\ket w=0\}$, in selector, work, and clock order.
Consider
\begin{align}
 \|\Pi_H-P_B\|_{\rm op}
 &=\|\proj h-\proj T\|_{\rm op}
 =\sqrt{1-h_T^2}=\frac{\beta}{2},
\end{align}
since the accepting paths are orthogonal and the operator norm is simply the maximum over paths. Each path gives the same value $\frac{\beta}{2}$.
Since $\tau_1$ minimizes this distance over computational-basis projectors of at most the ground-space rank, $\tau_1(\Pi_H)\le\beta/2$ on \textsc{yes} inputs.
On \textsc{no} inputs the ground state is itself a basis state, so $\tau_1(\Pi_H)=0$.

Since $b$ is independent of the bias, we can now choose $\beta$ to satisfy promise~(4). We use the slightly stronger condition
\begin{align}
 (16\beta)^2\leq b-a
 &\quad\Longleftrightarrow\quad
 \beta\leq
 \frac{1}{\sqrt{1024(m+2T)T(T+1)}}.
\end{align}
For example, we can take $\beta=2^{-k}$ with $k$ the smallest integer satisfying this bound.
It is computable classically in polynomial time and remains inverse polynomial, as do $b-a$, $\delta$, and the lower bound on $\Delta_H$.
This gives a classical polynomial-time reduction satisfying promises (0), (1), (2), and (4).

Lastly, for promise~(3), namely the rank of the ground space, recall that we omitted the input penalty $H_{\rm in}$.
Every accepting work string $w$ therefore gives a history starting at $U^\dagger\ket w$, even if $\bra wU\ket{0^m}=0$.
Writing $\mathcal W_x=\{w\in\{0,1\}^m:H_{\rm verify}\ket w=0\}$, we have
\begin{align}\label{eq:embedding-ground-rank}
 \operatorname{rank}(\Pi_H)&=|\mathcal W_x|
 \qquad\text{on \textsc{yes} inputs},
\end{align}
whereas the $s=1$ ground state on \textsc{no} inputs is always unique.
Uniqueness on \textsc{yes} inputs therefore requires fixing the auxiliary bits as well as the witness.

For factoring, take the sorted list of prime factors, with multiplicities,
in a fixed-length, uniquely padded encoding as the witness.
The verifier checks the encoding and the primality, order, and product of its entries.
In the decision version we are also given a cutoff $K$ and asked whether the integer has a divisor in $[2,K]$. The verifier checks that the smallest prime factor is at most $K$.
The verifier wires are then fixed, and we pin all remaining work bits to zero.

To prepare this unique accepting string, let $F$ be a quantum factoring circuit, amplified so that its answer register holds the correct list $y_*$ with probability $q\ge5/6$ on \textsc{yes} inputs.
Apply $F$, copy the answer register into a fresh register, and apply $F^\dagger$.
The amplitude on the state with $y_*$ in the fresh register and every register of $F$ returned to zero is $\bra{0}F^\dagger(\proj{y_*}\otimes I)F\ket{0}=q$, with the projector acting on the answer register.
Evaluating the verifier wires therefore outputs the accepted bitstring with probability $q^2\ge25/36>2/3$.

It remains to recover a witness from any valid support $S$.
We will show that $S$ must contain at least one accepting endpoint in $B$.
Recall that $E_S$, the minimum energy in the span of $S$, is at most $(a+b)/2=b/2$ for a valid support.
We allow the weaker bound $E_S\le5b/8$ to leave room for numerical error $b/8$. Such a set exists only on \textsc{yes} instances, where $E_0=0$.
Let $v$ be a normalized state in the span of $S$ with $\bra vH\ket v=E_S$.
The gap forces $v$ to have appreciable weight in the ground space, and the bias puts some of that weight on $B$. Indeed,
\begin{align}
 b\,\|(I-\Pi_H)v\|^2&\le E_S\le5b/8,
 \qquad\text{so}\qquad \|\Pi_Hv\|^2\ge3/8,\\
 \|P_Bv\|&\ge\|\Pi_Hv\|-\|(\Pi_H-P_B)v\|\ge\sqrt{3/8}-\beta/2>0.
\end{align}
Because $v$ is supported on $S$ and $P_B$ is diagonal in the computational basis, $S$ contains a configuration $(0,w,1^T)$ with $H_{\rm verify}\ket w=0$.
Such a $w$ encodes a consistent and accepting run of $V$, so its bits on the witness wires form a witness.
Scanning $S$ for such a configuration takes polynomial time and does not require computing $v$.

For the decision statement, let $L\in\RBQP$ and apply the construction to its witness relation (Definition~\ref{def:rbqp}).
Inputs in $L$ map to instances with $E_0=0=a$ and inputs outside $L$ to instances with $E_0=b$, so the same map is a classical polynomial-time reduction from $L$ to $\mathsf{LH}$ under promises (0), (1), (2), and (4).
\end{proof}

\begin{proof}[Proof of Theorem~\ref{thm:skqd-efficient}(A)]
We now consider any Hamiltonian satisfying promises (0), (2), and (4), without assuming a sparse guiding state (1) or a unique ground state (3).
Write $\delta_0$ for the lower bound on the amplitude of the overlap of the guiding state in (0) and set $\tau=\tau_1(\Pi_H)\le\sqrt{b-a}/16\le1/16$.
By \cref{eq:projector-sparsity}, there is a set $B$ of configurations whose projector $P_B=\sum_{x\in B}\proj x$ satisfies $\|\Pi_H-P_B\|_{\mathrm{op}}=\tau$.
For every $x\in B$ we have $\|(I-\Pi_H)\ket x\|=\|(P_B-\Pi_H)\ket x\|\le\tau$, and the spectral width of $H$ is at most $W=1$, so
\begin{align}
 \bra xH\ket x-E_0&\le\tau^2\le\frac{b-a}{256}.
\end{align}
It therefore suffices for SKQD to sample any one element of $B$, however large $B$ may be.
The algorithm need not know which sample lies in $B$, since it diagonalizes $H$ on the span of all the samples.

Let $\delta=\|\Pi_H\ket u\|\ge\delta_0$ be the actual overlap amplitude and $\psi=\Pi_H\ket u/\delta$ the normalized ground-space component of the guiding state, as in \cref{eq:runtime-guided-ground-state}.
Since $\Pi_H\psi=\psi$, we have $\|(I-P_B)\psi\|\le\tau$ and hence $\|P_B\psi\|\ge\sqrt{1-\tau^2}$.
Let $\Delta$ be the inverse-polynomial lower bound on the gap $\Delta_H$ in (2).
With time step $\Delta t=\pi$, take $d$ Krylov states and $M$ samples per state, where
\begin{align}
 d&=2\left\lceil\frac{\log(128/\delta_0^2)}{2\log(1+\pi\Delta)}\right\rceil+1,
 \qquad
 M=\left\lceil\frac{2\log6}{\delta_0^2}\right\rceil.
\end{align}
This choice of $d=O(\Delta^{-1}\log(2/\delta_0))$ ensures that a linear combination of the Krylov states approximates $\psi$.
Specifically, for $\phi_\ell=e^{-i\ell H\Delta t}\ket u$ as in \cref{eq:krylov-states}, Lemma~\ref{lem:krylov-witness} gives a normalized state
\begin{align}
 \zeta&=\sum_{\ell=0}^{d-1}c_\ell\phi_\ell,
 &\mathcal C&=\sum_{\ell=0}^{d-1}|c_\ell|^2\le1/\delta^2.
\end{align}
By \cref{eq:filtered-excited-probability} and the choice of $d$, $\|(I-\Pi_H)\zeta\|^2\le(4/\delta^2)(\delta_0^2/128)\le1/32$, so \cref{eq:filtered-state-distance} gives $\|\zeta-\psi\|\le1/4$ after a choice of phase.
Therefore
\begin{align}
 \|P_B\zeta\|&\ge\|P_B\psi\|-\|\zeta-\psi\|
 \ge\sqrt{1-\tfrac1{256}}-\tfrac14>\tfrac1{\sqrt2}.
\end{align}

The algorithm never needs to prepare $\zeta$. We use $\mathcal C$ to bound how often the individual Krylov states yield a configuration in $B$.
Let $p_\ell=\|P_B\phi_\ell\|^2$ be the probability of sampling an element of $B$ from the $\ell$th Krylov state.
As in Lemma~\ref{lem:agg}, the triangle and Cauchy--Schwarz inequalities give
\begin{align}
 \tfrac12<\|P_B\zeta\|^2
 &\le\Bigl(\sum_{\ell=0}^{d-1}|c_\ell|\,\|P_B\phi_\ell\|\Bigr)^2
 \le\mathcal C\sum_{\ell=0}^{d-1}p_\ell.
\end{align}
Thus $\sum_{\ell=0}^{d-1}p_\ell\ge\delta^2/2\ge\delta_0^2/2$.
With $M$ independent samples from each Krylov state, the probability that all samples miss $B$ is
\begin{align}
 \prod_{\ell=0}^{d-1}(1-p_\ell)^M
 &\le e^{-M\sum_\ell p_\ell}
 \le e^{-M\delta_0^2/2}\le\tfrac16.
\end{align}
Otherwise, the sampled set $S$ contains a basis state of energy at most $E_0+(b-a)/256$, and the variational principle gives
\begin{align}
 E_0\le E_{\mathrm{SKQD}}&=E_S
 \le E_0+\frac{b-a}{256}.
\end{align}
Comparison with $(a+b)/2$ therefore distinguishes \textsc{yes} from \textsc{no}.

Since $d$ and $M$ are polynomial, preparing and simulating these states and diagonalizing $H$ on the at most $Md$ sampled configurations take polynomial time.
Allowing total sampling-distribution error at most $1/6$ and numerical energy error at most $(b-a)/8$ preserves the decision margin and gives overall success probability at least $2/3$.

On \textsc{yes} instances, the same event makes the sampled set $S$ a valid support, since
$E_S\le E_0+(b-a)/256\le a+(b-a)/256$. When $E_0\ge b$, the variational principle
shows that no set is a valid support.
\end{proof}

\subsection{Removing the guiding-state overlap}
\label{sec:misc-overlap}
\label{misc-overlap:construction}

We can extend the same construction as in the proof of \cref{thm:embedding} to void promise (0), i.e.\ have a zero guiding-state overlap, and yet prove that SKQD for these instances works.
The guide and the ground states will be orthogonal on the new qubit, yet both can yield the bit $0$ when measured in the computational basis.
This lets SKQD sample a configuration close to a ground state even though the entire time evolution stays orthogonal to the ground space.

We retain the Hamiltonian $H$, guide $\ket u$, threshold $b$, and bias $\beta$ from the proof of Theorem~\ref{thm:embedding}, and write $N=m+2T$.
First we construct a diagonal Hamiltonian $D$ whose minima are precisely the configurations we want to sample.
For selector value $s=0$, we check the work string directly and penalize each clock bit that is still zero. Keeping the $s=1$ block unchanged gives
\begin{align}\label{misc-overlap:D}
 D&=\proj0_s\otimes\frac{H_{\rm verify}+\sum_{t=1}^{T}\proj0_t}{N}
   +\proj1_s\otimes b\Bigl(I+\sum_{i \in \text{clock,work}}\proj1_i\Bigr),
\end{align}
where $H_{\rm verify}$ acts on the work register and $\proj0_t$ on clock qubit $t$.
Write $D(z)=\bra zD\ket z$ for the energy of a configuration $z$ of the original registers.
For $0<p\le1/2$, choose the orthonormal basis
\begin{align}
 \ket{r_p}&=\sqrt p\ket0+\sqrt{1-p}\ket1,
 &\ket{q_p}&=\sqrt{1-p}\ket0-\sqrt p\ket1
\end{align}
on the new qubit and define
\begin{align}\label{misc-overlap:H}
 G_p&=(H+bI)\otimes\proj{r_p}+D\otimes\proj{q_p},
 \qquad
 \ket{u_{\rm new}}=\ket u\otimes\ket{r_p}.
\end{align}
The guiding state evolves in the $r_p$ sector, while the ground space will lie in the orthogonal $q_p$ sector.
The shift $bI$ raises the energy of the $r_p$ block above the ground-state energy of $D$ but changes the guide's evolution only by a phase.
The Hamiltonian $G_p$ is a sum of positive semidefinite terms, each at most seven-local, and the guide is four-sparse.
Dividing $G_p$ by $1+b$ gives norm at most one. We state the energies before this rescaling.
Let $B_x$ consist of the configurations $(0,w,T)$ with $w\in\mathcal W_x$ on \textsc{yes} inputs, and let $B_x=\{(1,0^m,0)\}$ on \textsc{no} inputs.
Here the last entry denotes the clock time, so $T$ stands for $1^T$ and $0$ for $0^T$.
For a set $S$ of configurations $(z,j)$, where $j$ is the new bit, $E_S$ denotes the lowest eigenvalue of $G_p$ in the span of $S$.

\begin{theorem}[SKQD with zero guiding-state overlap]
\label{misc-overlap:skqd}
Let $p=b/1024$. For every input $x$:
\begin{enumerate}
 \item \emph{Spectrum.} The ground space of $G_p$ is spanned by the states $\ket z\otimes\ket{q_p}$ with $z\in B_x$. The ground energy is $0$ on \textup{\textsc{yes}} inputs and $b$ on \textup{\textsc{no}} inputs, and the gap above the ground space is at least $b$. Consequently $\|\Pi_{G_p}\ket{u_{\rm new}}\|=0$ and $\tau_1(\Pi_{G_p})=\sqrt p$, so promises (1), (2), and (4) hold with thresholds $a=0$ and $b$, and promise (3) holds whenever $|\mathcal W_x|=1$.
 \item \emph{SKQD.} In polynomial time and with probability at least $2/3$, SKQD applied to $(G_p,\ket{u_{\rm new}})$ samples a set $S$ with $E_S\le E_0(G_p)+2pb$.
 \item \emph{Supports reveal witnesses.} Every set $S$ with $E_S<b$ contains a configuration $(z,j)$ with $z=(0,w,T)$ and $w\in\mathcal W_x$. In particular, no such set exists on \textup{\textsc{no}} inputs.
\end{enumerate}
Hence the reduction of Theorem~\ref{thm:embedding} extends to zero guiding-state overlap: a classical algorithm that outputs sets with $E_S<b$ on \textup{\textsc{yes}} inputs would solve every search problem in $\FNPFBQP$, and one that estimates the ground energy to additive error $b/4$ would decide whether an input has a witness.
\end{theorem}

\begin{proof}
\emph{Values of $D$.}
In the $s=0$ block, $D(z)=0$ exactly when the work string is accepted and the clock is $1^T$.
Every other configuration in this block violates a verification or clock term, so $D(z)\ge1/N>2b$.
In the $s=1$ block, $D(z)=b$ at $(1,0^m,0)$ and $D(z)\ge2b$ elsewhere.
Hence $D$ is minimized exactly on $B_x$, with value $0$ on \textsc{yes} inputs and $b$ on \textsc{no} inputs, and $D(z)<b$ holds exactly for $z=(0,w,T)$ with $w\in\mathcal W_x$.

\emph{Spectrum.}
$G_p$ is block diagonal in the basis $\ket{r_p},\ket{q_p}$ of the new qubit.
The $r_p$ block is $H+bI$, with minimum $b$ on \textsc{yes} inputs and $2b$ on \textsc{no} inputs, and the $q_p$ block is $D$.
Comparing the two blocks gives the ground space, the ground energy, and a gap of at least $b$ in both cases.
The guide lies in the $r_p$ sector, so its overlap with the ground space vanishes.
Since $|\braket{0}{q_p}|^2=1-p$, the ground-space projector $P_{B_x}\otimes\proj{q_p}$ has operator-norm distance $\sqrt p$ from $P_{B_x}\otimes\proj0$.
Any other computational-basis projector of rank at most $|B_x|$ omits some $(z,0)$ with $z\in B_x$.
Applying the difference of the projectors to that basis vector gives a norm of $\sqrt{1-p}\ge\sqrt p$.
Thus $\tau_1=\sqrt p$ and $(16\tau_1)^2=256p=b/4\le b$, as required by promise (4).
Dividing $G_p$ and both thresholds by $1+b$ leaves $\tau_1$ unchanged and both gaps at least $b/2$.

\emph{Sampling a low-energy configuration.}
Since the guide lies in the $r_p$ sector,
\begin{align}\label{misc-overlap:evolution}
 e^{-itG_p}\ket{u_{\rm new}}
   &=e^{-ibt}(e^{-itH}\ket u)\otimes\ket{r_p}.
\end{align}
Measuring a Krylov state therefore returns a sample $z$ of the original SKQD run together with an independent bit that equals $0$ with probability $p$.
The sampling argument in the proof of Theorem~\ref{thm:skqd-efficient}(A), applied to $H$ and $B_x$, shows that the probabilities of $z\in B_x$, summed over the $d$ Krylov states, total at least $\delta_0^2/2$, where $\delta_0=\beta/\sqrt{12T}$.
Requiring the extra bit to be $0$ multiplies this probability sum by $p$.
Since $p=b/1024$ is inverse polynomial, $O(1/(p\delta_0^2))$ samples per state suffice to observe some $(z,0)$ with $z\in B_x$ with probability at least $2/3$.
The same small $p$ that makes this outcome rare also suppresses the contribution of $H+bI$ to its energy. Using $\ket0=\sqrt p\ket{r_p}+\sqrt{1-p}\ket{q_p}$, we obtain
\begin{align}\label{misc-overlap:single-string}
 \bra{z,0}G_p\ket{z,0}
  &=p\bigl(\bra zH\ket z+b\bigr)+(1-p)D(z)\le E_0(G_p)+2pb.
\end{align}
To see the inequality, on \textsc{no} inputs we have $\bra zH\ket z=D(z)=b=E_0(G_p)$.
On \textsc{yes} inputs $D(z)=0=E_0(G_p)$, and $\bra zH\ket z\le\|H\|\,\|(I-\Pi_H)\ket z\|^2\le\beta^2/4\le b$, because the accepting history of $w$ has squared overlap $1-\beta^2/4$ with $z=(0,w,T)$.
By the variational principle, this one configuration already gives the desired bound on $E_S$.
Simulation error and numerical precision are handled as in Appendices~\ref{sec:runtime-costs} and~\ref{sec:skqd-runtime-proof}.

\emph{Recovering a witness.}
Let $v$ be a normalized state supported on $S$, and let $d_S=\min\{D(z):(z,j)\in S\}$.
Since $H+bI\succeq bI$ and $D$ is diagonal,
\begin{align}
 \bra vG_p\ket v
  &\ge b\,\bigl\|(I\otimes\proj{r_p})v\bigr\|^2
     +\sum_zD(z)\,\bigl\|(\bra z\otimes\bra{q_p})v\bigr\|^2\\
  &\ge\min\{b,d_S\},
\end{align}
because only strings $z$ that occur in $S$ contribute to the sum, and the two weights add up to $\|v\|^2=1$.
Thus $E_S<b$ forces $d_S<b$, and the claim follows from the values of $D$.
Unlike the corresponding step in the proof of Theorem~\ref{thm:embedding}, this argument uses no spectral gap.

\emph{Consequences.}
On \textsc{yes} inputs the set sampled in item 2 has $E_S\le2pb<b$, so by item 3 it contains a witness, and conversely any algorithm that outputs such sets yields witnesses.
The ground energies $0$ and $b$ of the two cases differ by $b$, so an estimate with additive error $b/4$ distinguishes them.
\end{proof}

\section{Explicit total runtimes}\label{sec:runtime-costs}

To turn convergence into total runtime, suppose $H$ is sparse in the configuration basis and normalized so that $0\preceq H\preceq I$.
Thus $W=1$ is an available spectral-width bound, and we take $0<\epsout<1$.
We count classical bit operations and quantum gates on a fixed number of qubits, including the cost of constructing the circuits.
The notation $\widetilde O$ suppresses logarithmic factors in the stated parameters and inverse error tolerances.

For both TPM and SKQD, we assume matrix-free access to the linear operator action of $H$ on a single configuration, returning an explicit sparse vector (the column of $H$ indexed by the input configuration): let $C_{\mathrm{mv}}$ be the cost of this action in bit operations.
For TPM, this is used to perform matrix multiplications on sparse vectors without explicitly constructing the matrix representation of $H$, and for SKQD, it is used to compute the matrix elements of $H$ between pairs of sampled configurations.
This type of operation is efficient, for example, if $H$ is represented as a linear combination of local terms.

For TPM, use the conventions of Section~\ref{sec:tpm_convergence} and write $\phi_0$ as a classical list of $\chi$ nonzero amplitudes, each computable to $b$ bits in time polynomial in $b$ and $\log(nC_{\mathrm{mv}}\chi)$.
Use the shift $A=2I-H$, so $1\le\Lambda\le2$.

\begin{theorem}[TPM runtime]\label{thm:tpm-runtime}
There is an absolute constant $\sigma\in[1/256,1)$ for which the following guarantees hold.
If the ground state is unique with spectral gap at least $\Delta>0$ and
\begin{equation}\label{eq:tpm-runtime-tail}
  \tau_s(\psi)^2\le\sigma\Delta^2\min\{\delta^2,\epsout\}
\end{equation}
for some integer $1\le s\le 2^n$, and the cutoff $k$ and iteration count $t$ satisfy
\begin{equation}\label{eq:tpm-runtime-gapped-parameters}
\begin{aligned}
  k&=\min\left\{2^n,\left\lceil
       \frac{2^{18}s}{\Delta^2}\max\left\{\frac1{\delta^2},\frac1{\epsout}\right\}
       \right\rceil\right\},\\
  t&=\left\lceil\frac4\Delta\log\frac{16}{\delta\sqrt{\epsout}}\right\rceil,
\end{aligned}
\end{equation}
then TPM estimates $E_0$ to additive error $\epsout$ in total classical runtime
\begin{equation}\label{eq:tpm-total-runtime}
  T_{\mathrm{TPM}}=\widetilde O\!\left[
    C_{\mathrm{mv}}\left(\chi+
       \frac{s}{\Delta^3}\max\left\{\frac1{\delta^2},\frac1{\epsout}\right\}
    \right)\right].
\end{equation}
Alternatively, if
\begin{equation}\label{eq:tpm-runtime-gapfree-tail}
  \tau_s(\psi)^2\le\sigma\delta^2\epsout
\end{equation}
for some integer $1\le s\le 2^n$, and
\begin{equation}\label{eq:tpm-runtime-gapfree-parameters}
\begin{aligned}
  k&=\min\left\{2^n,\left\lceil\frac{2^{12}s}{\delta^2\epsout^2}\right\rceil\right\},\\
  t&=\left\lceil1+\frac{16}{\epsout}\log\frac2{\delta}\right\rceil,
\end{aligned}
\end{equation}
then the same accuracy is achieved in total classical runtime
\begin{equation}\label{eq:tpm-total-gapfree-runtime}
  T_{\mathrm{TPM}}=\widetilde O\!\left[
    C_{\mathrm{mv}}\left(\chi+\frac{s}{\delta^2\epsout^3}\right)\right],
\end{equation}
without a spectral-gap or uniqueness assumption.
\end{theorem}
\begin{remark}
    In the proof, the constant $\sigma=1/256$ is used because it yields a simple argument, but this is not the maximum value of $\sigma$ to enable a proof.
\end{remark}

The proof (in Appendix~\ref{sec:tpm-runtime-proof}) converts the convergence arguments of Theorems~\ref{thm:tpm} and~\ref{thm:tpm-gapfree} into runtimes, using Lemma~\ref{lem:tpm-inexact} to account for finite precision.
The bulk of the proof amounts to ensuring that the conditions for these prior results hold and accounting for the explicit bit operation costs.
Note that these runtime bounds use the upper bound $\|P_s(\psi)\|_1\le\sqrt s$, but could be sharpened in the case of unequal amplitudes using the convergence conditions in \cref{eq:rho} and~\cref{eq:nu-tail}.

For SKQD, use the squared ground-space overlap $\delta^2$ and state $\psi$ defined in \cref{eq:runtime-guided-ground-state}.
Let $C_{\mathrm{evol}}(T,\xi)$ bound the cost of constructing and executing a circuit for any evolution time $0\le t\le T$, with output trace-distance error at most $\xi$ from $e^{-itH}$ acting on any input state.
This cost includes preparation and operation of ancillary qubits and any Hamiltonian-access routines used by the simulator.
No particular simulation method is assumed.
Let $C_{\mathrm{prep}}$ be the cost of preparing the initial state, $\phi_0$.

\begin{theorem}[SKQD runtime from a low-energy configuration set]\label{thm:skqd-runtime}
Let $0<\epsout<1$ be the target energy error.
Suppose a set $B$ of configurations has lower-bounded individual probabilities in $\psi$,
\begin{equation}
    |\langle j|\psi\rangle|^2\ge p>0\quad\forall j\in B,
\end{equation}
and supports a low-energy state,
\begin{equation}\label{eq:runtime-support-conditions}
    \min_{\substack{\|v\|=1\\P_Bv=v}}\bra vH\ket v \le E_0+\frac{\epsout}{2}.
\end{equation}
Use time step $\Delta t=\pi$ and take $M$ samples from each of $d$ Krylov states.
If $M$ and $d$ satisfy
\begin{equation}\label{eq:general-skqd-parameters}
\begin{aligned}
  d&=2\left\lceil\frac{\log(128/(\delta^2 p))}{2\log(1+\pi\min\{\Delta,1/2\})}\right\rceil+1,\\
  M&=\left\lceil\left(\frac{2\min\{\Delta,1/2\}}{\delta^2 p}+1\right)\log\left(\frac{6}{p}\right)\right\rceil,
\end{aligned}
\end{equation}
then SKQD, using sparse Lanczos postprocessing, estimates $E_0$ to additive error $\epsout$ with probability at least $2/3$ in total runtime
\begin{equation}\label{eq:skqd-total-runtime}
\begin{aligned}
  T_{\mathrm{SKQD}}=\widetilde O\!\bigg[
    &\left(\frac1\Delta+\frac1{\delta^2 p}\right)
      \left[C_{\mathrm{prep}}+n+\frac{C_{\mathrm{mv}}}{\sqrt{\epsout}}
      +C_{\mathrm{evol}}\!\left(\pi(d-1),\frac1{24dM}\right)\right]
      +\frac1{\epsout}
  \bigg],
\end{aligned}
\end{equation}
including both the quantum and classical costs.
\end{theorem}

The quantities $C_{\mathrm{prep}},C_{\mathrm{evol}},C_{\mathrm{mv}}$ specify the costs of the supplied subroutines; the $n$ term accounts for processing each sampled bitstring, and the additive $1/\epsout$ accounts for additional classical arithmetic in the eigensolver.
The proof (in Appendix~\ref{sec:skqd-runtime-proof}) reuses the filtered-witness construction of Corollary~\ref{cor:skqd-ground-convergence} and the sampling argument of Theorem~\ref{thm:skqd-sampling} to bound $\Pr(B\not\subseteq S)$.
On the event $B\subseteq S$, \cref{eq:runtime-support-conditions} and the variational definition \cref{eq:skqd-output-energy} give $E_{\mathrm{SKQD}}-E_0\le\epsout/2$.
The remaining work controls implementation errors and counts quantum preparation, evolution, and readout as well as classical matrix construction and sparse Lanczos postprocessing~\cite[Theorem~18]{musco2018lanczos}.

Approximate sparsity of $\psi$ removes the need to supply a minimum configuration probability $p$ separately.
This is shown in the following:
\begin{corollary}[SKQD runtime from approximate sparsity]\label{cor:skqd-sparse-runtime}
Suppose $\tau_s(\psi)^2\le\epsout/4$ for some integer $1\le s\le2^n$, with $\psi$ defined by \cref{eq:runtime-guided-ground-state}.
Suppose $d,M$ satisfy \cref{eq:general-skqd-parameters} with $p=\epsout/(4s)$.
Then SKQD estimates $E_0$ to additive error $\epsout$ with probability at least $2/3$ in total runtime
\begin{equation}\label{eq:skqd-sparse-runtime}
\begin{aligned}
  T_{\mathrm{SKQD}}=\widetilde O\!\bigg[
    &\left(\frac1\Delta+\frac{s}{\delta^2\epsout}\right)
      \left[C_{\mathrm{prep}}+n+\frac{C_{\mathrm{mv}}}{\sqrt{\epsout}}
      +C_{\mathrm{evol}}\!\left(\pi(d-1),\frac1{24dM}\right)\right]
  \bigg].
\end{aligned}
\end{equation}
\end{corollary}

To obtain this result, apply Theorem~\ref{thm:skqd-runtime} with $p=\epsout/(4s)$, taking $B$ to contain the $s$ most probable configurations of $\psi$ or all configurations with probability above $p$, whichever set is smaller.
The omitted probability is at most $\tau_s(\psi)^2+sp\le\epsout/2$, so the normalized projection of $\psi$ onto $B$ satisfies \cref{eq:runtime-support-conditions}.
Substituting $p=\epsout/(4s)$ into \cref{eq:skqd-total-runtime} gives the corollary.

We can also now see how Theorem~\ref{thm:skqd-efficient}(B) is implied by Corollary~\ref{cor:skqd-sparse-runtime}.
\begin{proof}[Proof of Theorem~\ref{thm:skqd-efficient}(B)]
Let $r=\operatorname{rank}(\Pi_H)$ and let $s$ be the sparsity parameter in promise (4').
Choose a projector $Q$ attaining $\tau_s(\Pi_H)$.
By promise (4'), $\|\Pi_H-Q\|_{\mathrm{op}}\le\sqrt{b-a}/16<1$, so $Q$ has rank $r$.
Let $B$ be the union of the supports of the $r$ orthonormal $s$-sparse states spanning its range.
Then $|B|\le rs$ and $(I-P_B)Q=0$, so the guide-selected ground state $\psi$ satisfies
\begin{equation}\label{eq:projector-to-vector-tail}
  \tau_{rs}(\psi)
  \le \|(I-P_B)\psi\|
  = \|(I-P_B)(\Pi_H-Q)\psi\|
  \le \tau_s(\Pi_H)
  \le \sqrt{b-a}/16.
\end{equation}

Apply Corollary~\ref{cor:skqd-sparse-runtime} to $\widetilde H=(H+I)/2$ with support budget $\min\{rs,2^n\}$ and target error $\epsout=(b-a)/8$.
The probability outside $B$ is at most $(b-a)/256\le\epsout/4$, as required.
Promises (3') and (4') polynomially bound $r$ and $s$, hence also $rs$.
The inverse squared overlap $1/\delta^2$, inverse spectral gap $1/\Delta_{\widetilde H}=2/\Delta_H$, and inverse target error $1/\epsout=8/(b-a)$ are also polynomially bounded, so \cref{eq:skqd-sparse-runtime} gives polynomial runtime.
Rescaling the estimate back to $H$ gives additive error at most $(b-a)/4$ with probability at least $2/3$, so comparison with $(a+b)/2$ distinguishes the two cases.
On the successful sampling event, the restricted energy for $\widetilde H$ is at most $E_0(\widetilde H)+\epsout/2$ before numerical diagonalization.
Thus $E_S\le E_0(H)+(b-a)/8$ after rescaling, so on a \textsc{yes} instance the sampled set also passes the classical energy test.
\end{proof}

\subsection{Justification of Table~\ref{tab:scaling-comparison}}
\label{sec:scaling-comparison-justification}

For the gap comparison, we fix the target ground-state infidelity.
For TPM, use \cref{eq:tpm-runtime-gapped-final-tangent} to keep $\epsout$ fixed at fixed infidelity.
Then the inverse-cubic gap factor in \cref{eq:tpm-total-runtime} combines a cutoff bound proportional to $\Delta^{-2}$ with $\widetilde O(\Delta^{-1})$ iterations, as specified in \cref{eq:tpm-runtime-gapped-parameters}.
For SKQD, choose $\epsout$ proportional to $\Delta$, with a sufficiently small constant to meet the fixed target infidelity.
Then \cref{eq:general-skqd-parameters} with $p=\epsout/(4s)$ gives $d=\widetilde O(\Delta^{-1})$ and $dM=\widetilde O(\Delta^{-1}+s/(\delta^2\epsout))$ circuit executions.
Each execution evolves for time at most $\pi(d-1)$, so the quantum cost has at most inverse-quadratic gap dependence.
For $\epsout\propto\Delta$, the Lanczos cost \cref{eq:skqd-sparse-eigensolve} is $\widetilde O(\Delta^{-3/2})$, using $|S|\le dM=\widetilde O(\Delta^{-1})$.
The total SKQD bound therefore has at most quadratic explicit inverse-gap dependence $\widetilde{O}(\Delta^{-2})$, compared with the gapped TPM bound's cubic dependence $\widetilde{O}(\Delta^{-3})$.
For the SKQD infidelity guarantee, retain the normalized vector $v$ selected by the largest computed norm ratio in the proof of Theorem~\ref{thm:skqd-runtime}.
Let $\widehat G$ be the computed sampled matrix and $D=2I-\widehat G$; \cref{eq:runtime-lanczos-norm} and the ratio-evaluation errors give $\|Dv\|\ge\|D\|-O(\epsout)$ whenever at least one Lanczos run succeeds.
Since $D^2\preceq\|D\|D$ and $\|Dv\|\le\|D\|$,
\begin{equation}\label{eq:comparison-lanczos-state-energy}
\begin{aligned}
  \bra v\widehat G\ket v-\lambda_{\min}(\widehat G)
    &=\|D\|-\bra vD\ket v\\
    &\le\frac{\|D\|^2-\|Dv\|^2}{\|D\|}
     \le2(\|D\|-\|Dv\|)=O(\epsout).
\end{aligned}
\end{equation}
Including the sampling error \cref{eq:runtime-support-conditions} and matrix error \cref{eq:runtime-matrix-error} gives $\bra vH\ket v-E_0=O(\epsout)$, hence $1-|\braket{\psi}{v}|^2\le(\bra vH\ket v-E_0)/\Delta=O(\epsout/\Delta)$, as required, with the same success probability as Theorem~\ref{thm:skqd-runtime}.
For energy estimation, TPM also has the gap-independent alternative \cref{eq:tpm-total-gapfree-runtime}, with inverse-cubic accuracy dependence, when its hypotheses hold.

Both algorithms' dependences on the overlap $\delta^2$ can essentially be read off from \cref{eq:tpm-total-runtime} and \cref{eq:general-skqd-parameters}.
In the gapped TPM bound \cref{eq:tpm-total-runtime}, the factor $\max\{1/\delta^2,1/\epsout\}$ yields $\widetilde{O}(1/\delta^2)$ dependence when $\delta^2<\epsout$ and only logarithmic overlap dependence when $\delta^2\ge\epsout$.
For SKQD, both the quantum cost and sparse classical postprocessing depend at most linearly on $1/\delta^2$, up to logarithmic factors.

At fixed gap and initial overlap, the gapped TPM bound is $\widetilde O(\epsout^{-1})$ when $\epsout\le\delta^2$: its cutoff bound increases as $1/\epsout$, while its iteration count grows only logarithmically, by~\cref{eq:tpm-runtime-gapped-parameters}.
For $\epsout\ge\delta^2$, its accuracy dependence is only logarithmic.
For SKQD, Corollary~\ref{cor:skqd-sparse-runtime} gives $\widetilde O(\epsout^{-3/2})$ accuracy dependence, but the extra inverse-square-root factor from classical postprocessing can be avoided when the ground state is unique, as already required for the gapped TPM comparison.
Let $G$ be the projection of the Hamiltonian $H$ on the sampled subspace $S$, and let $\lambda_1\le\lambda_2$ be its lowest two eigenvalues; a one-dimensional sampled subspace requires only evaluating its diagonal entry.
The sampling proof of Corollary~\ref{cor:skqd-sparse-runtime} supplies the low-energy state in \cref{eq:runtime-support-conditions} within this subspace with probability at least $3/4$, so the min--max principle gives
\begin{equation}\label{eq:comparison-sampled-gap}
  \lambda_1\le E_0+\frac{\epsout}{2},\qquad
  \lambda_2\ge E_0+\Delta,\qquad
  \lambda_2-\lambda_1\ge\Delta-\frac{\epsout}{2}.
\end{equation}
For $\epsout\le\Delta/2$, \cref{eq:comparison-sampled-gap} gives $G$ a gap of at least $\Delta/2$.
A normalized vector with independent random signs has overlap amplitude $\Omega(|S|^{-1/2})$ with the lowest eigenvector of $G$ with constant probability.
Ordinary power iteration on $2I-G$ therefore estimates $\lambda_1$ to error $\epsout/2$ using $O(\Delta^{-1}\log(|S|/\epsout))$ matrix--vector products; a constant number of independent repetitions gives overall success probability at least $2/3$.
Each product costs $\widetilde O(C_{\mathrm{mv}}|S|)$, so the classical postprocessing costs $\widetilde O(C_{\mathrm{mv}}|S|/\Delta)$.
For $\epsout>\Delta/2$, the Lanczos cost in \cref{eq:skqd-sparse-eigensolve} already satisfies the same bound.
At fixed gap and overlap, $|S|\le dM=\widetilde O(\epsout^{-1})$, so this choice of postprocessing gives total SKQD runtime $\widetilde O(\epsout^{-1})$, matching the gapped TPM accuracy dependence.
The gap and overlap scalings in Table~\ref{tab:scaling-comparison} are unchanged.
These comparisons concern sufficient runtime bounds, rather than lower bounds on either algorithm.

\section{SKQD convergence proofs and comparison with prior work}\label{sec:skqd}

In this Appendix, we prove Theorems~\ref{thm:skqd-sampling} and~\ref{thm:skqd-runtime} and Corollaries~\ref{cor:skqd-ground-convergence} and~\ref{cor:skqd-sparse-runtime}.
We then compare these results to the original proof of convergence of SKQD~\cite{yu2025quantum}, in Appendix~\ref{ssec:relation-to-orig}.
Appendix~\ref{sec:skqd-auxiliary} gives auxiliary concentration and sampling comparisons and a sharper projected-state energy bound; these are not needed for the main results.

\subsection{Sampling the Krylov states}

Use the Krylov states $\phi_\ell$ in \cref{eq:krylov-states} and witness $\zeta$ represented as in~\cref{eq:witness_state}, whose coefficient $\ell_2$-norm-squared is $\mathcal{C}$.
For a computational-basis configuration $j$, define
\begin{equation}\label{eq:sampling-weights}
  p_{j\ell}\coloneqq |\braket{j}{\phi_\ell}|^2,
\end{equation}
\begin{equation}\label{eq:sampling-weight-total}
  q_j\coloneqq \sum_{\ell=0}^{d-1}p_{j\ell},
\end{equation}
the sum of the probabilities of observing $j$ over all $d$ prepared states (which need not be at most one), and
\begin{equation}\label{eq:sampling-prob-in-witness}
  x_j\coloneqq |\braket{j}{\zeta}|^2,
\end{equation}
the probability of $j$ in the witness.

\begin{lemma}[aggregate sampling]\label{lem:agg}
For every configuration $j$, $q_j\ge x_j/\mathcal C$.
After $M$ independent samples from each Krylov state yield a set $S$ of configurations, $\Pr(j\notin S)\le e^{-Mx_j/\mathcal C}$.
\end{lemma}

\begin{proof}
Using \cref{eq:witness_state} and \cref{eq:sampling-prob-in-witness}, Cauchy--Schwarz gives
\begin{equation}\label{eq:aggregate-cauchy}
  x_j=\left|\sum_{\ell=0}^{d-1}c_\ell\braket{j}{\phi_\ell}\right|^2
    \le\left(\sum_{\ell=0}^{d-1}|c_\ell|^2\right)q_j
    =\mathcal C q_j.
\end{equation}
Independence of the measurements then yields
\begin{equation}\label{eq:aggregate-product}
  \Pr(j\notin S)=\prod_{\ell=0}^{d-1}(1-p_{j\ell})^M
      \le e^{-Mq_j}
      \le\exp\!\left(-\frac{M}{\mathcal C}x_j\right).
\end{equation}
\end{proof}

\subsection{Proof of Theorem~\ref{thm:skqd-sampling}}

\begin{proof}
For target failure probability $\eta\in(0,1)$, choose an integer $s$ attaining the minimum defining $R_{M,\eta,\mathcal C}(\zeta)$ in \cref{eq:R}.
Let $B$ contain the $s$ configurations with largest $|\braket{j}{\zeta}|$, and set $\theta\coloneqq (\mathcal C/M)\log(s/\eta)$.
For each $j\in B$ with $x_j\ge\theta$, Lemma~\ref{lem:agg} gives $\Pr(j\notin S)\le e^{-M\theta/\mathcal C}=\eta/s$.
A union bound over at most $s$ such configurations shows that, with probability at least $1-\eta$, every one is observed.
On that event, each $j\in B\setminus S$ has $x_j<\theta$, and
\begin{equation}\label{eq:omitted-mass}
\begin{aligned}
  R_S\coloneqq\|(I-P_S)\zeta\|^2
    &=\sum_{j\in B\setminus S}x_j+\sum_{j\notin B,\;j\notin S}x_j\\
    &\le s\theta+\sum_{j\notin B}x_j
      =s\theta+\tau_s(\zeta)^2
      =R_{M,\eta,\mathcal C}(\zeta).
\end{aligned}
\end{equation}

Write $H_0=H-E_0I$.
If $R_{M,\eta,\mathcal C}(\zeta)<1$, then \cref{eq:omitted-mass} gives $\|P_S\zeta\|^2=1-R_S>0$, so we can normalize the witness's projection onto the sampled subspace as
\begin{equation}
    v\coloneqq P_S\zeta/\sqrt{1-R_S}.
\end{equation}
Since $\braket{\zeta}{v}=\sqrt{1-R_S}$, decompose
\begin{equation}\label{eq:projected-witness-decomposition}
  v=\sqrt{1-R_S}\,\zeta+w,
  \qquad\braket{\zeta}{w}=0.
\end{equation}
The orthogonal component has squared norm
\begin{equation}\label{eq:projected-witness-orthogonal-norm}
  \|w\|^2=R_S.
\end{equation}
Applying $H_0^{1/2}$ to \cref{eq:projected-witness-decomposition} and using the triangle inequality gives
\begin{equation}\label{eq:projected-witness-energy-triangle}
  \sqrt{\bra vH_0\ket v}=\|H_0^{1/2}v\|\le\sqrt{1-R_S}\,\|H_0^{1/2}\zeta\|+\|H_0^{1/2}w\|.
\end{equation}
The witness energy error \cref{eq:witness_energy} is $\epsK=\bra\zeta H_0\ket\zeta$, so $\|H_0^{1/2}\zeta\|=\sqrt{\epsK}$.
Recall that $W$ is a bound on the spectral width of $H$.
Hence we have $0\preceq H_0\preceq WI$; together with \cref{eq:projected-witness-orthogonal-norm}, this bounds the orthogonal component's contribution by
\begin{equation}\label{eq:projected-witness-orthogonal-energy}
  \|H_0^{1/2}w\|^2=\bra wH_0\ket w\le W\|w\|^2=WR_S.
\end{equation}
Substituting into \cref{eq:projected-witness-energy-triangle} and using $R_S\le R_{M,\eta,\mathcal C}(\zeta)$ from \cref{eq:omitted-mass} gives
\begin{equation}\label{eq:projected-witness-simple-energy}
  \sqrt{\bra vH_0\ket v}
    \le\sqrt{1-R_S}\sqrt{\epsK}+\sqrt{WR_S}
    \le\sqrt{\epsK}+\sqrt{W R_{M,\eta,\mathcal C}(\zeta)}.
\end{equation}
The Rayleigh-Ritz variational principle applied to $v$ within the sampled subspace proves \cref{eq:skqd-energy-simple}.
\end{proof}

\subsection{A low-energy Krylov witness}
\label{app:low-energy-witness}

Write $H_0=H-E_0I$ and retain the spectral-width bound $W$ from Section~\ref{sec:main_tpm_skqd}.
For Corollary~\ref{cor:skqd-ground-convergence} and the runtime guarantees, we use the Chebyshev filtered witness of Epperly, Lin, and Nakatsukasa~\cite{epperly2022}, which was also used in the original SKQD convergence proof~\cite[Theorem 2 and Eq.~(S19)]{yu2025quantum}.
Use the ground-space projector $ \Pi_H $, initial overlap amplitude $\delta=\| \Pi_H \phi_0\|$, and ground state $\psi= \Pi_H \phi_0/\delta$ from \cref{eq:runtime-guided-ground-state}.
Let $0<\Delta\le W$ be a lower bound on the gap above that ground space.

\begin{lemma}[filtered Krylov witness, from Ref.~\cite{epperly2022}: Lemma~3.3, Proposition~3.4, Theorem~3.1]\label{lem:krylov-witness}
Suppose $\Delta t=\pi/W$ and $d$ is a positive odd integer.
There is a normalized witness $\zeta$ with representation \cref{eq:witness_state} whose energy error $\epsK(d)$ and squared coefficient norm $\mathcal C$ satisfy
\begin{equation}\label{eq:kqd}
  \epsK(d)\le4W\,\frac{1-\delta^2}{\delta^2}
    \Big(1+\frac{\pi\Delta}{W}\Big)^{-(d-1)},
\end{equation}
\begin{equation}\label{eq:krylov-localized-coefficients}
  \mathcal C\le\overline{\mathcal C}\coloneqq\frac1{\delta^2}\min\left\{1,\frac\Delta W
    +4\Big(1+\frac{\pi\Delta}{W}\Big)^{-(d-1)}\right\}.
\end{equation}
The witness has ground-space component parallel to $\psi$ and satisfies
\begin{equation}\label{eq:filtered-excited-probability}
  \|(I- \Pi_H )\zeta\|^2
    \le4\frac{1-\delta^2}{\delta^2}
         \Big(1+\frac{\pi\Delta}{W}\Big)^{-(d-1)}.
\end{equation}
After a phase choice,
\begin{equation}\label{eq:filtered-state-distance}
  \|\zeta-\psi\|^2
    =2-2\sqrt{1-\|(I- \Pi_H )\zeta\|^2}
    \le2\|(I- \Pi_H )\zeta\|^2.
\end{equation}
\end{lemma}

\begin{proof}[Proof of Lemma~\ref{lem:krylov-witness}]

The results follow directly from Lemma~3.3, Proposition~3.4, and the witness construction in the proof of Theorem~3.1 by Epperly, Lin, and Nakatsukasa~\cite{epperly2022}.
For the sake of completeness, in Appendix~\ref{app:proof-of-witness-lemma} we provide a proof in the notation of the present manuscript as an auxiliary.
However, since it is entirely derivative, we omit it here for the sake of exposition.

\end{proof}

\subsection{Proof of Corollary~\ref{cor:skqd-ground-convergence}}\label{sec:skqd-ground-proof}

\begin{proof}
Let
\begin{equation}\label{eq:skqd-ground-filter-error}
  a\coloneqq 2\sqrt{\frac{1-\delta^2}{\delta^2}}
       \left(1+\frac{\pi\Delta}{W}\right)^{-(d-1)/2}.
\end{equation}
Lemma~\ref{lem:krylov-witness} supplies a normalized witness $\zeta$ and representation that, after a phase choice, satisfy
\begin{equation}\label{eq:skqd-ground-witness-bounds}
  \epsK\le Wa^2,
\end{equation}
\begin{equation}\label{eq:skqd-ground-witness-distance}
  \|\zeta-\psi\|\le\sqrt2a,
\end{equation}
\begin{equation}\label{eq:skqd-ground-witness-coefficients}
  \mathcal C\le\overline{\mathcal C},
\end{equation}
where $\overline{\mathcal C}$ is the bound on the squared coefficient norm defined in \cref{eq:skqd-ground-coefficient-bound} and recalled in \cref{eq:krylov-localized-coefficients}.
For the target failure probability $\eta\in(0,1)$, choose an integer $s$ attaining the minimum in \cref{eq:R} for $\psi$ and coefficient bound $\overline{\mathcal C}$, and write
\begin{equation}\label{eq:skqd-ground-minimizer}
  r\coloneqq R_{M,\eta,\overline{\mathcal C}}(\psi)
    =\tau_s(\psi)^2+\frac{s\overline{\mathcal C}}{M}\log\frac{s}{\eta}.
\end{equation}
Let $B$ contain the $s$ configurations where $\psi$'s amplitudes have largest magnitude, and let $P_B$ project onto their span.
Since orthogonal projection cannot increase a norm, the triangle inequality and \cref{eq:skqd-ground-witness-distance} give
\begin{equation}\label{eq:skqd-ground-tail-transfer}
\begin{aligned}
  \tau_s(\zeta)
    &\le\|(I-P_B)\zeta\|\\
    &\le\|(I-P_B)\psi\|+\|(I-P_B)(\zeta-\psi)\|\\
    &\le\tau_s(\psi)+\|\zeta-\psi\|
     \le\tau_s(\psi)+\sqrt2a,
\end{aligned}
\end{equation}
where the first step follows because $\tau_s(\zeta)^2$ is the least possible probability discarded from $\zeta$ when exactly $s$ configurations are retained.
Evaluating the minimum defining $R_{M,\eta,\mathcal C}(\zeta)$ in \cref{eq:R} at this same $s$, and using \cref{eq:skqd-ground-witness-coefficients}, \cref{eq:skqd-ground-minimizer}, \cref{eq:skqd-ground-tail-transfer}, yields
\begin{equation}\label{eq:skqd-ground-sampling-transfer}
\begin{aligned}
  \sqrt{R_{M,\eta,\mathcal C}(\zeta)}
    &\le\sqrt{\big(\tau_s(\psi)+\sqrt2a\big)^2
                +\frac{s\overline{\mathcal C}}{M}\log\frac{s}{\eta}}\\
    &=\sqrt{r+2\sqrt2a\,\tau_s(\psi)+2a^2}\\
    &\le\sqrt r+\sqrt2a.
\end{aligned}
\end{equation}
The last inequality uses $\tau_s(\psi)\le\sqrt r$ from \cref{eq:skqd-ground-minimizer}.

Towards the energy bound \cref{eq:skqd-ground-energy}, \cref{eq:skqd-energy-simple} of Theorem~\ref{thm:skqd-sampling} when $R_{M,\eta,\mathcal C}(\zeta)<1$ gives
\begin{equation}
  \sqrt{E_{\mathrm{SKQD}}-E_0}\le\sqrt{\epsK}+\sqrt{W R_{M,\eta,\mathcal C}(\zeta)}
\end{equation}
with probability at least $1-\eta$.
When $R_{M,\eta,\mathcal C}(\zeta)\ge1$, the same follows from $E_{\mathrm{SKQD}}-E_0\le W$.
Substituting the witness-energy bound \cref{eq:skqd-ground-witness-bounds} and the bound on $R_{M,\eta,\mathcal C}(\zeta)$ in \cref{eq:skqd-ground-sampling-transfer} yields
\begin{equation}\label{eq:skqd-ground-energy-proof}
\begin{aligned}
  \sqrt{E_{\mathrm{SKQD}}-E_0}
    &\le\sqrt W\,a+\sqrt W\big(\sqrt r+\sqrt2a\big)\\
    &=\sqrt W\left((1+\sqrt2)a+\sqrt r\right).
\end{aligned}
\end{equation}
Using \cref{eq:skqd-ground-filter-error} and \cref{eq:skqd-ground-filter-bound}, we have
\begin{equation}\label{eq:skqd-ground-filter-contribution}
  W(1+\sqrt2)^2a^2
    =\frac{(1+\sqrt2)^2(1-\delta^2)}6\,\overline{\eps}_K
    \le\overline{\eps}_K.
\end{equation}
Inserting this into \cref{eq:skqd-ground-energy-proof}, then squaring and substituting $r=R_{M,\eta,\overline{\mathcal C}}(\psi)$, gives
\begin{equation}\label{eq:skqd-ground-energy-conclusion}
  E_{\mathrm{SKQD}}-E_0
    \le\left(\sqrt{\overline{\eps}_K}
      +\sqrt{W R_{M,\eta,\overline{\mathcal C}}(\psi)}\right)^2,
\end{equation}
which proves \cref{eq:skqd-ground-energy}.

For the ground-space bound \cref{eq:skqd-ground-infidelity}, let $v$ be any normalized state attaining the minimum in \cref{eq:skqd-output-energy}.
Every excited eigenvalue is at least $E_0+\Delta$, so
\begin{equation}\label{eq:skqd-ground-infidelity-proof}
  \|(I- \Pi_H )v\|^2
    \le\frac{\bra v(H-E_0I)\ket v}{\Delta}
    =\frac{E_{\mathrm{SKQD}}-E_0}{\Delta},
\end{equation}
as claimed.

\end{proof}

\subsection{Proof of Theorem~\ref{thm:skqd-runtime}}\label{sec:skqd-runtime-proof}

\begin{proof}

By \cref{eq:skqd-output-energy} and~\cref{eq:runtime-support-conditions}, if $B\subseteq S$, i.e., all configurations in $B$ are sampled, then
\begin{equation}
    E_0\le E_{\mathrm{SKQD}}\le E_0+\epsout/2.
\end{equation}
We first establish that the choices $d$ for Krylov dimension and $M$ for samples per state in \cref{eq:general-skqd-parameters} are sufficient to guarantee $B\subseteq S$ with probability at least $2/3$.

Write $g=\min\{\Delta,1/2\}$.
The choice of $d$ gives $4(1+\pi g)^{-(d-1)}\le\delta^2 p/32$.
Inserting this into \cref{eq:krylov-localized-coefficients} and \cref{eq:filtered-excited-probability}, and using $g\le\Delta$ and our assumption $W=1$, gives a witness $\zeta$ with
\begin{equation}\label{eq:runtime-coefficient-bound}
  \mathcal C\le\frac g{\delta^2}+\frac p{32},
\end{equation}
\begin{equation}\label{eq:runtime-excited-probability}
  \|(I- \Pi_H )\zeta\|^2\le\frac p{32}.
\end{equation}
After a phase choice, \cref{eq:filtered-state-distance} therefore gives $\|\zeta-\psi\|\le\sqrt p/4$.
Each configuration $j$ in the set $B$ of Theorem~\ref{thm:skqd-runtime} has ground-state probability at least $p$, so
\begin{equation}\label{eq:runtime-witness-amplitude}
\begin{aligned}
  |\langle j|\zeta\rangle|
    &\ge |\langle j|\psi\rangle|-|\langle j|(\zeta-\psi)\rangle|\\
    &\ge\sqrt p-\|\zeta-\psi\|\\
    &\ge\frac34\sqrt p.
\end{aligned}
\end{equation}
Squaring, we have
\begin{equation}\label{eq:runtime-witness-probability}
  |\langle j|\zeta\rangle|^2\ge\frac p2.
\end{equation}
For the set $S$ of distinct sampled configurations, a union bound and \cref{eq:aggregate-product} give
\begin{equation}\label{eq:runtime-capture-union}
\begin{aligned}
  \Pr(B\not\subseteq S)
    &\le\sum_{j\in B}\Pr(j\notin S)\\
    &\le\sum_{j\in B}\exp\!\left(-\frac{M}{\mathcal C}|\langle j|\zeta\rangle|^2\right)\\
    &\le |B|e^{-Mp/(2\mathcal C)}
     \le\frac1p e^{-Mp/(2\mathcal C)}.
\end{aligned}
\end{equation}
The third step follows from \cref{eq:runtime-witness-probability}.
The last uses $|B|p\le\sum_{j\in B}|\langle j|\psi\rangle|^2\le1$.
The choice of $M$ in \cref{eq:general-skqd-parameters} and the coefficient bound \cref{eq:runtime-coefficient-bound} yield
\begin{equation}\label{eq:runtime-capture-budget}
  M\ge\left(\frac{2g}{\delta^2p}+1\right)\log\frac6p
    \ge\frac{2\mathcal C}{p}\log\frac6p.
\end{equation}
Substituting into \cref{eq:runtime-capture-union} gives
\begin{equation}\label{eq:runtime-capture}
  \Pr(B\not\subseteq S)\le\frac16.
\end{equation}

Next, we bound the total runtime required to execute SKQD with the above parameters.
Write $Q=dM$ for the number of circuit executions and $t_{\max}=\pi(d-1)$ for the longest evolution time.
Since $\Delta\le1$, $g\ge\Delta/2$, so \cref{eq:general-skqd-parameters} gives
\begin{equation}\label{eq:general-skqd-grid-size}
  d=\widetilde O(\Delta^{-1}),
\end{equation}
\begin{equation}\label{eq:general-skqd-executions}
  Q=\widetilde O\!\left(\frac1\Delta+\frac1{\delta^2 p}\right),
\end{equation}
\begin{equation}\label{eq:general-skqd-longest-time}
  t_{\max}=\widetilde O(\Delta^{-1}).
\end{equation}

Use the supplied evolution circuit at output trace-distance error at most $1/(24Q)$ per execution.
The total simulation cost is
\begin{equation}\label{eq:general-simulation-cost}
  Q C_{\mathrm{evol}}\!\left(t_{\max},\frac1{24Q}\right).
\end{equation}

Prepare $\phi_0$ to trace-distance error at most $1/(24Q)$, and evaluate $C_{\mathrm{prep}}$ at this accuracy.
We bound how preparation and simulation errors increase the failure probability in \cref{eq:runtime-capture}.
Exact time evolution preserves the preparation error, and the approximate evolution circuit adds at most $1/(24Q)$ by its definition in Appendix~\ref{sec:runtime-costs}.
The triangle inequality therefore bounds the trace-distance error of each state before measurement by $1/(24Q)+1/(24Q)=1/(12Q)$.
Measurement cannot increase this distance: the probabilities assigned to any set of measurement outcomes differ from those for the exact Krylov state by at most $1/(12Q)$.

To convert this to a failure probability, i.e. $\Pr(B\not\subseteq S)$, for the implemented circuits, condition on the outcomes of $Q-1$ of the shots leaving one remaining.
With the other outcomes fixed, $B\not\subseteq S$ specifies a set of outcomes for the remaining shot.
Independence lets us apply the single-shot bound to this conditional failure probability, giving a change of at most $1/(12Q)$.
Averaging over the other outcomes and summing these changes over the $Q$ shots gives
\begin{equation}
  \Pr_{\mathrm{impl}}(B\not\subseteq S)\le\Pr_{\mathrm{ideal}}(B\not\subseteq S)+\sum_{q=1}^{Q}\frac1{12Q}=\Pr_{\mathrm{ideal}}(B\not\subseteq S)+\frac1{12},
\end{equation}
where the subscripts distinguish the implemented circuits from exact preparation and evolution.
Using \cref{eq:runtime-capture} we therefore obtain
\begin{equation}\label{eq:runtime-implemented-capture}
  \Pr_{\mathrm{impl}}(B\not\subseteq S)\le\frac14.
\end{equation}
Preparing the states, reading the outcomes, and sorting their $n$-bit labels cost
\begin{equation}\label{eq:runtime-preparation-readout-cost}
  \widetilde O\!\left((C_{\mathrm{prep}}+n)Q\right).
\end{equation}

The exact sampled matrix is
\begin{equation}\label{eq:runtime-exact-sampled-matrix}
  G_0\coloneqq(\langle i|H|j\rangle)_{i,j\in S}.
\end{equation}
Use the column routine from Appendix~\ref{sec:runtime-costs} to assemble an approximation with entrywise error at most $\epsout/(4|S|)$, then average it with its adjoint to obtain $G$.
With $C_{\mathrm{mv}}$ evaluated at this accuracy, construction and each sparse matrix--vector product cost $\widetilde O(C_{\mathrm{mv}}|S|)$.
Since $\lambda_{\min}(G_0)=E_{\mathrm{SKQD}}$ by \cref{eq:skqd-output-energy}, Weyl's inequality and the entrywise error bound give
\begin{equation}\label{eq:runtime-matrix-error}
  |\lambda_{\min}(G)-E_{\mathrm{SKQD}}|\le\|G-G_0\|_{\mathrm{op}}
    \le\|G-G_0\|_{\mathrm F}
    \le |S|\frac{\epsout}{4|S|}
    =\frac{\epsout}{4}.
\end{equation}

Once $G$ is assembled, the final classical post-processing step is to estimate $\lambda_{\min}(G)$.
Set $D=2I-G$.
By \cref{eq:runtime-matrix-error} and $0\preceq G_0\preceq I$, we have $0\prec D\preceq(5/2)I$, so $\lambda_{\min}(G)=2-\|D\|$.
For complex $D$, represent its action on $(\operatorname{Re}y,\operatorname{Im}y)$ by the real matrix
\begin{equation}\label{eq:skqd-realification}
  \begin{pmatrix}\operatorname{Re}D&-\operatorname{Im}D\\
                  \operatorname{Im}D&\operatorname{Re}D\end{pmatrix}.
\end{equation}
This representation preserves $\|Dy\|/\|y\|$ and increases dimension and sparse multiplication cost by constant factors.

The finite-precision Lanczos result of~\cite[Theorem~18]{musco2018lanczos}, with relative tolerance $\epsout/20$, returns a nonzero vector $y$ satisfying
\begin{equation}\label{eq:runtime-lanczos-norm}
  \|D\|-\frac{\epsout}{8}
    \le\frac{\|Dy\|}{\|y\|}
    \le\|D\|
\end{equation}
with probability at least $1/2$.
Run it four times independently and evaluate each norm ratio to absolute error at most $\epsout/8$, assigning ratio zero to zero outputs.
Return $2$ minus the largest computed ratio as $\widehat E$.
Every exact ratio is at most $\|D\|$, and the probability that all four runs fail is at most $1/16$.
Including the ratio-evaluation error therefore gives
\begin{equation}\label{eq:runtime-eigensolver-output}
  |\widehat E-\lambda_{\min}(G)|\le\frac{\epsout}{4}
\end{equation}
with probability at least $15/16$ over the eigensolver runs.

The cited theorem requires no eigenvalue-gap assumption and uses $O(\log(2|S|/\epsout))$ bits per number, including exponents.
Including matrix construction, the four runs and norm-ratio evaluations cost
\begin{equation}\label{eq:skqd-sparse-eigensolve}
  \widetilde O\!\left(\frac{C_{\mathrm{mv}}|S|}{\sqrt{\epsout}}
                       +\frac1{\epsout}\right)
\end{equation}
bit operations.
Products with $D^2$ use two sparse products with $D$; the scalar powers have integer exponents $\widetilde O(\epsout^{-1})$, so repeated squaring has polylogarithmic bit cost per evaluation.

When $B\subseteq S$, the support assumption \cref{eq:runtime-support-conditions} and the variational definition \cref{eq:skqd-output-energy} give $0\le E_{\mathrm{SKQD}}-E_0\le\epsout/2$.
Combining this with the matrix error \cref{eq:runtime-matrix-error} and eigensolver error \cref{eq:runtime-eigensolver-output} proves
\begin{equation}\label{eq:runtime-final-energy-error}
\begin{aligned}
  |\widehat E-E_0|
    &\le|\widehat E-\lambda_{\min}(G)|
      +|\lambda_{\min}(G)-E_{\mathrm{SKQD}}|
      +(E_{\mathrm{SKQD}}-E_0)\\
    &\le\frac{\epsout}{4}+\frac{\epsout}{4}
      +\frac{\epsout}{2}=\epsout.
\end{aligned}
\end{equation}
By \cref{eq:runtime-implemented-capture} and \cref{eq:runtime-eigensolver-output}, this accuracy holds with probability at least $1-1/4-1/16>2/3$.
Adding \cref{eq:general-simulation-cost}, \cref{eq:runtime-preparation-readout-cost}, and \cref{eq:skqd-sparse-eigensolve}, and using $|S|\le Q$, gives the total runtime
\begin{equation}\label{eq:general-skqd-cost-components}
  \widetilde O\!\left[
    Q\left(C_{\mathrm{prep}}+n+\frac{C_{\mathrm{mv}}}{\sqrt{\epsout}}
      +C_{\mathrm{evol}}\!\left(t_{\max},\frac1{24Q}\right)\right)
    +\frac1{\epsout}\right].
\end{equation}
Substituting the execution count \cref{eq:general-skqd-executions}, with $Q=dM$ and $t_{\max}=\pi(d-1)$, proves \cref{eq:skqd-total-runtime}.

\end{proof}

\subsection{Proof of Corollary~\ref{cor:skqd-sparse-runtime}}

\begin{proof}

We prove the corollary by constructing a set $B$ satisfying the hypotheses of Theorem~\ref{thm:skqd-runtime} with $p=\epsout/(4s)$.
Let $B_0$ contain the $s$ configurations whose amplitudes in $\psi$ have largest magnitude, and let $B\subseteq B_0$ retain those with probability $|\langle j|\psi\rangle|^2\ge p=\epsout/(4s)$.
The probability outside $B$ is
\begin{equation}\label{eq:runtime-threshold-tail}
\begin{aligned}
  R\coloneqq \|(I-P_B)\psi\|^2
    &=\tau_s(\psi)^2+\sum_{j\in B_0\setminus B}|\langle j|\psi\rangle|^2\\
    &\le\frac{\epsout}{4}+sp
     =\frac{\epsout}{2}<1.
\end{aligned}
\end{equation}
The inequality uses the corollary's hypothesis $\tau_s(\psi)^2\le\epsout/4$ and the fact that at most $s$ configurations are discarded from $B_0$, each with probability below $p$.

To verify \cref{eq:runtime-support-conditions}, normalize $P_B\psi$, whose squared norm is $1-R>0$ by \cref{eq:runtime-threshold-tail}:
\begin{equation}\label{eq:runtime-projected-ground-state}
  v\coloneqq\frac{P_B\psi}{\sqrt{1-R}}.
\end{equation}
Its squared overlap with $\psi$ is
\begin{equation}\label{eq:runtime-projected-ground-overlap}
  |\langle\psi|v\rangle|^2
    =\frac{|\langle\psi|P_B|\psi\rangle|^2}{1-R}
    =1-R.
\end{equation}
Using $v$ as a trial state gives
\begin{equation}\label{eq:runtime-projected-ground-energy}
\begin{aligned}
  \min_{\substack{\|w\|=1\\P_Bw=w}}\bra wH\ket w-E_0
    &\le\langle v|(H-E_0I)|v\rangle\\
    &\le1-|\langle\psi|v\rangle|^2
     =R\le\frac{\epsout}{2}.
\end{aligned}
\end{equation}
The second inequality holds because $H-E_0I$ annihilates $\psi$ and has eigenvalues in $[0,1]$, so only the component of $v$ orthogonal to $\psi$ contributes, by at most its squared norm.
The equality and final inequality use \cref{eq:runtime-projected-ground-overlap} and \cref{eq:runtime-threshold-tail}, respectively.

The set $B$ therefore satisfies the hypotheses of Theorem~\ref{thm:skqd-runtime}, which gives energy error at most $\epsout$ with probability at least $2/3$.
For the runtime, substitute $p=\epsout/(4s)$ into \cref{eq:skqd-total-runtime}.
The additive $1/\epsout$ eigensolver cost is bounded by the readout term $ns/(\delta^2\epsout)$ and is therefore absorbed, yielding \cref{eq:skqd-sparse-runtime}.
\end{proof}

\subsection{Relation to the original convergence proof}
\label{ssec:relation-to-orig}

We compare the present results to the original proof of convergence of SKQD in~\cite{yu2025quantum}.
The first difference is that our approximate-sparsity guarantees need no supplied minimum probability for the configurations in the approximate support.
The original proof~\cite[Lemmas~3--4]{yu2025quantum} uses a lower bound on individual probabilities to guarantee observing every configuration in a chosen approximate support with high probability, while allowing the tail outside that support to remain unobserved.
Theorem~\ref{thm:skqd-sampling} instead controls the witness probability outside the sampled subspace through \cref{eq:R}, allowing rare configurations within the approximate support to remain unobserved.
The proof of Corollary~\ref{cor:skqd-sparse-runtime} discards configurations with probability below $\epsout/(4s)$ from a size-$s$ approximate support of the ground state $\psi$, leaving a set that supports a low-energy trial state.

The second difference is a smaller sufficient measurement count for observing every configuration in a fixed set.
To compare the two bounds, use the same filtered witness $\zeta=\sum_{\ell=0}^{d-1}c_\ell\phi_\ell$ from Lemma~\ref{lem:krylov-witness}, and write $\mathcal C=\sum_\ell|c_\ell|^2$ for its squared coefficient norm.
Write $x_j=|\braket{j}{\zeta}|^2$ for its probability on configuration $j$.
Let $S$ be the set of distinct configurations observed in $M$ independent measurements from each of the $d$ Krylov states.
The original proof~\cite[Eqs.~(S32)--(S34)]{yu2025quantum} and \cref{eq:aggregate-product} give, respectively,
\begin{equation}\label{eq:skqd-miss-probability-comparison}
\begin{aligned}
  \text{original proof:}\quad
  &\Pr(j\notin S)\le \exp\!\left(-\frac{M\delta^2x_j}{d^2}\right),\\
  \text{present proof:}\quad
  &\Pr(j\notin S)\le \exp\!\left(-\frac{Mx_j}{\mathcal C}\right)
    \le \exp(-M\delta^2x_j).
\end{aligned}
\end{equation}
The original bound uses the individual coefficient bounds $|c_\ell|\le\delta^{-1}$ and a single Krylov state for each configuration.
The present bound combines the probabilities across all measured states and uses $\mathcal C\le1/\delta^2$ from \cref{eq:krylov-localized-coefficients}.
The latter follows from the unit bound on the squared norm of the unnormalized filter coefficients in Epperly, Lin, and Nakatsukasa~\cite[Proposition~3.4]{epperly2022}; using only the individual bounds would give $\mathcal C\le d/\delta^2$.

The implications of this for the total shot counts are as follows.
For a fixed set $B$ of $s$ configurations with $x_j\ge p_\zeta>0$ for every $j\in B$, fix a target failure probability $\eta\in(0,1)$.
Let $N_{\mathrm{old}}$ and $N_{\mathrm{new}}$ denote sufficient total numbers of measurement shots, summed over all $d$ Krylov states, obtained from the original and present bounds, respectively.
A union bound over $B$ in \cref{eq:skqd-miss-probability-comparison} gives the following counts for observing every configuration in $B$ with probability at least $1-\eta$:
\begin{equation}\label{eq:skqd-original-capture-count}
  N_{\mathrm{old}}
    =O\!\left(\frac{d^3}{\delta^2 p_\zeta}\log\frac{2s}{\eta}\right),
\end{equation}
\begin{equation}\label{eq:skqd-capture-comparison}
  N_{\mathrm{new}}
    =O\!\left(\frac{d}{\delta^2 p_\zeta}\log\frac{2s}{\eta}\right).
\end{equation}
Thus the new sufficient sample-count bound is smaller by a factor of $d^2$, for the same witness and configuration set.

The third difference is that retaining the gap dependence of the coefficient norm can reduce the sampling cost further.
Equation~\cref{eq:skqd-capture-comparison} uses only $\mathcal C\le1/\delta^2$.
Once $4(1+\pi\Delta/W)^{-(d-1)}\le\Delta/W$, the stronger bound \cref{eq:krylov-localized-coefficients} gives $\mathcal C\le2\Delta/(W\delta^2)$.
Since the sufficient sampling term obtained from \cref{eq:skqd-miss-probability-comparison} is proportional to $\mathcal C$, this gives a further reduction when $\Delta/W$ is small.
Theorem~\ref{thm:skqd-runtime} uses the full coefficient bound \cref{eq:krylov-localized-coefficients}.

Finally, we obtain a different numerical prefactor in the filtered-witness energy bound: \cref{eq:kqd} has $4$ in place of the $8$ in~\cite[Eq.~(S6)]{yu2025quantum}.

\section{TPM convergence proofs and comparison with prior work}\label{sec:tpm}

In this Appendix, we prove Theorems~\ref{thm:tpm}, \ref{thm:tpm-gapfree}, \ref{thm:tpm-runtime}, and~\ref{thm:factoring-tpm-obstruction} and Lemma~\ref{lem:tpm-inexact}.
Recall the shifted operator $A=cI-H$, where $c\ge E_{2^n-1}$ and $\Lambda=c-E_0>0$.
We use $T_\psi(v)$, the tangent of the angle between $v$ and $\psi$, defined in \cref{eq:tangent-definition}.

\subsection{Truncation bounds}

\begin{lemma}[overlap bounds for hard truncation]\label{lem:trunc}
Let $\psi$ be normalized.
For nonzero $y$, let $z=\Pk(y)$ retain its $k$ largest-magnitude components.
Then $z\ne0$ and
\begin{equation}\label{eq:cosine-trunc}
  \frac{|\braket{\psi}{z}|}{\|z\|}\ge\max_{1\le s\le2^n}\left\{
    \sqrt{\max\{0,\frac{|\braket{\psi}{y}|^2}{\|y\|^2}-\tau_s(\psi)^2\}}
      -\frac{\|P_s(\psi)\|_1}{\sqrt{k}}\right\}.
\end{equation}
With $\rho_k$ as defined in \cref{eq:rho}, if $\braket{\psi}{y}\ne0$ and
\begin{equation}\label{eq:tangent-trunc-condition}
  \rho_kT_\psi(y)+\rho_k^2<1,
\end{equation}
then $\braket{\psi}{z}\ne0$ and
\begin{equation}\label{eq:tangent-trunc}
  T_\psi(z)\le\frac{T_\psi(y)+\sqrt{2}\rho_k}{1-\rho_kT_\psi(y)-\rho_k^2}.
\end{equation}
\end{lemma}

\begin{proof}
Rescaling $y$ also rescales its truncation $z$, without changing either vector's angle to $\psi$, so we may assume $\|y\|=1$.
Thus
\begin{equation}
\label{eq:cos_y_normalized}
    \frac{|\braket{\psi}{y}|}{\|y\|}=|\braket{\psi}{y}|.
\end{equation}
Let $K$ be the $k$ retained indices and $d=y-z$ the discarded vector.
Every discarded amplitude has magnitude at most the smallest retained magnitude, so
\begin{equation}\label{eq:threshold}
  \|d\|_\infty\le\min_{j\in K}|y_j|\le\frac{\|z\|}{\sqrt{k}}.
\end{equation}
Fix $1\le s\le2^n$ and let $h\coloneqq P_s(\psi)$, so $\|\psi-h\|=\tau_s(\psi)$; then
\begin{equation}
\label{eq:psi-with-d}
  |\braket{\psi}{d}|
    \le|\braket{h}{d}|+|\braket{\psi-h}{d}|.
\end{equation}
Applying Hölder's inequality and \cref{eq:threshold} to the first term give $|\braket{h}{d}|\le\|h\|_1\|d\|_\infty\le\|h\|_1\|z\|/\sqrt{k}$; incorporating this and applying Cauchy--Schwarz to the second term yields
\begin{equation}\label{eq:head-tail-loss}
  |\braket{\psi}{d}|
    \le\frac{\|h\|_1}{\sqrt{k}}\|z\|+\tau_s(\psi)\|d\|.
\end{equation}
Thus, using \cref{eq:cos_y_normalized}, we obtain
\begin{equation}
\begin{aligned}
  |\braket{\psi}{y}|\le|\braket{\psi}{z}|+|\braket{\psi}{d}|.
\end{aligned}
\end{equation}
Inserting \cref{eq:head-tail-loss} yields
\begin{equation}\label{eq:cosine-normalization}
\begin{aligned}
  |\braket{\psi}{y}|&\le\left(\frac{|\braket{\psi}{z}|}{\|z\|}+\frac{\|h\|_1}{\sqrt{k}}\right)\|z\|
      +\tau_s(\psi)\|d\|\\
    &\le\sqrt{\left(\frac{|\braket{\psi}{z}|}{\|z\|}+\frac{\|h\|_1}{\sqrt{k}}\right)^2
      +\tau_s(\psi)^2},
\end{aligned}
\end{equation}
where the second inequality uses Cauchy--Schwarz and $\|z\|^2+\|d\|^2=1$, since $z$ and $d$ have disjoint supports.
Rearranging and maximizing over $s$ proves \cref{eq:cosine-trunc}.

For the tangent bound \cref{eq:tangent-trunc}, choose $s$ attaining the minimum in \cref{eq:rho} (the definition of $\rho_k$) and again set $h=P_s(\psi)$, so $\rho_k=\tau_s(\psi)+\|h\|_1/\sqrt{k}$.
Choose the phase of $y$ so that
\begin{equation}
\label{eq:ab-def}
    y=a\psi+b\psi^\perp,\qquad T_\psi(y)=\frac{b}{a},
\end{equation}
where $a=|\braket{\psi}{y}|>0$, $b=\sqrt{1-a^2}$, and $\psi^\perp$ is a unit vector orthogonal to $\psi$.
Since $z=y-d$, its overlap with $\psi$ satisfies $|\braket{\psi}{z}|\ge a-|\braket{\psi}{d}|$.
Like above, applying Hölder's inequality and Cauchy--Schwarz to \cref{eq:psi-with-d} gives
\begin{equation}\label{eq:discarded-overlap-split}
  |\braket{\psi}{d}|\le\|h\|_1\|d\|_\infty+\tau_s(\psi)\|d\|.
\end{equation}
To bound the first term, massaging \cref{eq:ab-def} to $y=a h+a(\psi-h)+b\psi^\perp$ gives
\begin{equation}\label{eq:threshold-split}
\begin{aligned}
  k\|d\|_\infty&\le\sum_{j\in K}|y_j|\\
    &=\sum_{j\in K}|a h_j+a(\psi_j-h_j)+b\psi^\perp_j|\\
    &\le a\|P_Kh\|_1+a\|P_K(\psi-h)\|_1+b\|P_K\psi^\perp\|_1\\
    &\le a\|h\|_1+a\sqrt{k}\|\psi-h\|+b\sqrt{k}\|\psi^\perp\|\\
    &=a\|h\|_1+(a\tau_s(\psi)+b)\sqrt{k}
      =\sqrt{k}(a\rho_k+b).
\end{aligned}
\end{equation}

Next we bound the second term of \cref{eq:discarded-overlap-split} by bounding $\|d\|\le a\rho_k+b$.
Suppose for contradiction that $\|d\|>a\rho_k+b$.
Then \cref{eq:threshold-split} gives $\|d\|_\infty\le\|d\|/\sqrt{k}$, so \cref{eq:discarded-overlap-split} yields $|\braket{\psi}{d}|\le\rho_k\|d\|$.
Using $y=z+d$, $z\perp d$, and \cref{eq:ab-def},
\begin{equation}\label{eq:residual-contradiction}
\begin{aligned}
  \|d\|^2&=\operatorname{Re}\braket{y}{d}
    =a\operatorname{Re}\braket{\psi}{d}
      +b\operatorname{Re}\braket{\psi^\perp}{d}\\
    &\le a|\braket{\psi}{d}|+b\|d\|
      \le(a\rho_k+b)\|d\|<\|d\|^2.
\end{aligned}
\end{equation}
The first inequality uses Cauchy--Schwarz and $\|\psi^\perp\|=1$.
This contradiction proves
\begin{equation}\label{eq:residual-split}
  \|d\|\le a\rho_k+b.
\end{equation}
Substituting \cref{eq:threshold-split} and \cref{eq:residual-split} into \cref{eq:discarded-overlap-split} gives
\begin{equation}\label{eq:relative-loss}
  |\braket{\psi}{d}|
    \le\left(\frac{\|h\|_1}{\sqrt{k}}+\tau_s(\psi)\right)(a\rho_k+b)
      =\rho_k(a\rho_k+b).
\end{equation}

Using $y=z+d$ and $a=|\braket{\psi}{y}|$, and defining $x=T_\psi(y)=b/a$ (see \cref{eq:ab-def}), we obtain
\begin{equation}\label{eq:retained-overlap}
  |\braket{\psi}{z}|\ge a-|\braket{\psi}{d}|\ge a(1-\rho_k^2-\rho_kx),
\end{equation}
where the second step follows by \cref{eq:relative-loss}.
Condition~\cref{eq:tangent-trunc-condition} makes the right-hand side of \cref{eq:retained-overlap} positive.
Since $\|z\|\le1$, we have $\frac{|\braket{\psi}{z}|}{\|z\|}\ge|\braket{\psi}{z}|$.
Equation~\cref{eq:retained-overlap} therefore gives $\frac{|\braket{\psi}{z}|}{\|z\|}\ge a(1-\rho_k^2-\rho_kx)$.
Using $T_\psi(z)^2=\frac{\|z\|^2}{|\braket{\psi}{z}|^2}-1$ and $a^{-2}=1+x^2$, we obtain
\begin{equation}\label{eq:tangent-conversion}
\begin{aligned}
  T_\psi(z)^2
    &\le\frac{1+x^2}{(1-\rho_kx-\rho_k^2)^2}-1\\
    &=\frac{x^2+2\rho_kx+2\rho_k^2-(\rho_kx+\rho_k^2)^2}
             {(1-\rho_kx-\rho_k^2)^2}
    \le\frac{(x+\sqrt{2}\rho_k)^2}{(1-\rho_kx-\rho_k^2)^2}.
\end{aligned}
\end{equation}
This proves \cref{eq:tangent-trunc}.
\end{proof}

\subsection{Proof of Theorem~\ref{thm:tpm}}

\begin{proof}
To prove \cref{eq:tpm-tangent}, we combine contraction under the power step with the truncation bound \cref{eq:tangent-trunc}, then iterate the resulting scalar inequality.
With relative gap $\gamma=\Delta/\Lambda$, let $r=1-\gamma$.
The power step contracts the tangent by $r$, i.e.
\begin{equation}
\label{eq:power-step-contraction}
    T_\psi(Av)\le rT_\psi(v),
\end{equation}
since it acts as $\Lambda$ on $\psi$ and has operator norm $r\Lambda$ on the subspace orthogonal to $\psi$.
The initial overlap amplitude $\delta=|\braket{\psi}{\phi_0}|$ gives an initial tangent at most $\delta^{-1}$.
Define
\begin{equation}\label{eq:tpm-contraction-map}
  f(x)=\frac{rx+\sqrt2\rho_k}{1-\rho_k^2-\rho_k rx}.
\end{equation}
For the induction step, assume
\begin{equation}\label{eq:tpm-induction-hypothesis}
  T_\psi(\phi_t)\le\delta^{-1}.
\end{equation}
Then
\begin{equation}\label{eq:tpm-denominator-bound}
\begin{aligned}
  \rho_k^2+\rho_kT_\psi(A\phi_t)
    &\le\rho_k^2+\rho_k rT_\psi(\phi_t)
      \le\rho_k^2+\frac{\rho_k r}{\delta}\\
    &\le\frac{\gamma^2\delta^2}{16}+\frac{\gamma r}{4}
      \le\frac\gamma4<1,
\end{aligned}
\end{equation}
where the first inequality uses \cref{eq:power-step-contraction} and the third uses the theorem assumption \cref{eq:safe-tpm}.
Thus \cref{eq:tangent-trunc-condition} and therefore Lemma~\ref{lem:trunc} hold for $y=A\phi_t$, so applying $T_\psi$ to the TPM iteration definition \cref{eq:tpm-iteration} and using its scale invariance, we obtain
\begin{equation}\label{eq:step}
\begin{aligned}
  T_\psi(\phi_{t+1})
    &=T_\psi(P_k(A\phi_t))\\
    &\le\frac{T_\psi(A\phi_t)+\sqrt2\rho_k}
           {1-\rho_k^2-\rho_kT_\psi(A\phi_t)}\\
    &\le\frac{rT_\psi(\phi_t)+\sqrt2\rho_k}
              {1-\rho_k^2-\rho_k rT_\psi(\phi_t)}
      =f(T_\psi(\phi_t)),
\end{aligned}
\end{equation}
where the first inequality uses \cref{eq:tangent-trunc} and the second uses \cref{eq:power-step-contraction} and \cref{eq:tpm-denominator-bound}.
We adapt the contraction argument of \cite[Appendix~I.1, Proposition~6]{kirby2026observation} to the function analyzed in \cite[Lemma~4.4]{chandra2026groundstateenergyestimation}.
For $0\le x\le\delta^{-1}$, differentiating \cref{eq:tpm-contraction-map} gives
\begin{equation}\label{eq:derivative}
\begin{aligned}
 0\le f'(x)
 &=\frac{(1-\gamma)\big[1+(\sqrt2-1)\rho_k^2\big]}
        {(1-\rho_k^2-\rho_k(1-\gamma)x)^2}\\
 &\le\frac{(1-\gamma)(1+\gamma^2/16)}{(1-\gamma/4)^2}
 \le1-\gamma/2,
\end{aligned}
\end{equation}
where the first inequality uses \cref{eq:safe-tpm} and $\delta\le1$.
Define
\begin{equation}
\label{eq:u-def}
    u\coloneqq2\rho_k/\gamma,
\end{equation}
the asymptotic upper bound on $T_\psi(\phi_t)$ in \cref{eq:tpm-tangent}.
Eq.~\cref{eq:safe-tpm} gives $u\le\delta/2$.
Hence the denominator $1-\rho_k^2-\rho_kru$ of $f(u)$ is positive, and
\begin{equation}
 (1-\rho_k^2-\rho_k ru)[u-f(u)]
 =\rho_k\left(2-\sqrt2-\frac{2\rho_k^2}{\gamma}-\frac{4r\rho_k^2}{\gamma^2}\right)>0,
\end{equation}
because \cref{eq:safe-tpm}, together with $r=1-\gamma$ and $\delta\le1$, gives $2\rho_k^2/\gamma+4r\rho_k^2/\gamma^2\le\delta^2(2-\gamma)/8\le1/4$.
Hence
\begin{equation}\label{eq:tpm-threshold-sign}
    f(u)<u.
\end{equation}

We prove \cref{eq:tpm-tangent} by showing that if $T_\psi(\phi_t)-u$ is positive, each iteration reduces it to at most $1-\gamma/2$ times its previous value.
Assume \cref{eq:tpm-induction-hypothesis}, as holds at $t=0$.
Then \cref{eq:tpm-denominator-bound} and Lemma~\ref{lem:trunc} ensure that $\phi_{t+1}$ has nonzero ground-state overlap and \cref{eq:step} applies.
If $T_\psi(\phi_t)\le u$, then
\begin{equation}\label{eq:tpm-below-threshold}
  T_\psi(\phi_{t+1})\le f(T_\psi(\phi_t))\le f(u)\le u.
\end{equation}
The first inequality is \cref{eq:step}, the second uses $f'\ge0$ from \cref{eq:derivative}, and the last uses \cref{eq:tpm-threshold-sign}.
On the other hand, if $u<T_\psi(\phi_t)\le\delta^{-1}$, then
\begin{equation}\label{eq:tpm-above-threshold}
\begin{aligned}
  T_\psi(\phi_{t+1})-u
    &\le f(T_\psi(\phi_t))-u\\
    &\le f(T_\psi(\phi_t))-f(u)\\
    &=\int_u^{T_\psi(\phi_t)} f'(z)\,dz
      \le(1-\gamma/2)\bigl(T_\psi(\phi_t)-u\bigr).
\end{aligned}
\end{equation}
The first inequality again uses \cref{eq:step}, the second uses \cref{eq:tpm-threshold-sign}, and the last uses \cref{eq:derivative}.

Both cases give $T_\psi(\phi_{t+1})\le\max\{u,T_\psi(\phi_t)\}\le\delta^{-1}$, since $u\le\delta^{-1}$ and $1-\gamma/2\le1$.
This closes the induction: every iterate has nonzero ground-state overlap and \cref{eq:step} remains applicable.
Combining \cref{eq:tpm-below-threshold} and \cref{eq:tpm-above-threshold} gives
\begin{equation}\label{eq:tpm-one-sided-contraction}
    T_\psi(\phi_{t+1})-u\le(1-\gamma/2)\max\{T_\psi(\phi_t)-u,0\}.
\end{equation}
Iterating \cref{eq:tpm-one-sided-contraction} gives
\begin{equation}\label{eq:tpm-excess-iteration}
    T_\psi(\phi_t)-u\le(1-\gamma/2)^t\max\{T_\psi(\phi_0)-u,0\}\le(1-\gamma/2)^t\delta^{-1},
\end{equation}
where the last inequality uses $T_\psi(\phi_0)\le\delta^{-1}$ and $u\ge0$.
Hence, using $u=2\rho_k/\gamma$ and $1-\gamma/2\le e^{-\gamma/2}$, we have
\begin{equation}\label{eq:tpm-tangent-iteration}
 T_\psi(\phi_t)\le u+(1-\gamma/2)^t\delta^{-1}
 \le\frac{2\rho_k}{\gamma}+\frac{e^{-t\gamma/2}}{\delta},
\end{equation}
which proves \cref{eq:tpm-tangent}.

It remains to prove the energy bound \cref{eq:tpm-energy}.
Condition~\cref{eq:tpm-time} gives $e^{-t\gamma/2}/\delta\le\rho_k/\gamma$, so \cref{eq:tpm-tangent} implies $T_\psi(\phi_t)\le3\rho_k/\gamma$.
Since every excitation energy is at most $\Lambda$,
\begin{equation}\label{eq:tangent-energy}
 0\le\bra{\phi_t}H\ket{\phi_t}-E_0
 \le\Lambda(1-|\braket{\psi}{\phi_t}|^2)
 \le\Lambda T_\psi(\phi_t)^2,
\end{equation}
which gives \cref{eq:tpm-energy}.
If a configuration subspace contains $\phi_t$, its minimum Rayleigh quotient is at most $\bra{\phi_t}H\ket{\phi_t}$, so diagonalizing there preserves the energy guarantee.
\end{proof}

\subsection{Proof of Theorem~\ref{thm:tpm-gapfree}}

\begin{proof}
We show that energy cannot increase after the first truncation and that persistent energy error above $\epsout$ would force the ground-state overlap to exceed one.
For nonzero $v$, write
\begin{equation}
\label{eq:v-error-def}
    \mathcal E(v)\coloneqq \bra vH\ket v/\|v\|^2-E_0\in[0,\Lambda]
\end{equation}
for its energy error.
We first bound the increase in the normalized overlap $\frac{|\braket{\psi}{v}|}{\|v\|}$ under the power step, using the argument of \cite[Lemma~3.2]{chandra2026groundstateenergyestimation}.
Hermiticity of $A$ and $A\psi=\Lambda\psi$ give
\begin{equation}\label{eq:power-ground-overlap}
  |\braket{\psi}{Av}|=|\braket{A\psi}{v}|=\Lambda|\braket{\psi}{v}|.
\end{equation}
Since $0\preceq A\preceq\Lambda I$, we have $A^2\preceq\Lambda A$, and hence
\begin{equation}\label{eq:power-norm-bound}
\begin{aligned}
  \|Av\|^2
    &=\bra vA^2\ket v
      \le\Lambda\bra vA\ket v\\
    &=\Lambda\bigl(c\|v\|^2-\bra vH\ket v\bigr)
      =\Lambda\bigl(\Lambda-\mathcal E(v)\bigr)\|v\|^2.
\end{aligned}
\end{equation}
The second line uses $A=cI-H$, $\Lambda=c-E_0$, and the definition \cref{eq:v-error-def} of $\mathcal E(v)$.
If $\mathcal E(v)<\Lambda$, then $\bra vA\ket v=(\Lambda-\mathcal E(v))\|v\|^2>0$, so $Av\ne0$ and
\begin{equation}\label{eq:power-cosine}
\begin{aligned}
  \frac{|\braket{\psi}{Av}|}{\|Av\|}
    &=\frac{\Lambda|\braket{\psi}{v}|}{\|Av\|}\\
    &\ge\frac{\Lambda|\braket{\psi}{v}|}
              {\sqrt{\Lambda(\Lambda-\mathcal E(v))}\,\|v\|}
      =\sqrt{\frac{\Lambda}{\Lambda-\mathcal E(v)}}\,\frac{|\braket{\psi}{v}|}{\|v\|}.
\end{aligned}
\end{equation}
The first equality uses \cref{eq:power-ground-overlap}, and the inequality uses \cref{eq:power-norm-bound}.

For a normalized $k$-sparse $v$ with $\mathcal E(v)<\Lambda$, we use the Rayleigh-quotient argument of \cite[Proposition~3]{yuan2013truncated} to show that one TPM step cannot increase the energy.
Let $w=\Pk(Av)/\|\Pk(Av)\|$ be the normalized truncation of $Av$.
Then for every normalized $k$-sparse $u$,
\begin{equation}\label{eq:trunc-overlap-max}
  |\braket{u}{Av}|\le\|P_{\operatorname{supp}(u)}Av\|\le\|\Pk(Av)\|=\braket{w}{Av},
\end{equation}
i.e. $w$ maximizes the overlap with $Av$ over all $k$-sparse vectors.
The first inequality uses Cauchy--Schwarz on the support of $u$, then uses $\|u\|=1$, and the second inequality uses the fact that $\Pk(Av)$ retains the $k$ largest-magnitude components of $Av$.
Using \cref{eq:v-error-def}, $H=cI-A$, and $\|v\|=\|w\|=1$, we obtain
\begin{equation}\label{eq:rayleigh-monotone}
\begin{aligned}
  \mathcal E(v)-\mathcal E(w)
    &=\bra wA\ket w-\bra vA\ket v\\
    &=2\operatorname{Re}\bra{w-v}A\ket v
      +\bra{w-v}A\ket{w-v}\\
    &\ge\bra{w-v}A\ket{w-v}\ge0.
\end{aligned}
\end{equation}
The first inequality uses $\operatorname{Re}\braket{w}{Av}=\|P_k(Av)\|\ge\bra vA\ket v$ from \cref{eq:trunc-overlap-max} with $u=v$, while the second uses $A\succeq0$.
By \cref{eq:tpm-iteration}, every iterate $\phi_j$ with $j\ge1$ is $k$-sparse.
Thus \cref{eq:rayleigh-monotone} applies to subsequent steps, without requiring $\phi_0$ to be $k$-sparse.

Let $\theta=\epsout/\Lambda\in(0,1)$.
To bound the truncation loss for inputs $y$ with $\frac{|\braket{\psi}{y}|}{\|y\|}\ge\delta/2$, choose $s$ attaining the minimum in \cref{eq:nu-tail}.
Equations~\cref{eq:nu-tail} and \cref{eq:gapfree-conditions} give $\tau_s(\psi)^2\le\delta\nu_k/2\le\theta\delta^2/8$.
Thus $\tau_s(\psi)^2<\frac{|\braket{\psi}{y}|^2}{\|y\|^2}$, so evaluating \cref{eq:cosine-trunc} at this $s$ gives
\begin{equation}\label{eq:cosine-linearized}
\begin{aligned}
  \frac{|\braket{\psi}{\Pk(y)}|}{\|\Pk(y)\|}
    &\ge\sqrt{\frac{|\braket{\psi}{y}|^2}{\|y\|^2}-\tau_s(\psi)^2}
      -\frac{\|P_s(\psi)\|_1}{\sqrt{k}}\\
    &\ge \frac{|\braket{\psi}{y}|}{\|y\|}-\frac{\tau_s(\psi)^2\|y\|}{|\braket{\psi}{y}|}
      -\frac{\|P_s(\psi)\|_1}{\sqrt{k}}\\
    &\ge \frac{|\braket{\psi}{y}|}{\|y\|}-\frac{2\tau_s(\psi)^2}{\delta}
      -\frac{\|P_s(\psi)\|_1}{\sqrt{k}}
      =\frac{|\braket{\psi}{y}|}{\|y\|}-\nu_k.
\end{aligned}
\end{equation}
The second inequality uses $\sqrt{1-x}\ge1-x$ with $x=\tau_s(\psi)^2\|y\|^2/|\braket{\psi}{y}|^2\in[0,1)$.
The third uses $\frac{|\braket{\psi}{y}|}{\|y\|}\ge\delta/2$, and the last equality uses the choice of $s$ in \cref{eq:nu-tail}.

The energy bound \cref{eq:tangent-energy}, applied to $\phi_0$, gives $\mathcal E(\phi_0)\le\Lambda(1-\delta^2)<\Lambda$, and \cref{eq:power-cosine} gives $\frac{|\braket{\psi}{A\phi_0}|}{\|A\phi_0\|}\ge\delta$.
Equation~\cref{eq:cosine-linearized} therefore gives $|\braket{\psi}{\phi_1}|\ge\delta-\nu_k>0$, hence $\mathcal E(\phi_1)\le\Lambda(1-|\braket{\psi}{\phi_1}|^2)<\Lambda$.
Every later iterate is $k$-sparse, so \cref{eq:rayleigh-monotone} proves inductively that all iterates are well defined and $0\le \mathcal E(\phi_t)\le\cdots\le \mathcal E(\phi_1)<\Lambda$.

Suppose for a contradiction that $\mathcal E(\phi_t)>\epsout=\Lambda\theta$.
Energy monotonicity gives $\mathcal E(\phi_j)>\Lambda\theta$ for $1\le j\le t$.
Let
\begin{equation}\label{eq:gapfree-recurrence}
  h=(1-\theta)^{-1/2}>1.
\end{equation}
For $1\le j<t$ with $|\braket{\psi}{\phi_j}|\ge\delta/2$, \cref{eq:power-cosine} and \cref{eq:cosine-linearized} give
\begin{equation}\label{eq:gapfree-overlap-step}
  |\braket{\psi}{\phi_{j+1}}|\ge h|\braket{\psi}{\phi_j}|-\nu_k.
\end{equation}
Starting from $|\braket{\psi}{\phi_1}|\ge\delta-\nu_k$, induction gives, for $1\le j\le t$,
\begin{equation}\label{eq:gapfree-overlap-growth}
\begin{aligned}
  |\braket{\psi}{\phi_j}|
    &\ge h^{j-1}\left(\delta-\nu_k\sum_{\ell=0}^{j-1}h^{-\ell}\right)\\
    &\ge h^{j-1}\left(\delta-\frac{2\nu_k}{\theta}\right)
      \ge\frac{\delta}{2}h^{j-1}.
\end{aligned}
\end{equation}
The first inequality holds at $j=1$ by the bound on $|\braket{\psi}{\phi_1}|$; substituting it into \cref{eq:gapfree-overlap-step} gives the same expression with $j$ replaced by $j+1$.
The second inequality uses $\sum_{\ell=0}^{j-1}h^{-\ell}\le(1-h^{-1})^{-1}=(1+\sqrt{1-\theta})/\theta\le2/\theta$, and the last uses \cref{eq:gapfree-conditions}.
The resulting bound $|\braket{\psi}{\phi_j}|\ge\delta/2$ permits the next application of \cref{eq:gapfree-overlap-step}, completing the induction.
Since $\log h=-\tfrac12\log(1-\theta)>\theta/2$, the iteration bound in \cref{eq:gapfree-conditions} yields
\begin{equation}\label{eq:gapfree-contradiction}
  |\braket{\psi}{\phi_t}|\ge\frac{\delta}{2}h^{t-1}
    >\frac{\delta}{2}e^{\theta(t-1)/2}\ge1.
\end{equation}
This is a contradiction since $\psi$ and $\phi_t$ are normalized, so $|\braket{\psi}{\phi_t}|\le1$.
Thus the assumption $\mathcal E(\phi_t)>\epsout$ is false, proving \cref{eq:gapfree-energy}.
\end{proof}

\subsection{Proof of Lemma~\ref{lem:tpm-inexact}}

\begin{proof}
The input to truncation and the resulting iterate are now
\begin{equation}\label{eq:tpm-inexact-iterate}
 y_j=A\phi_j+e_j,\quad \|e_j\|\le\epsilon_{\mathrm{mv}},
 \qquad
 \phi_{j+1}=\frac{P_k(y_j)}{\|P_k(y_j)\|}.
\end{equation}
To modify the exact-arithmetic proofs, we account for $e_j$ as follows.
\begin{itemize}

\item We can mainly recycle the original proof of Theorem~\ref{thm:tpm} by simply replacing $\rho_k$ with $\widehat\rho_k$, including in referenced equations used to justify steps.

\item The single exception requiring more substantive modification is as follows.
In the sentence containing \cref{eq:step}, $y=A\phi_t$ (the subscript of $y_t$ was suppressed in the exact arithmetic proof) becomes $y_t=A\phi_t+e_t$ as in \cref{eq:tpm-inexact-iterate}, and \cref{eq:step} itself must correspondingly be modified.

Let
\begin{equation}\label{eq:tpm-inexact-relative-error}
  q\coloneqq\frac{\epsilon_{\mathrm{mv}}}{\Lambda |\braket{\psi}{\phi_t}|}
    \le\frac{2\epsilon_{\mathrm{mv}}}{\Lambda\delta}
    =\frac{(\widehat\rho_k-\rho_k)^2}{2}.
\end{equation}
The inequality in \cref{eq:tpm-inexact-relative-error} uses $|\braket{\psi}{\phi_t}|=(1+T_\psi(\phi_t)^2)^{-1/2}\ge\delta/\sqrt{1+\delta^2}\ge\delta/2$, where the first inequality uses \cref{eq:tpm-induction-hypothesis}.
The equality in \cref{eq:tpm-inexact-relative-error} follows from \cref{eq:tpm-inexact-rho}, the definition of $\widehat\rho_k$.

We next bound $T_\psi(y_t)$ by inserting the definition \cref{eq:tpm-inexact-iterate} of $y_t$ into \cref{eq:tangent-definition} and using \cref{eq:power-ground-overlap} together with the triangle and reverse triangle inequalities to bound the numerator and denominator, respectively:
\begin{equation}\label{eq:tpm-inexact-input-tangent}
\begin{aligned}
  T_\psi(y_t)
    &\le\frac{\|(I-\ket\psi\bra\psi)A\phi_t\|+\epsilon_{\mathrm{mv}}}
                  {\Lambda |\braket{\psi}{\phi_t}|-\epsilon_{\mathrm{mv}}}\\
    &=\frac{T_\psi(A\phi_t)+q}{1-q}.
\end{aligned}
\end{equation}
$q<1$ makes the denominator positive: it follows from \cref{eq:tpm-inexact-relative-error} together with
\begin{equation}
    0\le\rho_k\le\widehat\rho_k\le1/4,
\end{equation}
which in turn follows from \cref{eq:tpm-inexact-rho} and \cref{eq:safe-tpm} (applied to $\widehat\rho_k$).

We will want to apply Lemma~\ref{lem:trunc} for our new $y_t$ but the old $\rho_k$: to check the truncation condition \cref{eq:tangent-trunc-condition}, we have
\begin{equation}\label{eq:tpm-inexact-truncation-condition}
\begin{aligned}
  1-\rho_k^2-\rho_kT_\psi(y_t)
    &\ge\frac{1-\rho_k^2-\rho_kT_\psi(A\phi_t)-q(1-\rho_k^2+\rho_k)}{1-q}\\
    &\ge\frac{1-\widehat\rho_k^2-\widehat\rho_kT_\psi(A\phi_t)}{1-q}>0.
\end{aligned}
\end{equation}
The first inequality inserts \cref{eq:tpm-inexact-input-tangent}; the second uses $q(1-\rho_k^2+\rho_k)\le2q\le(\widehat\rho_k-\rho_k)^2\le\widehat\rho_k^2-\rho_k^2$ from \cref{eq:tpm-inexact-relative-error} and $\rho_k\le\widehat\rho_k$.
The final inequality (strict positivity) in \cref{eq:tpm-inexact-truncation-condition} follows from \cref{eq:tpm-denominator-bound} applied to $\widehat\rho_k$.

This finally gives us all the pieces we need to modify \cref{eq:step}:
\begin{equation}\label{eq:tpm-inexact-step}
\begin{aligned}
  T_\psi(\phi_{t+1})
    &=T_\psi(P_k(y_t))\\
    &\le\frac{T_\psi(y_t)+\sqrt2\rho_k}
                  {1-\rho_k^2-\rho_kT_\psi(y_t)}\\
    &\le\frac{T_\psi(A\phi_t)+q+\sqrt2\rho_k(1-q)}
                  {1-\rho_k^2-\rho_kT_\psi(A\phi_t)-q(1-\rho_k^2+\rho_k)}\\
    &\le\frac{T_\psi(A\phi_t)+\sqrt2\widehat\rho_k}
                  {1-\widehat\rho_k^2-\widehat\rho_kT_\psi(A\phi_t)}\\
    &\le\frac{rT_\psi(\phi_t)+\sqrt2\widehat\rho_k}
                  {1-\widehat\rho_k^2-\widehat\rho_k rT_\psi(\phi_t)}.
\end{aligned}
\end{equation}
The first inequality applies \cref{eq:tangent-trunc} to $y_t$ and $\rho_k$, and the second inserts \cref{eq:tpm-inexact-input-tangent}.
The third uses \cref{eq:tpm-inexact-truncation-condition} for the denominator and $q(1-\sqrt2\rho_k)\le q\le\widehat\rho_k-\rho_k\le\sqrt2(\widehat\rho_k-\rho_k)$ for the numerator, where $q\le\widehat\rho_k-\rho_k$ follows from \cref{eq:tpm-inexact-relative-error} and $0\le\widehat\rho_k-\rho_k\le1/4$.
The last inequality uses \cref{eq:power-step-contraction}; its right-hand denominator is positive by \cref{eq:tpm-denominator-bound} with $\rho_k$ replaced by $\widehat\rho_k$.

\item Moving on to Theorem~\ref{thm:tpm-gapfree}, we can again mainly recycle the original proof by simply replacing $\nu_k$ with $\widehat\nu_k$, including in referenced equations used to justify steps.
The items that require additional modification beyond this are as follows:

\item Monotonicity \cref{eq:rayleigh-monotone} for the energy error $\mathcal E$ defined in \cref{eq:v-error-def} was used to establish existence of the iterates and to lower-bound earlier energy errors by the final error.
In the present case, the multiplication error $e_j$ can increase the energy from iteration to iteration, so we now need to bound the increase:
\begin{equation}\label{eq:tpm-inexact-energy-increase}
\begin{aligned}
  \mathcal E(\phi_{j+1})-\mathcal E(\phi_j)
    &=\bra{\phi_j}A\ket{\phi_j}-\bra{\phi_{j+1}}A\ket{\phi_{j+1}}\\
    &=-2\operatorname{Re}\bra{\phi_{j+1}-\phi_j}A\ket{\phi_j}
       -\bra{\phi_{j+1}-\phi_j}A\ket{\phi_{j+1}-\phi_j}\\
    &=-2\operatorname{Re}\braket{\phi_{j+1}-\phi_j}{y_j}
       +2\operatorname{Re}\braket{\phi_{j+1}-\phi_j}{e_j}-\bra{\phi_{j+1}-\phi_j}A\ket{\phi_{j+1}-\phi_j}\\
    &\le2\operatorname{Re}\braket{\phi_{j+1}-\phi_j}{e_j}\\
    &\le2\|\phi_{j+1}-\phi_j\|\epsilon_{\mathrm{mv}}
      \le4\epsilon_{\mathrm{mv}}.
\end{aligned}
\end{equation}
The first two equalities follow the expansion in \cref{eq:rayleigh-monotone}, with the energy difference reversed; the third substitutes $A\phi_j=y_j-e_j$ from \cref{eq:tpm-inexact-iterate}.
The first inequality then discards the first term in its left-hand-side expression by using $\operatorname{Re}\braket{\phi_j}{y_j}\le\|P_k(y_j)\|=\operatorname{Re}\braket{\phi_{j+1}}{y_j}$ from \cref{eq:trunc-overlap-max} applied to $y_j$ (requiring $j\ge1$ so that $\phi_j$ is $k$-sparse), and discards the third term using $A\succeq0$.
The second uses Cauchy--Schwarz and \cref{eq:tpm-inexact-iterate}, and the last uses $\|\phi_{j+1}-\phi_j\|\le\|\phi_{j+1}\|+\|\phi_j\|=2$.

\item The first-step overlap bound following \cref{eq:cosine-linearized} and the recurrence \cref{eq:gapfree-overlap-step} must account for replacing $A\phi_j$ by $y_j$ before truncation.
We first bound the additional loss in normalized overlap caused by this replacement, then add the truncation loss $\nu_k$.
Equation~\cref{eq:tpm-inexact-nu} and the assumption $\widehat\nu_k\le\epsout\delta/(4\Lambda)$ from \cref{eq:gapfree-conditions} give
\begin{equation}\label{eq:tpm-inexact-overlap-budget}
  \frac{4\epsilon_{\mathrm{mv}}}{\Lambda\delta}
    =\frac{\widehat\nu_k-\nu_k}{2}
    \le\frac{\widehat\nu_k}{2}
    \le\frac{\epsout\delta}{8\Lambda}<\frac{\delta}{8}.
\end{equation}
Assume the same induction hypothesis $|\braket{\psi}{\phi_j}|\ge\delta/2$ used to derive \cref{eq:gapfree-overlap-step}: this, the reverse triangle inequality, \cref{eq:power-ground-overlap}, and \cref{eq:tpm-inexact-overlap-budget} give $|\braket{\psi}{y_j}|\ge\Lambda |\braket{\psi}{\phi_j}|-\epsilon_{\mathrm{mv}}>0$.
Using $\|y_j\|\le\|A\phi_j\|+\epsilon_{\mathrm{mv}}$ from \cref{eq:tpm-inexact-iterate}, we obtain
\begin{equation}\label{eq:tpm-inexact-input-cosine}
\begin{aligned}
  \frac{|\braket{\psi}{y_j}|}{\|y_j\|}
    &\ge\frac{\Lambda |\braket{\psi}{\phi_j}|-\epsilon_{\mathrm{mv}}}
                 {\|A\phi_j\|+\epsilon_{\mathrm{mv}}}\\
    &=\frac{|\braket{\psi}{A\phi_j}|}{\|A\phi_j\|}
       -\frac{\left(1+\frac{|\braket{\psi}{A\phi_j}|}{\|A\phi_j\|}\right)\epsilon_{\mathrm{mv}}}
                    {\|A\phi_j\|+\epsilon_{\mathrm{mv}}}\\
    &\ge \frac{|\braket{\psi}{A\phi_j}|}{\|A\phi_j\|}-\frac{2\epsilon_{\mathrm{mv}}}{\|A\phi_j\|}
      \ge \frac{|\braket{\psi}{A\phi_j}|}{\|A\phi_j\|}-\frac{4\epsilon_{\mathrm{mv}}}{\Lambda\delta}.
\end{aligned}
\end{equation}
The equality uses \cref{eq:power-cosine}; the last two inequalities use $\frac{|\braket{\psi}{A\phi_j}|}{\|A\phi_j\|}\le1$ and $\|A\phi_j\|\ge|\braket{\psi}{A\phi_j}|=\Lambda |\braket{\psi}{\phi_j}|\ge\Lambda\delta/2$, respectively.
Equation~\cref{eq:tpm-inexact-input-cosine} bounds the overlap loss due to multiplication error.

To include truncation, assume (to be established later) that
\begin{equation}
\label{eq:trunc-condition}
    \frac{|\braket{\psi}{y_j}|}{\|y_j\|}\ge\delta/2,
\end{equation}
which enables us to apply \cref{eq:cosine-linearized} in its original form (i.e., with $\nu_k$) to $y_j$:
\begin{equation}\label{eq:tpm-inexact-cosine-loss}
    |\braket{\psi}{\phi_{j+1}}|
    \ge \frac{|\braket{\psi}{y_j}|}{\|y_j\|}-\nu_k
    \ge \frac{|\braket{\psi}{A\phi_j}|}{\|A\phi_j\|}-\nu_k-\frac{4\epsilon_{\mathrm{mv}}}{\Lambda\delta}
    \ge \frac{|\braket{\psi}{A\phi_j}|}{\|A\phi_j\|}-\widehat\nu_k.
\end{equation}
The second inequality inserts \cref{eq:tpm-inexact-input-cosine}, and the last uses \cref{eq:tpm-inexact-nu}, bounding the combined overlap loss from multiplication error and truncation by $\widehat\nu_k$.
Together with \cref{eq:power-cosine}, \cref{eq:tpm-inexact-cosine-loss} gives the recurrence \cref{eq:gapfree-overlap-step} with $\nu_k$ replaced by $\widehat\nu_k$, provided $\epsout<\mathcal E(\phi_j)<\Lambda$ and \cref{eq:trunc-condition} hold.
The final bullet below verifies these conditions.

To recover the first-step ($j=1$) bound in \cref{eq:gapfree-overlap-growth} with $\nu_k$ replaced by $\widehat\nu_k$, we verify the condition $\frac{|\braket{\psi}{y_0}|}{\|y_0\|}\ge\delta/2$ required to apply \cref{eq:tpm-inexact-cosine-loss}: it is established using $\frac{|\braket{\psi}{A\phi_0}|}{\|A\phi_0\|}\ge\delta$ from \cref{eq:power-cosine}, together with \cref{eq:tpm-inexact-overlap-budget} and \cref{eq:tpm-inexact-input-cosine}, to obtain $\frac{|\braket{\psi}{y_0}|}{\|y_0\|}\ge\delta-4\epsilon_{\mathrm{mv}}/(\Lambda\delta)>7\delta/8>\delta/2$.
Equations~\cref{eq:tpm-inexact-cosine-loss} and \cref{eq:tpm-inexact-overlap-budget} therefore establish the modified first-step bound:
\begin{equation}\label{eq:tpm-inexact-first-overlap}
  |\braket{\psi}{\phi_1}|\ge\delta-\widehat\nu_k\ge\frac{3\delta}{4}.
\end{equation}

\item The existence argument following \cref{eq:cosine-linearized} must use \cref{eq:tpm-inexact-energy-increase} in place of energy monotonicity.
For $1\le j<t$, suppose the iterates are defined through $\phi_j$.
Then
\begin{equation}\label{eq:tpm-inexact-nonzero-input}
\begin{aligned}
  \|y_j\|
    &\ge\|A\phi_j\|-\epsilon_{\mathrm{mv}}
      \ge\bra{\phi_j}A\ket{\phi_j}-\epsilon_{\mathrm{mv}}\\
    &=\Lambda-\mathcal E(\phi_j)-\epsilon_{\mathrm{mv}}\\
    &\ge\Lambda-\mathcal E(\phi_1)-(4j-3)\epsilon_{\mathrm{mv}}\\
    &\ge\frac{9\Lambda\delta^2}{16}-(4j-3)\epsilon_{\mathrm{mv}}
      \ge\frac{5\Lambda\delta^2}{16}>0.
\end{aligned}
\end{equation}
The first two inequalities use \cref{eq:tpm-inexact-iterate} and Cauchy--Schwarz; the equality uses the energy-error definition \cref{eq:v-error-def}.
The next inequality sums \cref{eq:tpm-inexact-energy-increase} over the preceding $j-1$ steps.
The next bounds $\mathcal E(\phi_1)$ using \cref{eq:tangent-energy} and \cref{eq:tpm-inexact-first-overlap}.
The next bound uses the Lemma's assumption that $t\epsilon_{\mathrm{mv}}\le\Lambda\delta^2/16$.
The final positivity bound is trivial.
Since $y_j\ne0$, also $P_k(y_j)\ne0$, so \cref{eq:tpm-inexact-iterate} defines $\phi_{j+1}$.
Starting with $\phi_1$ from \cref{eq:tpm-inexact-first-overlap}, this proves existence through iteration $t$.

\item Replace the contradiction assumption preceding \cref{eq:gapfree-recurrence} by $\mathcal E(\phi_t)>\epsout+4t\epsilon_{\mathrm{mv}}$.
Summing \cref{eq:tpm-inexact-energy-increase} from $j$ to $t-1$ recovers the earlier-energy bound needed in the original proof:
\begin{equation}\label{eq:tpm-inexact-backward-energy}
  \mathcal E(\phi_j)
    \ge\mathcal E(\phi_t)-4(t-j)\epsilon_{\mathrm{mv}}
    >\epsout,\qquad 1\le j\le t.
\end{equation}
With $\theta=\epsout/\Lambda$ and $h=(1-\theta)^{-1/2}$ as in \cref{eq:gapfree-recurrence}, consider a step $1\le j<t$ under the original induction hypothesis $|\braket{\psi}{\phi_j}|\ge\delta/2$.
Before using \cref{eq:tpm-inexact-cosine-loss}, we verify its remaining condition:
\begin{equation}\label{eq:tpm-inexact-cosine-domain}
\begin{aligned}
  \frac{|\braket{\psi}{y_j}|}{\|y_j\|}
    &\ge h|\braket{\psi}{\phi_j}|-\frac{4\epsilon_{\mathrm{mv}}}{\Lambda\delta}\\
    &\ge\frac{h\delta}{2}-\frac{\theta\delta}{8}
      \ge\frac{\delta}{2}.
\end{aligned}
\end{equation}
For the first inequality, apply \cref{eq:power-cosine} using $\epsout<\mathcal E(\phi_j)<\Lambda$ from \cref{eq:tpm-inexact-backward-energy} and \cref{eq:tpm-inexact-nonzero-input}, then insert \cref{eq:tpm-inexact-input-cosine}.
The second inequality uses the induction hypothesis and \cref{eq:tpm-inexact-overlap-budget}.
The last uses $h-1=\theta/[\sqrt{1-\theta}(1+\sqrt{1-\theta})]\ge\theta/2$.
Equations~\cref{eq:tpm-inexact-cosine-loss} and \cref{eq:power-cosine} now give \cref{eq:gapfree-overlap-step} with $\widehat\nu_k$ replacing $\nu_k$.
Together with \cref{eq:tpm-inexact-first-overlap}, this permits the original induction \cref{eq:gapfree-overlap-growth} and contradiction \cref{eq:gapfree-contradiction}, with $\widehat\nu_k$ in place of $\nu_k$.
They give $|\braket{\psi}{\phi_t}|>1$, contradicting the upper bound of one on a normalized overlap.
Thus the enlarged final-error assumption above is false, proving \cref{eq:tpm-inexact-energy}.

\end{itemize}

\end{proof}

\subsection{Proof of Theorem~\ref{thm:tpm-runtime}}\label{sec:tpm-runtime-proof}

\begin{proof}
Take $\sigma=1/256$ for the absolute constant in the Theorem statement.
We apply Lemma~\ref{lem:tpm-inexact} to bound the iterate's energy error by $\epsout/2$, reserving another $\epsout/2$ for numerical error in evaluating its Rayleigh quotient.
This equal split is only for convenience in the proof; the numerical evaluation can use any smaller fixed fraction of $\epsout$ without changing the asymptotic runtime bound.

Both cutoff choices \cref{eq:tpm-runtime-gapped-parameters} and \cref{eq:tpm-runtime-gapfree-parameters} cap $k$ at $2^n$, so we first account for that case.
At full cutoff $k=2^n$, $P_k(y)=y$, so the truncation bounds \cref{eq:tangent-trunc} and \cref{eq:cosine-linearized} hold with $0$ in place of $\rho_k$ and $\nu_k$, respectively.
Below, we apply Lemma~\ref{lem:tpm-inexact} after verifying its hypotheses for $k<2^n$; for $k=2^n$, its proof gives the same convergence bounds with the $\rho_k$ and $\nu_k$ terms omitted from \cref{eq:tpm-inexact-rho} and \cref{eq:tpm-inexact-nu}, respectively.
In the following argument, we will indicate where to remove them in the $k=2^n$ case.

For the gapped result \cref{eq:tpm-total-runtime}, use $k,t$ from \cref{eq:tpm-runtime-gapped-parameters} and multiplication tolerance
\begin{equation}\label{eq:tpm-runtime-gapped-step-error}
  \epsilon_{\mathrm{mv}}
    =\frac{\Delta^2\delta\min\{\delta^2,\epsout\}}{2^{14}}.
\end{equation}
The relative gap satisfies $\gamma\ge\Delta/\Lambda$.
For $k<2^n$,
\begin{equation}\label{eq:tpm-runtime-small-rho}
\begin{aligned}
  \widehat\rho_k
    &\le\tau_s(\psi)+\sqrt{\frac{s}{k}}
              +2\sqrt{\frac{\epsilon_{\mathrm{mv}}}{\Lambda\delta}}\\
    &\le\gamma\left(\frac18+\frac1{256}+\frac1{32}\right)\min\{\delta,\sqrt{\epsout}\}\\
    &\le\frac{3\gamma}{16}\min\{\delta,\sqrt{\epsout}\}.
\end{aligned}
\end{equation}
The first inequality uses \cref{eq:tpm-inexact-rho} and \cref{eq:rho}, with $\|P_s(\psi)\|_1\le\sqrt s$.
For the second inequality, \cref{eq:tpm-runtime-tail} with $\sigma=1/256$, \cref{eq:tpm-runtime-gapped-parameters}, and \cref{eq:tpm-runtime-gapped-step-error} bound the three terms by $\min\{\delta,\sqrt{\epsout}\}$ times $\Delta/16$, $\Delta/512$, and $\Delta/(64\sqrt\Lambda)$, respectively.
Using $\Delta\le\gamma\Lambda$ and the bound $\Lambda\le2$ from Appendix~\ref{sec:runtime-costs}, these coefficients satisfy $\Delta/16\le\gamma/8$, $\Delta/512\le\gamma/256$, and $\Delta/(64\sqrt\Lambda)\le\gamma\sqrt\Lambda/64\le\gamma/32$.
For $k=2^n$, the truncation contributions $\tau_s(\psi)$ and $\sqrt{s/k}$ in the first line of \cref{eq:tpm-runtime-small-rho} are absent, so the same final bound holds.

The sufficient condition \cref{eq:safe-tpm} therefore holds with $\widehat\rho_k$, and \cref{eq:tpm-tangent} gives
\begin{equation}\label{eq:tpm-runtime-gapped-final-tangent}
  T_\psi(\phi_t)
    \le\frac{e^{-t\gamma/2}}{\delta}+\frac{2\widehat\rho_k}{\gamma}
    \le\left(\frac1{16}+\frac38\right)\sqrt{\epsout}
    =\frac{7\sqrt{\epsout}}{16}.
\end{equation}
For the second inequality, \cref{eq:tpm-runtime-gapped-parameters} and $\gamma\ge\Delta/\Lambda\ge\Delta/2$ give $t\gamma/2\ge\log[16/(\delta\sqrt{\epsout})]$, and the bound $2\widehat\rho_k/\gamma\le3\sqrt{\epsout}/8$ follows from \cref{eq:tpm-runtime-small-rho}.
Combining \cref{eq:tangent-energy} and \cref{eq:tpm-runtime-gapped-final-tangent} with $\Lambda\le2$ establishes the $\epsout/2$ iterate energy bound for the gapped case:
\begin{equation}\label{eq:tpm-runtime-gapped-final-energy}
  \mathcal E(\phi_t)
    \le2T_\psi(\phi_t)^2
    \le\frac{49\epsout}{128}
    <\frac{\epsout}{2}.
\end{equation}

For the gap-independent result \cref{eq:tpm-total-gapfree-runtime}, use $k,t$ from \cref{eq:tpm-runtime-gapfree-parameters} and choose
\begin{equation}\label{eq:tpm-runtime-gapfree-step-error}
  \epsilon_{\mathrm{mv}}=\frac{\epsout\delta^2}{1024t}.
\end{equation}
For $k<2^n$,
\begin{equation}\label{eq:tpm-runtime-small-nu}
\begin{aligned}
  \widehat\nu_k
    &\le\frac{2\tau_s(\psi)^2}{\delta}+\sqrt{\frac{s}{k}}
                 +\frac{8\epsilon_{\mathrm{mv}}}{\Lambda\delta}\\
    &\le\epsout\delta\left(\frac1{128}+\frac1{64}+\frac1{128}\right)
      =\frac{\epsout\delta}{32}
      \le\frac{(\epsout/4)\delta}{4\Lambda}.
\end{aligned}
\end{equation}
The first inequality uses \cref{eq:tpm-inexact-nu} and \cref{eq:nu-tail}, with the same bound $\|P_s(\psi)\|_1\le\sqrt s$ used in \cref{eq:tpm-runtime-small-rho}.
For the second inequality, the tail condition \cref{eq:tpm-runtime-gapfree-tail} with $\sigma=1/256$ gives $2\tau_s(\psi)^2/\delta\le\epsout\delta/128$.
The cutoff argument used in \cref{eq:tpm-runtime-small-rho}, applied to \cref{eq:tpm-runtime-gapfree-parameters}, gives $\sqrt{s/k}\le\epsout\delta/64$.
The multiplication tolerance \cref{eq:tpm-runtime-gapfree-step-error} gives $8\epsilon_{\mathrm{mv}}/(\Lambda\delta)=\epsout\delta/(128\Lambda t)\le\epsout\delta/128$, since $\Lambda\ge1$ by Appendix~\ref{sec:runtime-costs} and $t\ge1$ by \cref{eq:tpm-runtime-gapfree-parameters}.
The last inequality in \cref{eq:tpm-runtime-small-nu} uses $\Lambda\le2$ from Appendix~\ref{sec:runtime-costs}.
As in \cref{eq:tpm-runtime-small-rho}, the truncation contributions $2\tau_s(\psi)^2/\delta$ and $\sqrt{s/k}$ are absent when $k=2^n$, so the same final bound holds.

The iteration count in \cref{eq:tpm-runtime-gapfree-parameters} satisfies $t\ge1+(2\Lambda/(\epsout/4))\log(2/\delta)$ because $\Lambda\le2$; together with \cref{eq:tpm-runtime-small-nu}, this verifies \cref{eq:gapfree-conditions} with $\widehat\nu_k$ and target $\epsout/4$.
The additional hypothesis of Lemma~\ref{lem:tpm-inexact} follows from \cref{eq:tpm-runtime-gapfree-step-error}: $t\epsilon_{\mathrm{mv}}=\epsout\delta^2/1024\le\Lambda\delta^2/16$, since $\epsout<1\le\Lambda$.
Equation~\cref{eq:tpm-inexact-energy}, with target $\epsout/4$, therefore gives the required $\epsout/2$ iterate energy bound for the gap-independent case:
\begin{equation}\label{eq:tpm-runtime-gapfree-final-energy}
  \mathcal E(\phi_t)\le\frac{\epsout}{4}+4t\epsilon_{\mathrm{mv}}
    =\epsout\left(\frac14+\frac{\delta^2}{256}\right)
    \le\frac{\epsout}{2}.
\end{equation}
The equality uses \cref{eq:tpm-runtime-gapfree-step-error}, and the last inequality uses $\delta\le1$.

To implement \cref{eq:tpm-inexact-iterate}, we store each retained vector with finite binary coordinates; $\phi_j$ denotes its exact normalization.
Error in evaluating this normalization is included in the next multiplication error $e_j$.
As defined in Appendix~\ref{sec:runtime-costs}, $C_{\mathrm{mv}}$ is the cost in bit operations of computing the sparse vector $H\ket j$ for one configuration $j$.
We evaluate this cost at the finest accuracy used below, including the final energy evaluation.
For a normalized iterate $v$ with $m$ nonzero coordinates, let $\widehat v$ be a finite-precision approximation to $v$ with $\|\widehat v-v\|\le\epsilon_{\mathrm{mv}}/12$ and zero outside the support of $v$.
The following list gives the costs of one TPM iteration.
\begin{itemize}
\item \emph{Column evaluation.}
Computing approximations $\widehat a_j$ to the $m$ columns $A\ket j=2\ket j-H\ket j$ costs $O(C_{\mathrm{mv}}m)$ and returns $O(C_{\mathrm{mv}})$ entries each.
Require
\begin{equation}
\label{eq:col-tol}
    \|\widehat a_j-A\ket j\|\le\frac{\epsilon_{\mathrm{mv}}}{8\sqrt m},
\end{equation}
allocating half the tolerance to evaluation and half to rounding.
\item \emph{Multiplication.}
Exact binary arithmetic forms $y=\sum_{j\in\operatorname{supp}(v)}\widehat v_j\widehat a_j$, costing $\widetilde O(C_{\mathrm{mv}}m)$.
Lemma~\ref{lem:tpm-inexact} requires $\|y-Av\|\le\epsilon_{\mathrm{mv}}$; using $A\widehat v=\sum_{j\in\operatorname{supp}(v)}\widehat v_jA\ket j$ gives
\begin{equation}\label{eq:tpm-runtime-precision}
\begin{aligned}
  \|y-Av\|
    &=\left\|\sum_{j\in\operatorname{supp}(v)}\widehat v_j(\widehat a_j-A\ket j)+A(\widehat v-v)\right\|\\
    &\le\sum_{j\in\operatorname{supp}(v)}|\widehat v_j|\,\|\widehat a_j-A\ket j\|+\|A(\widehat v-v)\|\\
    &\le\|\widehat v\|_1\frac{\epsilon_{\mathrm{mv}}}{8\sqrt m}+2\|\widehat v-v\|\\
    &\le\frac{\epsilon_{\mathrm{mv}}}{4}+\frac{\epsilon_{\mathrm{mv}}}{6}<\epsilon_{\mathrm{mv}}.
\end{aligned}
\end{equation}
The second inequality uses \cref{eq:col-tol} and $\|A\|\le2$ from Appendix~\ref{sec:runtime-costs}; the last uses $\|\widehat v-v\|\le\epsilon_{\mathrm{mv}}/12$ and $\|\widehat v\|_1\le\sqrt m\|\widehat v\|\le2\sqrt m$.
\item \emph{Truncation.}
Exact squared-magnitude comparisons select $P_k(y)$ among $O(C_{\mathrm{mv}}m)$ coordinates in $\widetilde O(C_{\mathrm{mv}}m)$ bit operations.
\item \emph{Input preparation.}
Normalizing $P_k(y)$ prepares the next input; its norm controls the precision needed for this division.
Since $A\succeq I$ (Appendix~\ref{sec:runtime-costs}), \cref{eq:tpm-runtime-precision} gives $\|y\|\ge\|Av\|-\epsilon_{\mathrm{mv}}\ge1-\epsilon_{\mathrm{mv}}$, and $P_k$ retains a largest-magnitude coordinate, so
\begin{equation}\label{eq:tpm-runtime-normalization-bound}
  \|P_k(y)\|\ge\frac{\|y\|}{\sqrt{|\operatorname{supp}(y)|}}
             \ge\frac{1-\epsilon_{\mathrm{mv}}}{\sqrt{|\operatorname{supp}(y)|}}.
\end{equation}
Since $y$ has $O(C_{\mathrm{mv}}m)$ entries, \cref{eq:tpm-runtime-normalization-bound} allows normalization and column rounding using
\begin{equation}\label{eq:tpm-runtime-bit-precision}
  O\!\left(\log\frac{C_{\mathrm{mv}}(\chi+k+1)}
                         {\min\{\epsilon_{\mathrm{mv}},\epsout\}}\right)
\end{equation}
bits per number, giving normalization cost $\widetilde O(C_{\mathrm{mv}}m)$.
Initially $m=\chi$, and the supplied amplitude routine prepares $\widehat v$ in $\widetilde O(m)$.
\end{itemize}
Adding these costs gives $\widetilde O(C_{\mathrm{mv}}m)$ bit operations per step.

For the final energy estimate, write $z$ for the finite-precision approximation of $H\phi_t$.
Then repeat \cref{eq:tpm-runtime-precision} with $H$ in place of $A$ and tolerance $\epsout/8$, obtaining $\|\widehat v-\phi_t\|\le\epsout/96$ and $\|z-H\phi_t\|\le\epsout/8$.
Return $\widehat E=\operatorname{Re}\langle\widehat v|z\rangle$, using exact finite binary arithmetic.
The total energy error resulting from finite precision arithmetic is thus
\begin{equation}\label{eq:tpm-runtime-final-energy-evaluation}
\begin{aligned}
  |\widehat E-\langle \phi_t|H|\phi_t\rangle|
    &=\left|\operatorname{Re}\left(\langle\widehat v|z\rangle
       -\langle\phi_t|H|\phi_t\rangle\right)\right|\\
    &=\left|\operatorname{Re}\left(\langle\widehat v-\phi_t|H|\phi_t\rangle
       +\langle\widehat v|z-H\phi_t\rangle\right)\right|\\
    &\le\|\widehat v-\phi_t\|\,\|H\phi_t\|
       +\|\widehat v\|\,\|z-H\phi_t\|\\
    &\le\|\widehat v-\phi_t\|+2\|z-H\phi_t\|\\
    &\le\frac{\epsout}{96}+\frac{\epsout}{4}
      <\frac{\epsout}{2}.
\end{aligned}
\end{equation}
The second inequality uses $\|H\phi_t\|\le\|H\|\le1$ from Appendix~\ref{sec:runtime-costs} and $\|\widehat v\|\le1+\epsout/96\le2$.
Together with $\mathcal E(\phi_t)\le\epsout/2$, the bound on the error of the exact iterate $\phi_t$ from either \cref{eq:tpm-runtime-gapped-final-energy} or \cref{eq:tpm-runtime-gapfree-final-energy}, \cref{eq:tpm-runtime-final-energy-evaluation} yields total error $|\widehat E-E_0|\le\epsout$, as desired.
The initial multiplication uses $m=\chi$, subsequent ones use $m\le k$, and the final evaluation costs $\widetilde O(C_{\mathrm{mv}}k)$, giving total cost $\widetilde O(C_{\mathrm{mv}}(\chi+tk))$.
Substituting $k,t$ from \cref{eq:tpm-runtime-gapped-parameters} proves \cref{eq:tpm-total-runtime}; using \cref{eq:tpm-runtime-gapfree-parameters} proves \cref{eq:tpm-total-gapfree-runtime}.
\end{proof}

\subsection{TPM compared with earlier guarantees}

Our convergence results essentially build on the prior works~\cite{yuan2013truncated,kirby2026observation,chandra2026groundstateenergyestimation}, but offer a number of improvements.
The quantum-computing formulation of the exact-sparse TPM theorem~\cite{yuan2013truncated,kirby2026observation} assumes a ground state supported on $s$ configurations and a cutoff $k\ge64s/(\gamma^2\delta^2)$, and gives the energy bound $9\Lambda s/(\gamma^2k)$ after sufficiently many iterations.
For such a state, $\|\psi\|_1^2\le s$.
Using $\rho_k\le\|\psi\|_1/\sqrt{k}$ from \cref{eq:rho}, Theorem~\ref{thm:tpm} therefore improves the sufficient cutoff to $16\|\psi\|_1^2/(\gamma^2\delta^2)$ and gives an energy bound no larger than the original one at the same cutoff.

Theorem~\ref{thm:tpm} also allows a nonzero ground-state tail norm $\tau_s(\psi)$ outside the $s$ largest-magnitude components of $\psi$.
Lemma~\ref{lem:trunc} extends the global-$\ell_1$ cosine and tangent bounds of \cite[Lemmas 3.3 and 4.3]{chandra2026groundstateenergyestimation} to allow a tail norm $\tau_s(\psi)$.

For the global-$\ell_1$ bound, Theorem~\ref{thm:tpm} gives transient exponential decay term $e^{-t\gamma/2}/\delta$, compared with $e^{-t\gamma/8}/\delta$ in \cite[Lemma 4.4 and proof of Theorem 2.2]{chandra2026groundstateenergyestimation}.
Both bounds use the same sufficient cutoff and asymptotic tangent bound $2\|\psi\|_1/(\gamma\sqrt{k})$.
Minimizing over $s$ in \cref{eq:rho} can further reduce both the sufficient cutoff and the error bound.

Theorem~\ref{thm:tpm-gapfree} gives a gap-independent energy guarantee for ground states with small tail probability $\tau_s(\psi)^2$.
Its proof extends the energy-progress argument of \cite[Theorem 2.1]{chandra2026groundstateenergyestimation} using the cosine bound \cref{eq:cosine-trunc}.
With the global-$\ell_1$ alternative in \cref{eq:nu-tail}, it recovers that guarantee using the shift scale $\Lambda=c-E_0$.
Their shift $A=\alpha I-H$, with $\alpha$ the sum of absolute Pauli coefficients, gives $\Lambda=\alpha-E_0\le2\alpha$, the upper bound used in their theorem.

The most significant advance relative to~\cite{chandra2026groundstateenergyestimation} is that the tail bound $\tau_s(\psi)^2$ can stay small even when the global $\ell_1$ norm is large, if an appropriate choice of $s$ is available.
This extends the regime in which TPM is proven to converge.
For example, for integer $1\le m<2^n$ and $0\le\tau<1$, consider $\psi=\sqrt{1-\tau^2}\ket0+\tau m^{-1/2}\sum_{j=1}^m\ket j$.
Choose $m$ large enough that $\sqrt{1-\tau^2}$ is the largest amplitude.
Then $\tau_1(\psi)=\tau$, so evaluating \cref{eq:rho} and \cref{eq:nu-tail} at $s=1$ gives
\begin{equation}\label{eq:tpm-diffuse-example-rho}
  \rho_k\le\tau+\frac{\sqrt{1-\tau^2}}{\sqrt k},
\end{equation}
\begin{equation}\label{eq:tpm-diffuse-example-nu}
  \nu_k\le\frac{2\tau^2}{\delta}+\frac{\sqrt{1-\tau^2}}{\sqrt k}.
\end{equation}
These upper bounds are independent of $m$ at fixed $\tau$, $k$, and $\delta$.
On the other hand, the global $\ell_1$ norm $\|\psi\|_1=\sqrt{1-\tau^2}+\tau\sqrt m$ grows with $m$ when $\tau>0$, and $m$ can be exponentially large.

Our state-convergence theorem assumes a unique ground state, while our energy theorem allows degeneracy and uses one reference ground state, as permitted by \cite[Remark 3.5]{chandra2026groundstateenergyestimation}.
The state-preparation result of \cite[Theorem 2.2]{chandra2026groundstateenergyestimation} also allows a degenerate ground space $\Omega$, with its sufficient cutoff proportional to $\max_{\|u\|=1,\;u\in\Omega}\|u\|_1^2$.

\subsection{Proofs for the TPM/SKQD comparison}\label{sec:comparison-proofs}

\begin{proof}[Proof of Theorem~\ref{thm:factoring-tpm-obstruction}]
Fix a TPM cutoff $k$ that is polynomial in the factoring input length.
We first construct $D$ in \cref{eq:factoring-diffuse-support}.
For a \textsc{yes} input with accepting configuration $w$, reversing the final $T-t$ gates gives the normalized state
\begin{equation}\label{eq:factoring-backward-slices}
  u_t\coloneqq U_{t+1}^\dagger\cdots U_T^\dagger\ket w,
  \qquad t=0,\ldots,T.
\end{equation}
In the biased history of Appendix~\ref{app:theorem}, each clock value $t<T$ has probability $p_0\coloneqq\beta^2/(4T)$, and each circuit configuration $j$ satisfies
\begin{equation}\label{eq:factoring-history}
  |\braket{0,j,t}{\psi}|^2=p_0|\braket{j}{u_t}|^2
  \qquad(0\le t<T),
\end{equation}
where the first register is the selector.
The initial-overlap bound \cref{eq:factoring-biased-overlap} becomes
\begin{equation}\label{eq:factoring-history-overlap-bounds}
  \frac{p_0}{3}\le\delta^2\le\frac{p_0}{2}.
\end{equation}
Let $Q_t$ project onto the circuit configurations whose amplitudes in $u_t$ have magnitude at most $1/(4\sqrt k)$.
We call a history configuration $\ket{0,j,t}$ \emph{selected} if $1\le t<T$ and $Q_t\ket j=\ket j$.
Define
\begin{equation}\label{eq:factoring-diffuse-weight}
  \mu\coloneqq\sum_{t=1}^{T-1}\|Q_tu_t\|^2.
\end{equation}
The total probability of the selected configurations in $\psi$ is
\begin{equation}\label{eq:factoring-selected-probability}
\begin{aligned}
  \sum_{t=1}^{T-1}\sum_{j:\,Q_t\ket j=\ket j}|\braket{0,j,t}{\psi}|^2
    &=p_0\sum_{t=1}^{T-1}\sum_{j:\,Q_t\ket j=\ket j}|\braket{j}{u_t}|^2\\
    &=p_0\sum_{t=1}^{T-1}\|Q_tu_t\|^2=p_0\mu,
\end{aligned}
\end{equation}
by \cref{eq:factoring-history} and \cref{eq:factoring-diffuse-weight}.
If $\mu>1/2$, \cref{eq:factoring-history-overlap-bounds} gives
\begin{equation}\label{eq:factoring-diffuse-component}
  p_0\mu>\frac{p_0}{2}\ge\delta^2.
\end{equation}
For each selected configuration, \cref{eq:factoring-history} yields
\begin{equation}\label{eq:factoring-diffuse-coordinate}
  |\braket{0,j,t}{\psi}|^2
    =p_0|\braket{j}{u_t}|^2
    \le\frac{p_0}{16k}\le\frac{3\delta^2}{16k}<\frac{\delta^2}{4k},
\end{equation}
where the first inequality uses the definition of $Q_t$ and the second uses $p_0\le3\delta^2$ from \cref{eq:factoring-history-overlap-bounds}.
Starting with $D=\varnothing$, add selected configurations until their total probability $p$ first exceeds $\delta^2$.
By \cref{eq:factoring-diffuse-coordinate}, the last addition increases the probability by at most $\delta^2/(4k)$, so
\begin{equation}\label{eq:factoring-selected-mass}
  \delta^2<p\le\delta^2+\frac{\delta^2}{4k}\le\frac{5\delta^2}{4}.
\end{equation}
This proves \cref{eq:factoring-diffuse-support} whenever $\mu>1/2$.

We now prove that infinitely many \textsc{yes} inputs satisfy $\mu>1/2$.
For each such input, the preceding construction gives a set $D$ satisfying \cref{eq:factoring-diffuse-support}.
Suppose, for contradiction, that only finitely many \textsc{yes} inputs satisfy $\mu>1/2$.
We will construct a polynomial-time classical algorithm that finds and verifies $w$ on every \textsc{yes} input with $\mu\le1/2$ and rejects every \textsc{no} input.
Hardcoding the finitely many \textsc{yes} inputs with $\mu>1/2$ would extend this to a polynomial-time decision algorithm on all inputs.
The search-to-decision reduction in Corollary~\ref{cor:factoring-hardness} would then give polynomial-time factoring, contradicting the assumed classical hardness of factoring.

We construct this algorithm by simulating the circuit $U$ with a sparse statevector simulation.
This means that after each gate, we retain only the $K$ largest-magnitude computational-basis amplitudes, where in the present case we fix
\begin{equation}\label{eq:factoring-simulation-cutoff}
  K=4096T^2k.
\end{equation}
We first argue that executing this classical simulation algorithm is efficient, then proceed to showing that it can solve factoring if the above contradiction hypothesis holds.
To begin with, for each elementary gate $U_t$, we construct a rational approximation $\widetilde U_t$ that does not increase the statevector norm.
To ensure this after rounding, approximate the constant-size local matrix $(1-1/(200T))U_t$ by $\widetilde U_t$ with rational real and imaginary entries and operator-norm error at most $1/(200T)$.
The triangle inequality and $\|U_t\|=1$ give
\begin{equation}\label{eq:factoring-gate-contraction}
  \|\widetilde U_t\|
    \le\left(1-\frac1{200T}\right)+\frac1{200T}=1,
\end{equation}
\begin{equation}\label{eq:factoring-rational-gates}
  \|\widetilde U_t-U_t\|
    \le\left\|\widetilde U_t-\left(1-\frac1{200T}\right)U_t\right\|
       +\frac{\|U_t\|}{200T}
    \le\frac1{100T}.
\end{equation}
Compute each $\widetilde U_t$ using the same binary precision for all real and imaginary entries; the required $1/(200T)$ rounding accuracy for a constant-size matrix needs only $O(\log(2T))$ bits, giving a common denominator of that bit length.
Without normalization, each gate multiplies the amplitudes' common denominator by its own, while truncation only deletes entries.
From the all-zero input, the common denominator after $t$ gates therefore has at most $t\,O(\log(2T))=O(t\log(2T))$ bits.
Equation~\cref{eq:factoring-gate-contraction} and truncation keep each amplitude's magnitude at most one, so the integer numerators of its real and imaginary parts have magnitude at most this denominator and also require $O(t\log(2T))$ bits apiece.
Each local gate produces $O(K)$ amplitudes; since $T,K$ are polynomial, exact gate application, truncation by squared-magnitude comparisons, and final verification (see below) take polynomial time.

Moving on, we now show that this algorithm can identify the output $|w\rangle$ of the quantum circuit on every \textsc{yes} input with $\mu\le1/2$.
Starting from the all-zero state $v_0=\ket{0\ldots0}$ of the circuit qubits, simulate without normalizing:
\begin{equation}\label{eq:factoring-sparse-simulation}
  v_t=P_K(\widetilde U_tv_{t-1}),
\end{equation}
where $P_K$ retains all coordinates if fewer than $K$ are nonzero.
Let
\begin{equation}\label{eq:factoring-discarded-vector}
  d_t\coloneqq\widetilde U_tv_{t-1}-v_t
\end{equation}
be the vector discarded at step $t$.
To show that $w$ appears in $\operatorname{supp}(v_T)$, we bound the change in its amplitude:
\begin{equation}\label{eq:factoring-simulation-telescope}
\begin{aligned}
  \bra wU\ket{0\ldots0}-\braket{w}{v_T}
    &=\sum_{t=1}^T\left(\braket{u_{t-1}}{v_{t-1}}-\braket{u_t}{v_t}\right)\\
    &=\sum_{t=1}^T\left(\bra{u_t}U_t\ket{v_{t-1}}-\braket{u_t}{v_t}\right)\\
    &=\sum_{t=1}^T\left[\braket{u_t}{d_t}
       +\bra{u_t}(U_t-\widetilde U_t)\ket{v_{t-1}}\right],
\end{aligned}
\end{equation}
where the first equality telescopes and uses $u_0=U^\dagger\ket w$ and $u_T=\ket w$ from \cref{eq:factoring-backward-slices}, the second uses $u_{t-1}=U_t^\dagger u_t$ from \cref{eq:factoring-backward-slices}, and the third substitutes \cref{eq:factoring-discarded-vector}.
Orthogonality of the retained and discarded vectors ($v_t$ and $d_t$), together with \cref{eq:factoring-discarded-vector}, gives
\begin{equation}\label{eq:factoring-retained-norm}
  \|v_t\|^2+\|d_t\|^2
    =\|\widetilde U_tv_{t-1}\|^2\le\|v_{t-1}\|^2,
\end{equation}
with the second step following by \cref{eq:factoring-gate-contraction}.
Thus $\|v_t\|\le\|v_0\|=1$, and summing \cref{eq:factoring-retained-norm} gives
\begin{equation}\label{eq:factoring-discarded-norms}
  \sum_{t=1}^T\|d_t\|^2
    \le\sum_{t=1}^T(\|v_{t-1}\|^2-\|v_t\|^2)
    =1-\|v_T\|^2\le1.
\end{equation}
Splitting $u_t=(I-Q_t)u_t+Q_tu_t$ gives
\begin{equation}\label{eq:factoring-discarded-overlap}
\begin{aligned}
  |\braket{u_t}{d_t}|
    &\le\sum_{|\braket{j}{u_t}|>1/(4\sqrt k)}
       |\braket{j}{u_t}|\,|\braket{j}{d_t}|
       +|\braket{Q_tu_t}{d_t}|\\
    &\le4\sqrt k\,\|d_t\|_\infty
       \sum_{|\braket{j}{u_t}|>1/(4\sqrt k)}|\braket{j}{u_t}|^2
       +\|Q_tu_t\|\,\|d_t\|\\
    &\le4\sqrt{\frac{k}{K}}\,\|v_t\|\,\|u_t\|^2
       +\|Q_tu_t\|\,\|d_t\|\\
    &\le4\sqrt{\frac{k}{K}}+\|Q_tu_t\|\,\|d_t\|\\
    &=\frac1{16T}+\|Q_tu_t\|\,\|d_t\|.
\end{aligned}
\end{equation}
The second inequality uses $|\braket{j}{u_t}|<4\sqrt k|\braket{j}{u_t}|^2$ for the terms in the sum.
The third bounds the sum by $\|u_t\|^2$ and uses $\|d_t\|_\infty\le\|v_t\|/\sqrt K$, which follows from \cref{eq:factoring-sparse-simulation} and \cref{eq:factoring-discarded-vector}.
The fourth uses $\|u_t\|=1$ and the bound $\|v_t\|\le1$ from \cref{eq:factoring-retained-norm}.
Finally, the equality uses \cref{eq:factoring-simulation-cutoff}.

Using \cref{eq:factoring-discarded-overlap}, the amplitude error in \cref{eq:factoring-simulation-telescope} satisfies
\begin{equation}\label{eq:factoring-simulation-error}
\begin{aligned}
  \left|\bra wU\ket{0\ldots0}-\braket{w}{v_T}\right|
    &\le\sum_{t=1}^T\left(|\braket{u_t}{d_t}|
       +\|U_t-\widetilde U_t\|\,\|v_{t-1}\|\right)\\
    &\le\frac1{16}+\frac1{100}+\sum_{t=1}^T\|Q_tu_t\|\,\|d_t\|\\
    &\le\frac1{16}+\frac1{100}
       +\sqrt{\mu\sum_{t=1}^T\|d_t\|^2}\\
    &\le\frac1{16}+\frac1{100}+\sqrt\mu.
\end{aligned}
\end{equation}
The first step uses the triangle inequality and Cauchy--Schwarz with $\|u_t\|=1$.
The second uses \cref{eq:factoring-discarded-overlap}, \cref{eq:factoring-rational-gates}, and $\|v_{t-1}\|\le1$ from \cref{eq:factoring-retained-norm}.
The third is Cauchy--Schwarz across $t$, using \cref{eq:factoring-diffuse-weight} and $Q_Tu_T=Q_T\ket w=0$ because $1/(4\sqrt k)<1$; the last uses \cref{eq:factoring-discarded-norms}.
Since $U$ returns $w$ with probability at least $2/3$, i.e. $|\bra wU\ket{0\ldots0}|^2\ge2/3$, \cref{eq:factoring-simulation-error} gives
\begin{equation}\label{eq:factoring-retained-witness}
  |\braket{w}{v_T}|
    \ge\sqrt{\frac23}-\frac1{16}-\frac1{100}-\frac1{\sqrt2}>0
\end{equation}
when $\mu\le1/2$.
Checking the configurations in $\operatorname{supp}(v_T)$ (which has size at most $K$) with the classical verifier therefore finds $w$ on every such \textsc{yes} input and never accepts a \textsc{no} input.
As discussed above, this would provide a classically efficient algorithm for factoring, so we conclude that $\mu>1/2$ for infinitely many \textsc{yes} inputs.

To prove the bound on $\nu_k$ in \cref{eq:factoring-tpm-profiles}, let $B_s$ be the configurations retained by $P_s(\psi)$.
The argument of the minimization in the definition \cref{eq:nu-tail} of $\nu_k$ is
\begin{equation}\label{eq:factoring-nu-candidate}
\begin{aligned}
  \frac{2\tau_s(\psi)^2}{\delta}+\frac{\|P_s(\psi)\|_1}{\sqrt k}
    &=\frac2\delta\sum_{j\notin B_s}|\braket{j}{\psi}|^2
      +\sum_{j\in B_s}\frac{|\braket{j}{\psi}|}{\sqrt k}\\
    &\ge\frac2\delta\sum_{j\in D\setminus B_s}|\braket{j}{\psi}|^2
      +\sum_{j\in D\cap B_s}\frac{|\braket{j}{\psi}|}{\sqrt k}\\
    &\ge\frac2\delta\sum_{j\in D}|\braket{j}{\psi}|^2
      =\frac{2p}{\delta},
\end{aligned}
\end{equation}
where the first step follows by the definition \cref{eq:tail} of $\tau_s(\psi)$, and the second step restricts both sums to $D$.
For the third, taking square roots in \cref{eq:factoring-diffuse-coordinate} gives $|\braket{j}{\psi}|\le\delta/(2\sqrt k)$ for $j\in D$, so
\begin{equation}\label{eq:factoring-coordinate-contribution}
    \frac{2|\braket{j}{\psi}|^2}{\delta}\le\frac{|\braket{j}{\psi}|}{\sqrt k}.
\end{equation}
Minimizing \cref{eq:factoring-nu-candidate} over $s$ yields $\nu_k$ by definition \cref{eq:nu-tail}, and \cref{eq:factoring-nu-candidate} holds for any $s$, so
\begin{equation}\label{eq:factoring-nu-lower}
  \nu_k\ge\frac{2p}{\delta}>2\delta,
\end{equation}
where the second step follows by $p>\delta^2$ from \cref{eq:factoring-selected-mass}.
This is the desired bound on $\nu_k$ in \cref{eq:factoring-tpm-profiles}.

To prove the bound on $\rho_k$ in \cref{eq:factoring-tpm-profiles}, suppose for contradiction that $\rho_k\le\delta$.
Choose $s$ attaining the minimum in the definition \cref{eq:rho} of $\rho_k$, so that $\tau_s(\psi)\le\rho_k\le\delta$.
By \cref{eq:nu-tail},
\begin{equation}\label{eq:factoring-rho-from-nu}
\begin{aligned}
  \nu_k
    &\le\frac{2\tau_s(\psi)^2}{\delta}+\frac{\|P_s(\psi)\|_1}{\sqrt k}\\
    &\le2\left(\tau_s(\psi)+\frac{\|P_s(\psi)\|_1}{\sqrt k}\right)
      =2\rho_k\le2\delta,
\end{aligned}
\end{equation}
where the second step uses $\tau_s(\psi)^2/\delta\le\tau_s(\psi)$ and $\|P_s(\psi)\|_1\ge0$, and the third step is \cref{eq:rho} at the chosen $s$.
This contradicts \cref{eq:factoring-nu-lower}, proving $\rho_k>\delta$ and completing \cref{eq:factoring-tpm-profiles}.

\end{proof}

\section{Further sampling and energy bounds}\label{sec:skqd-auxiliary}

In this Appendix, we prove Corollaries~\ref{cor:gs}, \ref{cor:sampling-costs}, and~\ref{cor:skqd-sharp-energy}, and Lemmas~\ref{lem:ritz} and~\ref{lem:krylov-witness}.

\subsection{Transferring ground-state concentration to the witness}\label{sec:skqd-general-sampling}

As in Theorem~\ref{thm:skqd-sampling}, let $M\ge1$ count samples per Krylov state and let $\eta\in(0,1)$ be the target failure probability.
Use the normalized witness $\zeta$ and its squared coefficient norm $\mathcal C$ from \cref{eq:witness_state}, and the omitted-probability bound $R_{M,\eta,\mathcal C}(\zeta)$ from \cref{eq:R}.

\begin{corollary}[transferring ground-state concentration to the witness]\label{cor:gs}
Let $\psi$ be a normalized ground state and let $\epsK$ be the witness energy error in \cref{eq:witness_energy}.
For a set $B$ of $s\ge1$ configurations, suppose $\|P_B\psi\|^2\ge\alpha_s$, where $P_B$ projects onto their computational-basis span and $\alpha_s\in[0,1]$.
Then
\begin{equation}\label{eq:gs-witness-tail}
  \tau_s(\zeta)\le\sqrt{1-\alpha_s}+\|\zeta-\psi\|.
\end{equation}
Assume additionally that the gap above the ground space is at least $\Delta>0$, that $ \Pi_H \zeta$ is proportional to $\psi$, and that $\epsK<\Delta$.
Choose the phase of $\zeta$ so that $\braket{\psi}{\zeta}\ge0$, and define
\begin{equation}\label{eq:witness-distance}
  r_d\coloneqq\sqrt{2-2\sqrt{1-\epsK/\Delta}}.
\end{equation}
Then $\|\zeta-\psi\|\le r_d$ and
\begin{equation}\label{eq:gs-mass-bound}
  R_{M,\eta,\mathcal C}(\zeta)\le
    \big(\sqrt{1-\alpha_s}+r_d\big)^2
    +\frac{s\mathcal C}{M}\log\frac{s}{\eta}.
\end{equation}
\end{corollary}

\begin{proof}
For the tail bound \cref{eq:gs-witness-tail}, the triangle inequality gives
\begin{equation}\label{eq:gs-tail-transfer-proof}
\begin{aligned}
  \tau_s(\zeta)
    &\le\|(I-P_B)\zeta\|\\
    &\le\|(I-P_B)\psi\|+\|(I-P_B)(\zeta-\psi)\|\\
    &\le\sqrt{1-\alpha_s}+\|\zeta-\psi\|.
\end{aligned}
\end{equation}
The first inequality uses that $\tau_s(\zeta)^2$ is the least probability discarded when $s$ configurations are retained.
The last uses $\|(I-P_B)\psi\|^2=1-\|P_B\psi\|^2\le1-\alpha_s$ and that an orthogonal projection cannot increase a norm.
This proves \cref{eq:gs-witness-tail}.

Under the additional gap and alignment assumptions,
\begin{equation}\label{eq:gs-gap-overlap}
  \epsK\ge\Delta\|(I- \Pi_H )\zeta\|^2
    =\Delta\big(1-|\braket{\psi}{\zeta}|^2\big).
\end{equation}
The inequality uses that every excited energy is at least $E_0+\Delta$; the equality uses $ \Pi_H \zeta\parallel\psi$ and normalization.
With the chosen phase, \cref{eq:gs-gap-overlap} gives
\begin{equation}\label{eq:gs-witness-distance-proof}
  \|\zeta-\psi\|^2
    =2-2|\braket{\psi}{\zeta}|
    \le2-2\sqrt{1-\epsK/\Delta}=r_d^2.
\end{equation}
This proves the distance bound.
Evaluating the minimum in \cref{eq:R} at the given $s$, then using \cref{eq:gs-witness-tail} and \cref{eq:gs-witness-distance-proof}, gives
\begin{equation}\label{eq:gs-mass-bound-proof}
\begin{aligned}
  R_{M,\eta,\mathcal C}(\zeta)
    &\le\tau_s(\zeta)^2+\frac{s\mathcal C}{M}\log\frac{s}{\eta}\\
    &\le\big(\sqrt{1-\alpha_s}+r_d\big)^2
         +\frac{s\mathcal C}{M}\log\frac{s}{\eta}.
\end{aligned}
\end{equation}
This proves \cref{eq:gs-mass-bound}.
\end{proof}

\subsection{Omitted probability and exact capture}\label{sec:skqd-capture-comparison}

We compare allowing a small omitted probability with observing every configuration in a specified set.
Use the filtered witness $\zeta$ and representation in Lemma~\ref{lem:krylov-witness}, the initial overlap $\delta=\| \Pi_H \phi_0\|$, and the ground state $\psi$ in \cref{eq:runtime-guided-ground-state}.
Assume $\epsK<\Delta$.
Since $ \Pi_H \zeta\parallel\psi$ for this witness, Corollary~\ref{cor:gs} gives $\|\zeta-\psi\|\le r_d$ after a phase choice, with $r_d$ defined in \cref{eq:witness-distance}.
For a set $B$ of $s\ge1$ configurations, define
\begin{equation}\label{eq:capture-effective-probability}
  \beta_{\mathrm{eff}}\coloneqq\min_{j\in B}|\braket{j}{\psi}|^2-2r_d.
\end{equation}
In both sampling guarantees below, take $M$ independent samples from each of the $d$ Krylov states, and let $S$ be the set of distinct configurations observed.

\begin{corollary}[omitted probability and exact capture]\label{cor:sampling-costs}
Fix a failure probability $\eta\in(0,1)$ and an allowance $\mu>0$ for the sampling contribution to omitted probability.
To ensure $R_{M,\eta,\mathcal C}(\zeta)\le\tau_s(\zeta)^2+\mu$, it suffices to take
\begin{equation}\label{eq:skqd-total-shots}
  N_{\mathrm{omitted}}=d\left\lceil\frac{s}{\delta^2\mu}\log\frac{s}{\eta}\right\rceil.
\end{equation}
If $\beta_{\mathrm{eff}}>0$, observing every configuration in $B$ with probability at least $1-\eta$ is ensured by
\begin{equation}\label{eq:exact-capture-shots}
  N_{\mathrm{capture}}=d\left\lceil\frac{1}{\delta^2\beta_{\mathrm{eff}}}\log\frac{s}{\eta}\right\rceil.
\end{equation}
\end{corollary}

\begin{proof}
For the omitted-probability guarantee, take $M=N_{\mathrm{omitted}}/d$ from \cref{eq:skqd-total-shots}.
Then
\begin{equation}\label{eq:skqd-omitted-budget-proof}
\begin{aligned}
  R_{M,\eta,\mathcal C}(\zeta)
    &\le\tau_s(\zeta)^2+\frac{s\mathcal C}{M}\log\frac{s}{\eta}\\
    &\le\tau_s(\zeta)^2+\frac{s}{M\delta^2}\log\frac{s}{\eta}
     \le\tau_s(\zeta)^2+\mu.
\end{aligned}
\end{equation}
The first inequality evaluates \cref{eq:R} at $s$; the second uses $\mathcal C\le\delta^{-2}$ from \cref{eq:krylov-localized-coefficients}; the last substitutes \cref{eq:skqd-total-shots}.
This proves the omitted-probability guarantee.

For exact capture, first bound the witness probability of each configuration in $B$.
Normalization and the distance bound in Corollary~\ref{cor:gs} give
\begin{equation}\label{eq:configuration-probability-transfer}
\begin{aligned}
  \big||\braket{j}{\zeta}|^2-|\braket{j}{\psi}|^2\big|
    &=\big(|\braket{j}{\zeta}|+|\braket{j}{\psi}|\big)
       \big||\braket{j}{\zeta}|-|\braket{j}{\psi}|\big|\\
    &\le2|\braket{j}{\zeta-\psi}|
     \le2\|\zeta-\psi\|\le2r_d.
\end{aligned}
\end{equation}
The first inequality uses the reverse triangle inequality and that each amplitude has magnitude at most one; the second is Cauchy--Schwarz.
Equations~\cref{eq:configuration-probability-transfer} and \cref{eq:capture-effective-probability} give $|\braket{j}{\zeta}|^2\ge\beta_{\mathrm{eff}}$ for every $j\in B$.
Taking $M=N_{\mathrm{capture}}/d$ from \cref{eq:exact-capture-shots}, we obtain
\begin{equation}\label{eq:exact-capture-probability}
\begin{aligned}
  \Pr(B\not\subseteq S)
    &\le\sum_{j\in B}\Pr(j\notin S)\\
    &\le\sum_{j\in B}\exp\!\left(-\frac{M|\braket{j}{\zeta}|^2}{\mathcal C}\right)\\
    &\le s e^{-M\delta^2\beta_{\mathrm{eff}}}
     \le s e^{-\log(s/\eta)}=\eta.
\end{aligned}
\end{equation}
The first inequality is the union bound; the second is \cref{eq:aggregate-product}.
The third uses $|\braket{j}{\zeta}|^2\ge\beta_{\mathrm{eff}}$ and $\mathcal C\le\delta^{-2}$; the fourth substitutes \cref{eq:exact-capture-shots}.
With the sample count \cref{eq:exact-capture-shots}, every configuration in $B$ is therefore observed with probability at least $1-\eta$.
\end{proof}

For $\beta_{\mathrm{eff}}>0$, the arguments of the ceilings in \cref{eq:skqd-total-shots} and \cref{eq:exact-capture-shots} have ratio $s\beta_{\mathrm{eff}}/\mu$.
Consequently, $N_{\mathrm{omitted}}\le N_{\mathrm{capture}}$ when $\mu\ge s\beta_{\mathrm{eff}}$, and the reverse inequality holds when $\mu\le s\beta_{\mathrm{eff}}$.
These compare sufficient sample budgets for the two requirements.
For example, if $\psi$ is uniform on $B$, then $s\beta_{\mathrm{eff}}=1-2sr_d$, which tends to one as $sr_d\to0$.
When the smallest probabilities in $B$ decrease, the exact-capture budget grows as $1/\beta_{\mathrm{eff}}$, whereas \cref{eq:skqd-total-shots} depends on the allowed omitted probability $\mu$.

\subsection{Energy of a projected low-energy state}\label{sec:projected-energy}

Let $H$ have ground energy $E_0$ and spectral width at most $W>0$, and let $H_0=H-E_0I$, so $0\preceq H_0\preceq WI$.

\begin{lemma}[Ritz error of a truncated low-energy witness]\label{lem:ritz}
Let $\zeta$ be normalized with $\epsK=\bra\zeta H_0\ket\zeta$.
For a configuration set $S$, let $P_S$ project onto its computational-basis span and suppose $R_S\coloneqq\|(I-P_S)\zeta\|^2<1$.
Write $E_S$ for the smallest eigenvalue of $P_SHP_S$ restricted to $\ran P_S$.
Then
\begin{equation}\label{eq:ritz}
  \frac{E_S-E_0}{W}\le
  \sin^2\!\Big[\min\Big\{\tfrac\pi2,\;
     \arcsin\sqrt{\tfrac{\epsK}{W}}+\arcsin\sqrt{R_S}\Big\}\Big].
\end{equation}
\end{lemma}

\begin{proof}
We bound $E_S$ using the normalized projection of $\zeta$ onto $\ran P_S$:
\begin{equation}\label{eq:ritz-projected-state}
  v_S\coloneqq\frac{P_S\zeta}{\|P_S\zeta\|}
    =\frac{P_S\zeta}{\sqrt{1-R_S}}.
\end{equation}
Let $K\coloneqq H_0/W$, so $0\preceq K\preceq I$, and define the angles
\begin{equation}\label{eq:ritz-witness-angle}
  a\coloneqq\arcsin\sqrt{\bra\zeta K\ket\zeta}
    =\arcsin\sqrt{\epsK/W},
\end{equation}
\begin{equation}\label{eq:ritz-projected-angle}
  b\coloneqq\arcsin\sqrt{\bra{v_S}K\ket{v_S}}.
\end{equation}
Both angles lie in $[0,\pi/2]$ because the states are normalized and $0\preceq K\preceq I$.
Using $I=K+(I-K)$ and $\braket{\zeta}{v_S}=\sqrt{1-R_S}$ from \cref{eq:ritz-projected-state}, we obtain
\begin{equation}\label{eq:ritz-overlap}
\begin{aligned}
  \sqrt{1-R_S}
    &=\left|\braket{K^{1/2}\zeta}{K^{1/2}v_S}
       +\braket{(I-K)^{1/2}\zeta}{(I-K)^{1/2}v_S}\right|\\
    &\le\|K^{1/2}\zeta\|\,\|K^{1/2}v_S\|
       +\|(I-K)^{1/2}\zeta\|\,\|(I-K)^{1/2}v_S\|\\
    &=\sin a\sin b+\cos a\cos b
     =\cos(a-b).
\end{aligned}
\end{equation}
The inequality is the triangle inequality followed by Cauchy--Schwarz; the next equality uses \cref{eq:ritz-witness-angle} and \cref{eq:ritz-projected-angle}.
Since cosine decreases on $[0,\pi/2]$ and $|a-b|$ lies in that interval, \cref{eq:ritz-overlap} implies
\begin{equation}\label{eq:ritz-angle-difference}
  |a-b|\le\arccos\sqrt{1-R_S}=\arcsin\sqrt{R_S}.
\end{equation}
Thus $b\le\min\{\pi/2,a+\arcsin\sqrt{R_S}\}$, and
\begin{equation}\label{eq:ritz-energy-conclusion}
\begin{aligned}
  \frac{E_S-E_0}{W}
    &\le\bra{v_S}K\ket{v_S}=\sin^2b\\
    &\le\sin^2\!\Big[\min\Big\{\tfrac\pi2,\;
       \arcsin\sqrt{\tfrac{\epsK}{W}}+\arcsin\sqrt{R_S}\Big\}\Big].
\end{aligned}
\end{equation}
The first inequality is the Rayleigh--Ritz variational principle applied to $v_S\in\ran P_S$; the second uses that $\sin^2$ increases on $[0,\pi/2]$.
This proves \cref{eq:ritz}.
\end{proof}

For an exact ground-state witness, setting $\epsK=0$ in \cref{eq:ritz} gives $E_S-E_0\le WR_S$.

The bound \cref{eq:ritz} can be attained for every allowed pair $(\epsK/W,R_S)$.
To construct examples, let $a=\arcsin\sqrt{\epsK/W}$ and $q=\arcsin\sqrt{R_S}$, and choose
\begin{equation}\label{eq:ritz-sharp-witness}
  \zeta=\cos q\ket0+\sin q\ket1.
\end{equation}
Take $S=\{0\}$, so $\|(I-P_S)\zeta\|^2=\sin^2q=R_S$ and $E_S-E_0=\bra0H_0\ket0$.
If $a+q\le\pi/2$, let
\begin{equation}\label{eq:ritz-sharp-vector}
  u=\sin(a+q)\ket0-\cos(a+q)\ket1,
\end{equation}
\begin{equation}\label{eq:ritz-sharp-unsaturated}
  H_0=W\ket u\bra u.
\end{equation}
Its eigenvalues are $0,W$, and $\braket{u}{\zeta}=\sin a$, so
\begin{equation}\label{eq:ritz-sharp-witness-energy}
  \bra\zeta H_0\ket\zeta=W|\braket{u}{\zeta}|^2=W\sin^2a=\epsK.
\end{equation}
The projected energy is
\begin{equation}\label{eq:ritz-sharp-projected-energy}
  E_S-E_0=\bra0H_0\ket0=W\sin^2(a+q),
\end{equation}
which attains \cref{eq:ritz} in this case.

If $a+q>\pi/2$, then $R_S>0$ and $\epsK/W>1-R_S$.
On four computational-basis states, with $\zeta$ supported on the first two, take
\begin{equation}\label{eq:ritz-sharp-saturated}
  H_0=W\operatorname{diag}\!\left(1,\frac{\epsK/W-1+R_S}{R_S},0,0\right).
\end{equation}
The second diagonal entry divided by $W$ lies in $(0,1]$, since $1-R_S<\epsK/W\le1$.
Thus $H_0$ again has ground energy zero and spectral width $W$.
The witness energy is
\begin{equation}\label{eq:ritz-saturated-witness-energy}
  \bra\zeta H_0\ket\zeta
    =W\left[(1-R_S)+R_S\frac{\epsK/W-1+R_S}{R_S}\right]=\epsK,
\end{equation}
while $E_S-E_0=\bra0H_0\ket0=W$.
This attains \cref{eq:ritz} when the minimum in that bound is $\pi/2$.

\begin{corollary}[Sharp form of the SKQD energy bound]\label{cor:skqd-sharp-energy}
Under the hypotheses of Theorem~\ref{thm:skqd-sampling}, if $R_{M,\eta,\mathcal C}(\zeta)<1$, then
\begin{equation}\label{eq:skqd-energy}
  \frac{E_{\mathrm{SKQD}}-E_0}{W}
  \le\sin^2\!\Big[\min\Big\{\tfrac\pi2,\;
      \arcsin\sqrt{\tfrac{\epsK}{W}}+\arcsin\sqrt{R_{M,\eta,\mathcal C}(\zeta)}\Big\}\Big]
\end{equation}
with probability at least $1-\eta$.
\end{corollary}

\begin{proof}
With probability at least $1-\eta$, \cref{eq:omitted-mass} gives $R_S=\|(I-P_S)\zeta\|^2\le R_{M,\eta,\mathcal C}(\zeta)<1$.
On this event, \cref{eq:ritz} applies, and \cref{eq:skqd-output-energy} identifies $E_S=E_{\mathrm{SKQD}}$.
The right-hand side of \cref{eq:ritz} is nondecreasing in $R_S\in[0,1)$, so replacing $R_S$ by $R_{M,\eta,\mathcal C}(\zeta)$ proves \cref{eq:skqd-energy}.
\end{proof}

\subsection{Proof of Lemma~\ref{lem:krylov-witness}}
\label{app:proof-of-witness-lemma}

\begin{proof}
As noted in Appendix~\ref{app:low-energy-witness}, this lemma follows directly from Lemma~3.3, Proposition~3.4, and the witness construction in the proof of Theorem~3.1 in Epperly, Lin, and Nakatsukasa~\cite{epperly2022}.
We provide the following proof in the notation of the present manuscript only for completeness.

Write $d=2m+1$ and first suppose $0<\Delta<W$.
Set $a=\pi\Delta/W\in(0,\pi)$ and let $T_m$ be the degree-$m$ Chebyshev polynomial of the first kind.
For an eigenvalue $E$ of $H$, the phase $\theta=(E-E_0)\Delta t$ is zero if $E=E_0$ and lies in $[a,\pi]$ if $E>E_0$.
Define
\begin{equation}\label{eq:krylov-phase-map}
  X(\theta)=\frac{2\cos\theta+1-\cos a}{1+\cos a},
\end{equation}
and the Chebyshev filter~\cite[Lemma~3.3, Eq.~(3.5)]{epperly2022}
\begin{equation}\label{eq:krylov-filter}
  F(\theta)=\frac{T_m(X(\theta))}{T_m(X(0))}.
\end{equation}
For real $\theta$, $X(\theta)\in[-1,X(0)]$ with $X(0)>1$.
Since $|T_m|\le1$ on $[-1,1]$ and $T_m$ is positive and nondecreasing on $[1,\infty)$, $|F(\theta)|\le1$ and $F(0)=1$.
The Chebyshev identity gives the denominator explicitly:
\begin{equation}\label{eq:krylov-chebyshev-growth}
\begin{aligned}
 T_m(X(0))
   &=\frac12\left[
       \left(\frac{1+\sin(a/2)}{1-\sin(a/2)}\right)^m
       +\left(\frac{1-\sin(a/2)}{1+\sin(a/2)}\right)^m
     \right]\\
   &\ge\frac12\left(\frac{1+\sin(a/2)}{1-\sin(a/2)}\right)^m
    \ge\frac12(1+a)^m.
\end{aligned}
\end{equation}
The last inequality in \cref{eq:krylov-chebyshev-growth} follows from
\begin{equation}\label{eq:krylov-growth-log}
  \log\frac{1+\sin(a/2)}{1-\sin(a/2)}
    =\int_0^a\sec(x/2)\,dx\ge a\ge\log(1+a).
\end{equation}
For $a\le\theta\le\pi$, $X(\theta)\in[-1,1]$, so the numerator in \cref{eq:krylov-filter} has magnitude at most one.
The denominator bound \cref{eq:krylov-chebyshev-growth} therefore gives
\begin{equation}\label{eq:krylov-filter-decay}
  |F(\theta)|\le2(1+a)^{-m},\qquad a\le\theta\le\pi.
\end{equation}

Since $F$ is a polynomial of degree at most $m$ in $\cos\theta$, it has the Fourier expansion
\begin{equation}\label{eq:krylov-fourier-expansion}
  F(\theta)=\sum_{\ell=-m}^{m}b_\ell e^{-i\ell\theta}.
\end{equation}
Orthogonality of the Fourier modes and $|F(\theta)|\le1$ give
\begin{equation}\label{eq:krylov-fourier-norm}
  \sum_{\ell=-m}^{m}|b_\ell|^2
    =\frac1{2\pi}\int_{-\pi}^{\pi}|F(\theta)|^2\,d\theta\le1.
\end{equation}
Since $F$ is even, \cref{eq:krylov-filter-decay} holds on $a\le|\theta|\le\pi$.
Splitting the integral in \cref{eq:krylov-fourier-norm} at $|\theta|=a$ therefore gives~\cite[Proposition~3.4, Eq.~(3.7)]{epperly2022}
\begin{equation}\label{eq:krylov-passband-norm}
  \sum_{\ell=-m}^{m}|b_\ell|^2
    \le\frac a\pi+4\left(1-\frac a\pi\right)(1+a)^{-2m}
    \le\frac a\pi+4(1+a)^{-2m}.
\end{equation}
Choose an orthonormal eigenbasis $H\ket{E_j}=E_j\ket{E_j}$ with $\ket{E_0}=\psi$ and write $\phi_0=\sum_j u_j\ket{E_j}$.
By \cref{eq:runtime-guided-ground-state}, $|u_0|^2=\delta^2$ and the coefficients of all other ground eigenvectors vanish.
Since $F(0)=1$, the unnormalized filtered vector $z\coloneqq F(H_0\Delta t)\phi_0$ has squared norm
\begin{equation}\label{eq:krylov-filter-norm}
  \|z\|^2=\sum_j|u_j|^2|F((E_j-E_0)\Delta t)|^2\ge\delta^2.
\end{equation}
To express the witness using only the prepared Krylov states $\phi_\ell=e^{-i\ell H\Delta t}\phi_0$ from \cref{eq:krylov-states}, multiply $z$ by $e^{-imH\Delta t}$, shifting the evolution times from $\ell\Delta t$ to $(m+\ell)\Delta t$.
The resulting normalized witness is
\begin{equation}\label{eq:krylov-shifted-witness}
  \zeta\coloneqq \frac{e^{-imH\Delta t}z}{\|z\|}
    =\sum_{\ell=-m}^{m}
      \frac{b_\ell e^{i\ell E_0\Delta t}}{\|z\|}\,\phi_{m+\ell}.
\end{equation}
For the representation in \cref{eq:krylov-shifted-witness}, \cref{eq:krylov-fourier-norm} and \cref{eq:krylov-filter-norm} give
\begin{equation}\label{eq:krylov-coefficient-norm}
  \mathcal C=\frac{\sum_{\ell=-m}^{m}|b_\ell|^2}{\|z\|^2}\le\frac1{\delta^2}.
\end{equation}
Using the numerator bound \cref{eq:krylov-passband-norm} as well gives \cref{eq:krylov-localized-coefficients}, since $a/\pi=\Delta/W$ and $2m=d-1$.

The unitary $e^{-imH\Delta t}$ commutes with $H_0$.
Using \cref{eq:krylov-filter-decay}, $E_j-E_0\le W$, and \cref{eq:krylov-filter-norm}, the witness energy error satisfies
\begin{equation}\label{eq:krylov-witness-energy}
\begin{aligned}
  \epsK(d)=\bra \zeta H_0\ket \zeta
    &=\frac{\sum_{j:E_j>E_0}(E_j-E_0)|u_j|^2
                  |F((E_j-E_0)\Delta t)|^2}{\|z\|^2}\\
    &\le\frac{4W(1+a)^{-2m}}{\delta^2}\sum_{j:E_j>E_0}|u_j|^2\\
    &=4W\frac{1-\delta^2}{\delta^2}(1+a)^{-2m}.
\end{aligned}
\end{equation}
This proves \cref{eq:kqd}.
Repeating \cref{eq:krylov-witness-energy} without the factors $E_j-E_0$ bounds the probability outside the ground space and proves \cref{eq:filtered-excited-probability}.
Because $F(0)=1$ and $ \Pi_H \phi_0=\delta\psi$, the ground-space component of \cref{eq:krylov-shifted-witness} is
\begin{equation}\label{eq:krylov-ground-projection}
   \Pi_H \zeta
    =e^{-imE_0\Delta t}\frac{\delta}{\|z\|}\psi.
\end{equation}
After a phase choice, $\braket{\psi}{\zeta}=\sqrt{1-\|(I- \Pi_H )\zeta\|^2}$.
The identity $\|\zeta-\psi\|^2=2-2\braket{\psi}{\zeta}$ then gives \cref{eq:filtered-state-distance}.

If $\Delta=W$, all excited energies equal $E_0+W$.
For odd $d\ge3$, take
\begin{equation}\label{eq:krylov-endpoint}
  z=\frac{\phi_0+e^{iE_0\Delta t}\phi_1}{2}=\braket{\psi}{\phi_0}\psi,
\end{equation}
\begin{equation}\label{eq:krylov-endpoint-witness}
  \zeta=\frac z{\delta}.
\end{equation}
This witness has zero energy error and $\mathcal C=1/(2\delta^2)$.
For $d=1$, take $\zeta=\phi_0$, so $\mathcal C=1\le1/\delta^2$ and $\epsK=W(1-\delta^2)\le4W(1-\delta^2)/\delta^2$.
Thus \cref{eq:kqd}, \cref{eq:krylov-localized-coefficients}, and \cref{eq:filtered-excited-probability} also hold at this endpoint.
The distance bound \cref{eq:filtered-state-distance} follows because $\zeta=\psi$ for $d\ge3$ and $ \Pi_H \zeta=\delta\psi$ for $d=1$.
\end{proof}


\end{appendices}
\end{document}